\documentclass[preprint,12pt,authoryear]{elsarticle}
\usepackage{graphicx}
\usepackage{etoolbox}
\usepackage{bbm}
\usepackage[framemethod=TikZ]{mdframed}
\usepackage{url}
\usepackage{subcaption}
\usepackage{mathrsfs}
\usepackage{extarrows}
\usepackage{float}
\usepackage{placeins}
\usepackage{amsfonts, amssymb}
\usepackage{amsthm}
\usepackage[colorlinks=true, linkcolor=blue, citecolor=blue, urlcolor=black]{hyperref}
\usepackage{amsmath}
\usepackage{filecontents}
\usepackage{placeins}
\usepackage{setspace}
\usepackage{booktabs}

\usepackage{bm}
\renewcommand{\b}[1]{\bm{#1}}
\newcommand{\T}{^{\prime}}
\newcommand{\Z}{\bm{Z}}
\newcommand{\tr}{\operatorname{tr}}

\newcommand{\var}{\operatorname{Var}}

\usepackage{caption}
\usepackage{tabularx}
\usepackage{tikz}
\newcommand{\textbff}[1]{%
  \tikz[baseline=(X.base)]{
    \node[inner sep=0pt, outer sep=0pt, anchor=base west, font=\bfseries] (X) {#1};
    \draw[line width=0.8pt, dash pattern=on 2pt off 2pt]
      ([yshift=-0.5ex]X.south west) -- ([yshift=-0.5ex]X.south east);
  }%
}

\numberwithin{equation}{section}
\newtheorem{lemma}{Lemma}[section]
\newtheorem{assumption}{Assumption}[section]
\newtheorem{theorem}{Theorem}[section]
\newtheorem{proposition}{Proposition}[section]
\newtheorem{definition}{Definition}[section]
\begin{document}

\begin{frontmatter}
\title{High-dimensional instrumental variable tests with clustered data}
\author[PKU]{Ziyuan Huo\fnref{worknote}}
\author[BNU]{Jingtong Wu\corref{corresponding}}
\author[BNU]{Xu Guo\corref{corresponding}\fnref{fundnote}}
\address[PKU]{School of Mathematical Sciences, Peking University, Beijing, China}
\address[BNU]{School of Statistics, Beijing Normal University, Beijing, China}
\fntext[worknote]{This work was conducted at the School of Mathematical Sciences,
Beijing Normal University, Beijing, China.}
\cortext[corresponding]{Corresponding authors: Jingtong Wu and Xu Guo.
Email addresses: jingtongwu@mail.bnu.edu.cn and xustat12@bnu.edu.cn.}
\fntext[fundnote]{Guo's research is supported by the National Natural Science Foundation of China
(Grant No. 12322112) and the Fundamental Research Funds for the Central Universities.}
\journal{Journal of Econometrics}
\begin{abstract}
\begin{spacing}{1.5}
This paper develops inference procedures for structural parameters in instrumental variable models with clustered data and high-dimensional instruments. We propose cluster jackknife Anderson--Rubin and score tests that remain valid under weak instruments, heteroskedasticity, and cluster dependence, even when the number of instruments exceeds the sample size. We establish their joint asymptotic normality under the null and study their power under fixed and local alternatives. To exploit complementary power properties of proposed cluster jackknife Anderson--Rubin and score tests, we further construct a Cauchy combination test and establish the required small-tail approximation. Simulations demonstrate reliable size control and good power performances, and an empirical application illustrates the feasibility of the proposed methods.
\end{spacing}
\end{abstract}

\end{frontmatter}

\setstretch{1.8}
\section{Introduction}
Endogeneity is a fundamental challenge for inference on structural parameters in empirical research, and instrumental variables (IVs) provide an important means of addressing the issue. In many applications, however, researchers face weak instruments, a high-dimensional instrument set, and within-cluster dependence simultaneously, each of which creates additional difficulties for conventional IV inference \citep{andrews2019weak,chao2023jackknife,Dovi}. In particular, when the number of instruments approaches or exceeds the sample size, procedures based on the conventional projection matrix may also become computationally infeasible. This paper studies inference in high-dimensional IV models with clustered data, allowing for weak instruments, heteroskedasticity, and a number of instruments that may exceed the sample size.

Weak instruments can cause severe size distortions and coverage failures in conventional two-stage least squares (2SLS) and Wald inference \citep{andrews2005inference,andrews2019weak}. The Anderson--Rubin (AR) test of \citet{anderson1949estimation}, which is based on the orthogonality between the instruments and the structural error, provides valid inference under weak identification; score or Lagrange multiplier (LM) tests share this weak-identification robustness. As the number of instruments increases, the finite-sample performance of conventional tests may deteriorate further, motivating a growing literature on jackknife methods for many weak instruments. \citet{crudu2021inference} and \citet{knife} study jackknife AR tests, while \citet{Matsushita2024} extend related ideas to score or LM testing, allowing the instrument dimension and sample size to grow jointly. When the number of instruments exceeds the sample size, \citet{Dovi} develop a ridge-regularized AR procedure, and \citet{ding2025inference} study an alternative high-dimensional construction that avoids high-dimensional matrix inversion. These contributions substantially broaden the range of weak- and many-instrument settings in which valid inference is available.

Empirical data also commonly exhibit cluster dependence. \citet{frandsen2025cluster} construct a cluster jackknife IV estimator by removing the cluster-diagonal blocks of the projection matrix. \citet{ligtenberg2023inference} studies jackknife AR and score tests in clustered settings, and \citet{dou2025improved} further consider combinations of several test statistics. However, these existing methods require the number of instrumental variables to be less than the sample size. In this paper, we aim to introduce new cluster jackknife Anderson–Rubin and score tests which are valid even when the number of instruments exceeds the sample size and the observations are also dependent within clusters.

Beyond validity under the null, the ability of a test to detect alternatives is also important. AR-type and score or LM statistics can respond differently to departures from the null, motivating combinations that exploit their complementary power properties \citep{lim2024conditional}. Our theoretical analysis shows that, in the high-dimensional clustered IV model considered here, the cluster jackknife Anderson--Rubin (JAR) and cluster jackknife score (JS) tests have different local detection boundaries and different forms of leading noncentral signal. Motivated by these differences, we construct a Cauchy combination (CC) test of JAR and JS and study its asymptotic properties in the present setting. The construction builds on the Cauchy combination method of \citet{liu2020cauchy}, which takes a simple form and performs well empirically with financial applications
\citep{bouamara2025stepwise}.

This paper makes three contributions.
\begin{enumerate}
    \item We construct new cluster jackknife AR and score tests for high-dimensional clustered IV models. By normalizing the instruments column by column, the resulting construction does not require inversion of the conventional instrument Gram matrix. After removing the cluster-diagonal blocks, the tests accommodate both within-cluster dependence and heteroskedasticity and remain computable even when the number of instruments exceeds the sample size or the instrument matrix is rank deficient. We establish the null asymptotic theory of JAR and JS under weak identification, including their joint asymptotic normality and the consistency of the corresponding variance estimators. The resulting procedures provide inference when high-dimensional instruments and cluster dependence occur together.
    \item We study the asymptotic power of JAR and JS under fixed and shrinking alternatives and characterize the detection boundary of each test. The results show that JS has the smaller local detection boundary, while the leading noncentral terms of the two statistics depend differently on the deviation from the null. These findings characterize their distinct detection abilities across alternative regions.
    \item We construct a Cauchy combination test based on the distinct power properties of JAR and JS. For the combination of a one-sided JAR $p$-value and a two-sided JS $p$-value under a correlation structure that may vary with the sample size, we establish the required small-tail asymptotic approximation. We also show that the combination test is consistent under fixed alternatives and retains the local consistency rate of JS under shrinking alternatives. The simulations further show that, in the designs considered, the power of CC is generally close to that of the better-performing component test.
\end{enumerate}

The remainder of this paper is organized as follows.
Section~\ref{sec:model} introduces the new cluster jackknife AR statistic and the score statistic.
Section~\ref{sec:theory} establishes the joint null distribution of these two statistics, as well as their limiting properties under the alternative hypothesis. In addition, we introduce a Cauchy combination test.
In Section~\ref{sec:simulation}, we investigate the finite-sample performance of the cluster jackknife AR and score tests, together with their Cauchy combination, under different IV strengths and dimensional settings.
Section~\ref{sec:empirical} presents an empirical application to demonstrate the practical testing ability of our proposed tests.
Section~\ref{sec:conclusion} concludes, and all technical proofs are provided in the Supplementary Appendix.

\textbf{Notation.}
For a vector $\b x$, $\|\b x\|_2=(\b x'\b x)^{1/2}$ denotes its $L_2$ norm. For a matrix $\b X$, $\|\b X\|_F=\{\operatorname{tr}(\b X'\b X)\}^{1/2}$ denotes its Frobenius norm, and $\|\b X\|_2=\{\lambda_{\max}(\b X'\b X)\}^{1/2}$ denotes its spectral norm. Let $[g]$ be the index set of the $g$th cluster, containing $n_g$ observations. The matrix $\b X_{[g]}$ contains the rows of $\b X$ indexed by $[g]$; when $\b X$ is square, $\b X_{[g,h]}$ denotes the block with rows indexed by $[g]$ and columns indexed by $[h]$. For a square matrix $\b A$, $\operatorname{tr}(\b A)$ denotes its trace and $\lambda_i(\b A)$ its $i$th eigenvalue. The notation $\operatorname{diag}(\b A)$ retains only the diagonal entries of $\b A$, while $\operatorname{diag}(\b A_1,\ldots,\b A_m)$ denotes the block-diagonal matrix with diagonal blocks $\b A_1,\ldots,\b A_m$. We use $\b I$ for a conformable identity matrix, and $\b I_d$, $\b 1_d$, and $\b 0_d$ for the $d\times d$ identity matrix, the $d$-dimensional vector of ones, and the $d$-dimensional zero vector, respectively. The standard normal distribution function is denoted by $\Phi$. For positive sequences $a_n$ and $b_n$, $a_n\asymp b_n$ means that their ratio is bounded above and away from zero, and $a_n=o(b_n)$ means that $a_n/b_n\to0$. We write $X_n\xrightarrow{\mathbb P}X$ and $X_n\xrightarrow{d}X$ for convergence in probability and in distribution, respectively.

\section{Model and test statistics}\label{sec:model}
We consider the following clustered IV model:
\begin{equation}\label{babymodel}
\begin{aligned}
\b y &= \beta\b x  + \boldsymbol\varepsilon,   \\
\b x &= \b Z \boldsymbol\pi + \boldsymbol\eta,
\end{aligned}
\end{equation}
Assume that the data are partitioned into $G$ groups, with the $g$th group containing $n_g$ observations, and let $n=\sum_{g=1}^G n_g$ denote the total sample size. In model~\eqref{babymodel}, $\b y=(\b y_{[1]}' ,\ldots,\b y_{[G]}')'\in\mathbb R^n$ is the response vector, and $\b x=(\b x_{[1]}' ,\ldots,\b x_{[G]}')'\in\mathbb R^n$ is the endogenous regressor with coefficient $\beta\in\mathbb R$.
$\b Z=(\b Z_{[1]}' ,\ldots,\b Z_{[G]}')'\in\mathbb R^{n\times K}$ is the instrument matrix, where $K$ is the number of instruments. We treat $\b Z$ as fixed, as is common in \citet{anatolyev2011specification,belloni2012sparse,kaffo2017bootstrap,Dovi,lim2024conditional}; hence, all theoretical results are conditional on $\b Z$.
$\b{\pi}\in\mathbb{R}^K$ denotes the coefficient vector associated with $\b{Z}$.
$\b \eta\in\mathbb{R}^n$ and $\b\varepsilon\in\mathbb{R}^n$ represent the first-stage error vector and the structural error vector, respectively. We assume that $\{\boldsymbol\varepsilon_{[g]}, \boldsymbol\eta_{[g]}\}_{g=1}^G$ are mutually independent with zero mean.

We focus on statistical inference for the parameter $\beta$. Specifically, our objective is to test the following hypothesis:
\begin{equation}\label{hypothesis}
    H_0: \beta = \beta_0 \quad \text{versus} \quad H_1: \beta \neq \beta_0,
\end{equation}
where $\beta_0$ is a known scalar. Let $\b e=\b y-\b x\beta_0$. We propose cluster jackknife AR and score statistics that accommodate clustered data and remain computable when the number of instruments exceeds the sample size.

First, consider the AR-type statistic. Under the null hypothesis $H_0:\beta=\beta_0$, $\b e=\b y-\beta_0\b x=\b\varepsilon$, so instrument exogeneity implies $\mathbb E(\b Z'\b e)=\mathbb E(\b Z'\b\varepsilon)=0$. Conventional AR-type statistics typically rely on the projection matrix $\b P^*=\b Z(\b Z'\b Z)^{-1}\b Z'$. When $K>n$, however, $\b Z'\b Z$ is non-invertible, and hence $\b P^*$ is not well defined. To avoid this problem in high-dimensional settings, let $\b D=\operatorname{diag}(\b Z'\b Z)$ and define $\b P=\b Z\b D^{-1}\b Z'$.

If $\b z_j$ denotes the $j$-th column of $\b Z$, then $D_{jj}=\b z_j'\b z_j=\|\b z_j\|_2^2$. Thus, provided that each instrument contains at least one nonzero observation, $D_{jj}>0$ for every $j$, so both $\b D^{-1}$ and $\b P$ are well defined even when $K>n$. Equivalently, $\b P=\sum_{j=1}^K\b z_j\b z_j'/\|\b z_j\|_2^2$, so each instrument is normalized by its own sample squared norm.

To remove within-cluster terms, define the cluster-diagonal-removed matrix $\b W=\b P-\operatorname{diag}(\b P_{[1,1]},\ldots,\b P_{[G,G]})$.
We then define the cluster jackknife Anderson--Rubin statistic, denoted by $\operatorname{JAR}_{\operatorname C}$, as
\begin{equation*}
    \operatorname{JAR}_{\operatorname{C}}
    =\frac{1}{\sqrt{K}}\sum_{g=1}^G\sum_{h\neq g}^G \b e_{[g]}'\b P_{[g,h]}\b e_{[h]}
    =\frac{\b e'\b W\b e}{\sqrt K}.
\end{equation*}

Next, consider the corresponding score-type statistic. Since $\b e=\b y-\beta_0\b x$, differentiating the AR-type quadratic criterion with respect to the structural parameter yields $\b x'\b W\b e$, up to a multiplicative constant and sign. We therefore define the cluster jackknife score statistic, denoted by $\operatorname{JS}_{\operatorname C}$, as
\begin{equation*}
    \operatorname{JS}_{\operatorname{C}}
    =\frac{1}{\sqrt{n}}\sum_{g=1}^G\sum_{h\neq g}^G \b x_{[g]}'\b P_{[g,h]}\b e_{[h]}
    =\frac{\b x'\b W\b e}{\sqrt n}.
\end{equation*}

We now consider variance estimation for the two statistics. Under the null hypothesis, the variance of $\operatorname{JAR}_{\operatorname{C}}$ can be written as
\[
V_{AR}=\frac{2}{K}\sum_{g=1}^G\sum_{h\neq g}^G \mathbb{E}\!\left(
\b\varepsilon_{[g]}'\b P_{[g,h]}\b\varepsilon_{[h]}\b\varepsilon_{[h]}'\b P_{[h,g]}\b\varepsilon_{[g]}\right).
\]
We estimate $V_{AR}$ by its sample analogue, replacing the unobservable $\b\varepsilon_{[g]}$ with the null residual $\b e_{[g]}$:
\[
\widehat{V}_{AR}
= \frac{2}{K}\sum_{g=1}^G\sum_{h\ne g}^G \b e'_{[g]} \b P_{[g,h]}\b e_{[h]}
\b e'_{[h]} \b P_{[h,g]}\b e_{[g]}.
\]
Similarly, the variance of $\operatorname{JS}_{\operatorname{C}}$ can be written as
\[
\begin{aligned}
V_{S}={}&\frac{1}{n}\sum_{h=1}^G\sum_{g_1, g_2\ne h}^G
\mathbb{E}\!\left(\b x'_{[g_1]} \b P_{[g_1,h]}
\b\varepsilon_{[h]}\b\varepsilon'_{[h]}\b P_{[h,g_2]}\b x_{[g_2]}\right)\\
&+\frac{1}{n}\sum_{g=1}^G\sum_{h\ne g}^G\mathbb{E}\!\left(\b x'_{[g]}\b P_{[g,h]}\b\varepsilon_{[h]}\b\varepsilon'_{[g]}\b P_{[g,h]} \b x_{[h]}\right).
\end{aligned}
\]
Correspondingly, we define the estimator $\widehat V_S$ by
\[
\begin{aligned}
\widehat{V}_{S}={}& \frac{1}{n}\sum_{h=1}^G\sum_{g_1, g_2\ne h}^G
\b x'_{[g_1]} \b P_{[g_1,h]}\b e_{[h]}\b e'_{[h]}\b P_{[h,g_2]} \b x_{[g_2]}\\
&+ \frac{1}{n}\sum_{g=1}^G\sum_{h\ne g}^G
\b x'_{[g]} \b P_{[g,h]}\b e_{[h]}\b e'_{[g]}\b P_{[g,h]} \b x_{[h]}.
\end{aligned}
\]
Using these variance estimators, we define the standardized jackknife AR and score statistics as
\begin{equation}\label{T}
    T_{\operatorname{{JAR}}}=\widehat{V}_{AR}^{-1/2}\operatorname{{JAR}}_{\operatorname{C}}~~ \text{and}~~ T_{\operatorname{{JS}}}=\widehat{V}_{S}^{-1/2}\operatorname{{JS}}_{\operatorname{C}}.
\end{equation}
In Section~\ref{3.2}, we establish the joint asymptotic normality of these two standardized statistics and prove the consistency of the variance estimators, which together yield the corresponding testing procedures.

\section{Theoretical results}\label{sec:theory}
This section presents the main theoretical results for the two proposed statistics. Section~\ref{3.1} states the assumptions, Section~\ref{3.2} establishes the null asymptotic results and the corresponding testing procedures, Section~\ref{3.3} analyzes power under fixed and shrinking alternatives, and Section~\ref{3.4} introduces the Cauchy combination test.
\subsection{Assumptions}\label{3.1}
We impose the following assumptions.
\begin{assumption}\label{nbounded}
There exists a constant $C>0$ such that $n_g\leq C$ for every $g\in\{1,\ldots,G\}$.
\end{assumption}

\begin{assumption}\label{off}
There exists a constant $c\in(0,1)$ such that $\max_g\dfrac{\|\boldsymbol P_{[g,g]}\|_F^2}{\sum_{h=1}^G\|\boldsymbol P_{[g,h]}\|_F^2}<c$.
\end{assumption}

\begin{assumption}\label{var}
Let $\mathbb E(\boldsymbol\varepsilon_{[g]}\boldsymbol\varepsilon_{[g]}')=\boldsymbol\Sigma_g$, $\mathbb E(\boldsymbol\eta_{[g]}\boldsymbol\eta_{[g]}')=\boldsymbol\Omega_g$, and $\mathbb E(\boldsymbol\eta_{[g]}\boldsymbol\varepsilon_{[g]}')=\boldsymbol\Xi_g$. Further, let $\boldsymbol v_{[g]}'=(\boldsymbol\varepsilon_{[g]}',\boldsymbol\eta_{[g]}')$ and
\[
\b M_g = \mathbb E(\b v_{[g]} \b v_{[g]}')=
\begin{bmatrix}
\b\Sigma_g & \b\Xi_g^\prime \\
\b\Xi_g& \b \Omega_g
\end{bmatrix}.
\]
Assume that $1/C\leq\lambda_{\min}(\b M_g)\leq\lambda_{\max}(\b M_g)\leq C$. Moreover, assume that $\mathbb E(\|\b\varepsilon_{[g]}\|_2^4)\leq C$, $\mathbb E(\|\b\eta_{[g]}\|_2^4)\leq C$, $\lambda_{\min}(\b\Sigma_g)\geq1/C$, $\lambda_{\min}(\b\Omega_g)\geq1/C$, and $\|\boldsymbol Z_{[g]}\boldsymbol\pi\|_2^2\leq C$.
\end{assumption}

\begin{assumption}\label{trP}
Suppose that $\operatorname{tr}(\b P^4)=o\{\operatorname{tr}(\b P^2)^2\}$ as $(n,K)\to\infty$.
\end{assumption}

\begin{assumption}\label{zex}
Suppose that $\dfrac{\max_h\|\sum_{g\ne h}\b\pi\T\b Z_{[g]}\T\b P_{[g,h]}\|_2^2}{\sum_{h=1}^G\|\sum_{g\ne h}\b\pi\T\b Z_{[g]}\T\b P_{[g,h]}\|_2^2}\to0$ as $(n,K)\to\infty$.
\end{assumption}

Assumption~\ref{nbounded} is standard in clustered settings and requires that no cluster become excessively large \citep{chao2023jackknife,dou2025improved}. Assumption~\ref{off} is similar to the non-clustered condition $\max_iP_{ii}^*<c<1$ in \citet{crudu2021inference,knife} and the clustered condition $\max_g\|\b P^*_{[g,g]}\|_2<c<1$ in \citet{ligtenberg2023inference}.
For every cluster $g$, Assumption~\ref{off} requires the squared Frobenius norm of the diagonal block $\boldsymbol P_{[g,g]}$ to account for at most a fixed fraction $c<1$ of the total squared Frobenius norm of the corresponding block row.
Assumption~\ref{var} is a mild condition used by \citet{dou2025improved,Matsushita2024}. It requires the covariance matrix of the error vector to be bounded above and below and the fourth moments of the errors and the squared $L_2$ norm of $\boldsymbol Z_{[g]}\boldsymbol\pi$ to be uniformly bounded.
Assumption~\ref{trP} is similar to the condition
$\operatorname{tr}(\boldsymbol{\Sigma}_{\boldsymbol{Z}}^{4})
= o\{\operatorname{tr}^{2}(\boldsymbol{\Sigma}_{\boldsymbol{Z}}^{2})\}$,
where $\boldsymbol{\Sigma}_{\boldsymbol{Z}} = \mathbb{E}(\boldsymbol{Z}\boldsymbol{Z}')$,
which is widely used in \citet{chen2010two,shi2025testing}; here, we impose its analogue when $\boldsymbol Z$ is fixed.
Assumption~\ref{zex} requires the largest of the squared $L_2$ norms of
$\sum_{g\ne h}\b\pi\T\b Z_{[g]}\T\b P_{[g,h]}$
to be asymptotically negligible relative to their sum over all clusters. Thus, it restricts the relative magnitudes of these terms across clusters rather than imposing a direct restriction on their absolute magnitudes.

We now set $\b P=\b P^*$. Under the standard cluster leverage condition $\max_g\|\b P^*_{[g,g]}\|_2<c<1$, Assumption~\ref{off} holds because, for each $g\in \{1,\cdots, G\}$,
$$\dfrac{\|\boldsymbol P^*_{[g,g]}\|_F^2}{\sum_{h=1}^G \|\boldsymbol P^*_{[g,h]}\|_F^2}=\dfrac{\operatorname{tr}(\b P^{*2}_{[g,g]})}{\operatorname{tr}(\b P^*_{[g,g]})}\leq \|\b P^*_{[g,g]}\|_2< c<1.$$
In addition, $\operatorname{tr}(\b P^{*4})=\operatorname{tr}(\b P^{*2})=\operatorname{tr}(\b P^*)=K$, indicating that Assumption~\ref{trP} is obviously satisfied for $\b P=\b P^*$. To relate Assumption~\ref{zex} to conventional conditions, note that, for each $h$,
\[
\sum_{g\ne h}\b\pi'\b Z_{[g]}'\b P^*_{[g,h]}
=\b\pi'\b Z_{[h]}'(\b I-\b P^*_{[h,h]}).
\]
Under the standard cluster leverage condition $\max_h\|\b P^*_{[h,h]}\|_2\leq c<1$, it follows that
\[
(1-c)^2\|\b Z_{[h]}\b\pi\|_2^2
\leq
\left\|\sum_{g\ne h}\b\pi'\b Z_{[g]}'\b P^*_{[g,h]}\right\|_2^2
\leq
\|\b Z_{[h]}\b\pi\|_2^2.
\]
Consequently, when $\b P=\b P^*$, Assumption~\ref{zex} holds if
\[
\frac{\max_h\|\b Z_{[h]}\b\pi\|_2^2}{\sum_{h=1}^G\|\b Z_{[h]}\b\pi\|_2^2}\to0.
\]
Thus, a natural sufficient condition is that no single cluster accounts for an asymptotically non-negligible share of these first-stage terms.

\subsection{Theoretical results under the null hypothesis}\label{3.2}
In this subsection, we establish the joint normality of the two test statistics $\operatorname{JAR}_{\operatorname{C}}$ and $\operatorname{JS}_{\operatorname{C}}$ under the null hypothesis and provide the testing procedures corresponding to the AR and score test statistics, respectively.

Prior to deriving the joint distribution of $\operatorname{JAR}_{\operatorname{C}}$ and $\operatorname{JS}_{\operatorname{C}}$, we first consider their covariance, denoted by $C_{AS}$. We can obtain that, under the null hypothesis,
$$C_{AS}= \frac{2}{\sqrt{nK}}\sum_{g=1}^G\sum_{h\ne g}^G\mathbb{E}\!\left(\boldsymbol{x}_{[g]}'\boldsymbol{P}_{[g,h]}\boldsymbol{\varepsilon}_{[h]}\boldsymbol{\varepsilon}_{[g]}'\boldsymbol{P}_{[g,h]}\boldsymbol{\varepsilon}_{[h]}\right).$$
An estimator of this covariance is then given by
$$\widehat{C}_{AS}= \frac{2}{\sqrt{nK}}\sum_{g=1}^G\sum_{h\ne g}^G\boldsymbol{x}_{[g]}'\boldsymbol{P}_{[g,h]}\boldsymbol{e}_{[h]}\boldsymbol{e}_{[g]}'\boldsymbol{P}_{[g,h]}\boldsymbol{e}_{[h]}.$$
The joint covariance matrix $\b V$ of $\operatorname{JAR}_{\operatorname C}$ and $\operatorname{JS}_{\operatorname C}$ and its estimator $\widehat{\b V}$ are
$$\begin{aligned}
    \b V = \begin{bmatrix}
        V_{AR} & C_{AS}  \\
        C_{AS} & V_{S}
    \end{bmatrix} ~~~\text{and}~~~
    \b {\widehat{V}} = \begin{bmatrix}
        \widehat{V}_{AR} & \widehat{C}_{AS}  \\
        \widehat{C}_{AS} & \widehat{V}_{S}
    \end{bmatrix}.
\end{aligned}$$
Here, $V_{AR}$, $V_S$, $\widehat V_{AR}$, and $\widehat V_S$ are defined in Section~\ref{sec:model}. The following theorem and proposition give the null asymptotic distribution and variance-estimation result.
\begin{theorem} \label{theorem1}
  Under Assumptions~\ref{nbounded}–\ref{zex} and $H_0$, we have
\[
  \b V^{-1/2}\begin{bmatrix}
    \operatorname{JAR}_{\operatorname C}\\\operatorname{JS}_{\operatorname C}
\end{bmatrix}\overset{d}{\to}N(\b 0_2,\b I_2)\quad as\quad(n,K)\to\infty.
\]
\end{theorem}

\begin{proposition} \label{prop:thm1}
  Under Assumptions~\ref{nbounded}–\ref{zex} and $H_0$, we have
  $$\b V^{-1/2}\widehat{\b V}\b V^{-1/2}\xrightarrow{\mathbb P}\b I_2.$$
  In particular, $$\frac{\widehat{V}_{AR}}{V_{AR}}\xrightarrow{\mathbb P}1,\qquad\frac{\widehat{V}_{S}}{V_{S}}\xrightarrow{\mathbb P}1.$$

\end{proposition}
Theorem~\ref{theorem1} establishes the joint asymptotic normality of $\operatorname{JAR}_{\operatorname C}$ and $\operatorname{JS}_{\operatorname C}$ and hence the asymptotic normality of each marginal statistic. Proposition~\ref{prop:thm1} shows that $\widehat{\b V}$ is a ratio-consistent estimator of $\b V$; in particular, $\widehat V_{AR}$ and $\widehat V_S$ are ratio-consistent estimators of $V_{AR}$ and $V_S$, respectively. These results yield the following testing procedures.
\begin{definition}\label{def:AR}
The $\operatorname{JAR}_{\operatorname{C}}$ test rejects $H_{0}: \beta = \beta_{0}$ in (\ref{hypothesis}) at the significance level $\alpha \in (0,1)$ if and only if
$T_{\operatorname{JAR}} > z_\alpha$,
where $T_{\operatorname{JAR}}$ is defined in Equation~\eqref{T} and $z_\alpha$ is the upper-$\alpha$ quantile of the standard normal distribution.
\end{definition}
\begin{definition}\label{def:S}
The $\operatorname{JS}_{\operatorname{C}}$ test rejects $H_{0}: \beta = \beta_{0}$ in (\ref{hypothesis}) at the significance level $\alpha \in (0,1)$ if and only if $\lvert T_{\operatorname{JS}}\lvert > z_{\alpha/2}$,
where $T_{\operatorname{JS}}$ is defined in Equation~\eqref{T} and $z_{\alpha/2}$ is the upper-$\alpha/2$ quantile of the standard normal distribution.
\end{definition}

\subsection{Power analysis}\label{3.3}
We investigate the limiting properties of $\operatorname{JAR}_{\operatorname C}$ and $\operatorname{JS}_{\operatorname C}$ under the alternative hypothesis. We first introduce two additional assumptions.
\begin{assumption}\label{assump:poweranalysis1}
Let $\mathcal C=\sum_{g=1}^G\sum_{h\ne g}^G\boldsymbol\pi'\boldsymbol Z_{[g]}'\b W_{[g,h]}\boldsymbol Z_{[h]}\boldsymbol\pi=(\b Z\b\pi)'\b W(\b Z\b\pi)$. Suppose that $\operatorname{tr}(\boldsymbol P^2)/\mathcal C^2\to0$.
\end{assumption}
\begin{assumption}\label{assump:poweranalysis2}
Suppose that, for a fixed constant $\bar c<1$,
\[
\frac{\sum_{g=1}^G\b\pi'\b Z_{[g]}'\b P_{[g,g]}\b Z_{[g]}\b\pi}{\b\pi'\b Z'\b P\b Z\b\pi}\leq\bar c.
\]
\end{assumption}

Assumption~\ref{assump:poweranalysis1} prevents the signal $\mathcal C$ from being too small. When $\b P=\b P^*$, it reduces to $K/\mathcal C^2\to0$, as considered in \citet{Matsushita2024}.
Assumption~\ref{assump:poweranalysis2} prevents the signal from being concentrated entirely in the cluster-diagonal terms and ensures that the first-stage identification strength before and after deleting the cluster-diagonal blocks is of the same order. When $\b P=\b P^*$, $\b P^*\b Z\b\pi=\b Z\b\pi$, and the standard cluster leverage condition $\max_g\|\b P^*_{[g,g]}\|_2\leq\bar c<1$ gives
\[
\sum_{g=1}^G\b\pi'\b Z_{[g]}'\b P^*_{[g,g]}\b Z_{[g]}\b\pi
\leq\bar c\sum_{g=1}^G\|\b Z_{[g]}\b\pi\|_2^2
=\bar c\,\b\pi'\b Z'\b P^*\b Z\b\pi.
\]
Thus, Assumption~\ref{assump:poweranalysis2} naturally holds when $\b P=\b P^*$.

We now present the asymptotic power of $\operatorname{JAR}_{\operatorname{C}}$ and $\operatorname{JS}_{\operatorname{C}}$ tests in the following theorems.

\begin{theorem}\label{alter:AR}
    Under Assumptions~\ref{nbounded}--\ref{assump:poweranalysis2} and the alternative hypothesis $H_{1n}:\beta=\beta_{0}+\Delta_n$, as $(n,K)\to\infty$, define
    \[
    a_{\operatorname{JAR},n}=\left(\frac{\sqrt{K V_{AR}}}{\mathcal C}\right)^{1/2}\asymp\frac{\{\operatorname{tr}(\b P^2)\}^{1/4}}{\mathcal C^{1/2}}.
    \]
    Then
    \begin{enumerate}
        \item[(i)] If $\Delta_n=\Delta\neq0$ is fixed, $\mathbb P(T_{\operatorname{JAR}}>z_{\alpha})\to1$.
        \item[(ii)] If $\Delta_n\to0$ and $|\Delta_n|/a_{\operatorname{JAR},n}\to\infty$, then $\mathbb P(T_{\operatorname{JAR}}>z_{\alpha})\to1$.
        \item[(iii)] For fixed $c\in\mathbb R$, if $\Delta_n=c\,a_{\operatorname{JAR},n}$, then $T_{\operatorname{JAR}}\xrightarrow{d} N(c^2,1)$ and
        \[
        \mathbb P(T_{\operatorname{JAR}}>z_\alpha)\to1-\Phi(z_\alpha-c^2).
        \]
    \end{enumerate}
\end{theorem}

\begin{theorem}\label{alter:S}
 Under Assumptions~\ref{nbounded}--\ref{assump:poweranalysis2} and the alternative hypothesis $H_{1n}:\beta=\beta_{0}+\Delta_n$, as $(n,K)\to\infty$, define
 \[
 a_{\operatorname{JS},n}=\frac{\sqrt{nV_S}}{\mathcal C}\asymp\frac{\{\operatorname{tr}(\b P^2)+\|\b W\b Z\b\pi\|_2^2\}^{1/2}}{\mathcal C}.
 \]
 Then
\begin{enumerate}
    \item[(i)] If $\Delta_n=\Delta\neq0$ is fixed, $\mathbb P(\lvert T_{\operatorname{JS}}\rvert>z_{\alpha/2})\to1$.
    \item[(ii)] If $\Delta_n\to0$ and $|\Delta_n|/a_{\operatorname{JS},n}\to\infty$, then $\mathbb P(\lvert T_{\operatorname{JS}}\rvert>z_{\alpha/2})\to1$.
    \item[(iii)] For fixed $c\in\mathbb R$, if $\Delta_n=c\,a_{\operatorname{JS},n}$, then $T_{\operatorname{JS}}\xrightarrow{d} N(c,1)$ and
    \[
    \mathbb P(\lvert T_{\operatorname{JS}}\rvert>z_{\alpha/2})\to1-\Phi(z_{\alpha/2}-c)+\Phi(-z_{\alpha/2}-c).
    \]
\end{enumerate}
\end{theorem}
Theorems~\ref{alter:AR} and~\ref{alter:S} show that both tests are consistent against fixed alternatives and against shrinking alternatives above their respective detection boundaries.

\subsection{Cauchy combination of AR and score tests}\label{3.4}
The preceding theoretical results show that JAR and JS have different local detection abilities. Theorems~\ref{alter:AR} and~\ref{alter:S} establish that JS has a smaller local detection boundary than JAR and can therefore detect local alternatives closer to the null. Moreover, their leading noncentral terms respond differently to departures from the null: the response is quadratic in the deviation for JAR and linear for JS. However, the faster local detection rate does not imply that JS has higher power across all alternative regions. The simulations in Section~\ref{sec:simulation} show that, in some weak-instrument designs, JS performs better at alternatives near the null, whereas JAR has higher power at more distant alternatives.

Thus, relying on either test alone may fail to provide good detection ability across different alternative regions. We consider combining JAR and JS to exploit their respective power advantages and use the Cauchy method to combine their marginal $p$-values. Compared with Fisher's method, which accumulates evidence through a logarithmic transformation, the heavy-tailed Cauchy transformation places greater emphasis on small marginal $p$-values and is therefore well suited to settings in which one component test may provide the main evidence against the null. In addition, this method retains the individual JAR and JS tests and their respective one-sided and two-sided rejection rules, combining them through a common $p$-value transformation. We establish the corresponding tail approximation and power results for this setting below. Following the Cauchy combination construction of \citet{liu2020cauchy}, we define the following statistic:
\begin{equation}\label{CC}
    T_{\operatorname{CC}}=\dfrac12\tan\{\pi(0.5-p_{\operatorname{JAR}})\}+\dfrac12\tan\{\pi(0.5-p_{\operatorname{JS}})\},
\end{equation}
where $p_{\operatorname{JAR}}=1-\Phi(T_{\operatorname{JAR}})$ and $p_{\operatorname{JS}}=2\{1-\Phi(|T_{\operatorname{JS}}|)\}$ are the marginal $p$-values defined by the JAR and JS tests, respectively. Existing work establishes theory for Cauchy and other heavy-tailed combination procedures under dependent $p$-values and further studies combinations involving one- and two-sided $p$-values \citep{liu2020cauchy,gui2025aggregating}. The present combination contains a one-sided JAR $p$-value and a two-sided JS $p$-value, while the two standardized statistics are only asymptotically jointly Gaussian and their correlation may vary with the sample size. We therefore establish the required small-tail approximation for this setting.
\begin{proposition} \label{prop:CC}
 Under Assumptions~\ref{nbounded}–\ref{zex} and $H_0$, we have
\begin{equation*}
\lim_{\alpha\downarrow0}\limsup_{n,K\to\infty}
\left|\frac{\mathbb P(T_{\operatorname{CC}}>t_\alpha)}{\alpha}-1\right|=0,
\end{equation*}
where $t_\alpha$ denotes the upper-$\alpha$ quantile of the standard Cauchy distribution.
\end{proposition}
Proposition \ref{prop:CC} provides asymptotic justification, in the small-tail regime, for using standard Cauchy critical values. The finite-sample accuracy of this approximation at conventional significance levels is assessed in Section~\ref{sec:simulation}. We then define the Cauchy combination test as follows:
\begin{definition}\label{def:CC}
The $\operatorname{CC}$ test rejects $H_{0}: \beta = \beta_{0}$ in (\ref{hypothesis}) at the nominal significance level $\alpha\in (0,1)$ if and only if
$T_{\operatorname{CC}}>t_\alpha$.
\end{definition}

We next investigate the power of the CC test. Proposition~\ref{prop:CCPA} shows that the test is consistent under fixed alternatives and remains consistent throughout the shrinking-alternative region in which JS is consistent. Thus, combining JAR with JS through the Cauchy construction does not sacrifice the local consistency rate established for JS.
\begin{proposition}\label{prop:CCPA}
Under Assumptions~\ref{nbounded}--\ref{assump:poweranalysis2} and the alternative hypothesis $H_{1n}:\beta=\beta_{0}+\Delta_n$, as $(n,K)\to\infty$,
\begin{enumerate}
    \item[(i)] if $\Delta_n=\Delta\neq0$ is fixed, then $\mathbb P(T_{\operatorname{CC}}>t_{\alpha})\to1$;
    \item[(ii)] if $\Delta_n\to0$ and $|\Delta_n|/a_{\operatorname{JS},n}\to\infty$, then $\mathbb P(T_{\operatorname{CC}}>t_{\alpha})\to1$.
\end{enumerate}
\end{proposition}

\section{Simulation studies}\label{sec:simulation}
In this section, we use Monte Carlo simulations to examine the finite-sample performance of the proposed methods. The data-generating process is based on model~\eqref{babymodel} and is adapted from \citet{Matsushita2024}. We fix the sample size at $n=500$, the number of clusters at $G=50$, and the cluster size at $n_g=10$ for every cluster.

The instruments $\b Z$ and the errors $\b\eta$ and $\b\varepsilon$ each contain a cluster-common component and an idiosyncratic component. For each cluster $g$ and observation $i=1,\ldots,n_g$, the superscripts $c$ and $in$ denote the cluster-common and idiosyncratic components, respectively. The parameter $\zeta$ controls within-cluster dependence, $h$ controls heteroskedasticity, and $\rho$ controls the correlation between the structural and first-stage errors. Specifically, we assume $\b z_{i,[g]}=(z_{1,i,[g]},z_{1,i,[g]}^2,\b z_{2,i,[g]})$, where $z_{1,i,[g]}= \sqrt{\zeta}z_{1,[g]}^{c}+\sqrt{1-\zeta}z_{1,i,[g]}^{in}$ with $z_{1,[g]}^c,z_{1,i,[g]}^{in}\sim N(0,1)$, and $\b z_{2,i,[g]}= \sqrt{\zeta}\b z_{2,[g]}^{c}+\sqrt{1-\zeta}\b z_{2,i,[g]}^{in}$ with $\b z_{2,[g]}^c\sim N(\b0_{K-2},\b\Sigma)$ and $\b z_{2,i,[g]}^{in}\sim N(\b 0_{K-2},\b I_{K-2})$. The $(a,b)$-th element of $\b\Sigma$ is $\b\Sigma_{ab}=0.9^{|a-b|}$. Similarly, we define $\varepsilon_{i,[g]}=(1+h z_{1,i,[g]})(\sqrt{\zeta}\varepsilon_{[g]}^{c}+\sqrt{1-\zeta}\varepsilon_{i,[g]}^{in})$ and $\eta_{i,[g]}=\rho\varepsilon_{i,[g]}+\sqrt{1-\rho^2}(\sqrt{\zeta}\eta_{[g]}^{c}+\sqrt{1-\zeta}\eta_{i,[g]}^{in})$, where $\varepsilon_{[g]}^c,\varepsilon_{i,[g]}^{in},\eta_{[g]}^c,\eta_{i,[g]}^{in}\sim N(0,1)$.

For $\b\pi$ in model~\eqref{babymodel}, let $\b\pi=m\b 1_K$ with $m>0$. We characterize instrument strength through the concentration parameter
\[
\mu^2=\frac{\b\pi\T\Z\T\Z\b\pi}{n_g\var(\eta_{i,[g]})}=m^2\frac{\b 1_K\T\Z\T\Z\b 1_K}{n_g\var(\eta_{i,[g]})}.
\]
For each specified value of $\mu^2$, we determine the corresponding $m$ and hence $\b\pi$.

In addition to the proposed $\operatorname{JAR}_{\operatorname{C}}$, $\operatorname{JS}_{\operatorname{C}}$, and $\operatorname{CC}$ tests, we consider the cluster jackknife AR and cluster jackknife score tests of \citet{ligtenberg2023inference}, denoted by $\operatorname{AR}_{\operatorname{CLJ}}$ and $\operatorname{S}_{\operatorname{CLJ}}$, respectively. When the conventional projection matrix $\b P^*=\b Z(\b Z'\b Z)^{-1}\b Z'$ is well defined, their statistics are
\[
\operatorname{AR}_{\operatorname{CLJ}}=\frac{1}{\sqrt K}\sum_{g=1}^G\sum_{h\ne g}^G\b e_{[g]}'\b P^*_{[g,h]}\b e_{[h]}
\]
and
\[
\operatorname{S}_{\operatorname{CLJ}}=\frac{1}{\sqrt n}\sum_{g=1}^G\sum_{h\ne g}^G\b x_{[g]}'\b P^*_{[g,h]}\b e_{[h]}.
\]
Because both rely on $(\b Z'\b Z)^{-1}$, they cannot be computed when $\b Z'\b Z$ is non-invertible. Accordingly, in designs with $K>n$, we report results only for $\operatorname{JAR}_{\operatorname{C}}$, $\operatorname{JS}_{\operatorname{C}}$, and $\operatorname{CC}$. All reported results are based on $2{,}000$ Monte Carlo replications. All tests use the nominal significance level $\alpha=0.05$ and test $H_0:\beta=1$. The simulations at this conventional significance level also assess the finite-sample performance of the Cauchy tail approximation in Proposition~\ref{prop:CC}.

\subsection{Size analysis}
To examine finite-sample size across instrument dimensions, we consider $K=10$, $50$, $100$, $300$, $490$, $600$, and $800$ and set $\zeta=0.8$ and $\rho=0.2$. We consider $h\in\{0,2\}$ to compare homoskedastic and heteroskedastic designs and $\mu^2\in\{20,120\}$ to represent different instrument strengths. Tables~\ref{tab:size-h0} and~\ref{tab:size-h2} report the empirical rejection frequencies of the five tests at the nominal significance level $0.05$.

For the three proposed tests, the rejection frequencies of $\operatorname{JAR}_{\operatorname{C}}$, $\operatorname{JS}_{\operatorname{C}}$, and $\operatorname{CC}$ remain generally close to the nominal level across the values of $K$, $\mu^2$, and $h$ considered here. The $\operatorname{JAR}_{\operatorname{C}}$ test exhibits mild over-rejection in some designs, whereas the $\operatorname{JS}_{\operatorname{C}}$ test is relatively conservative in some cases, particularly under heteroskedasticity. The rejection frequencies of $\operatorname{CC}$ are generally stable. The rejection frequencies of $\operatorname{AR}_{\operatorname{CLJ}}$ and $\operatorname{S}_{\operatorname{CLJ}}$ follow patterns broadly similar to those of $\operatorname{JAR}_{\operatorname{C}}$ and $\operatorname{JS}_{\operatorname{C}}$, respectively. As $K$ approaches $n$, however, $\operatorname{AR}_{\operatorname{CLJ}}$ becomes markedly conservative, while $\operatorname{S}_{\operatorname{CLJ}}$ does not display the same decline. When $K>n$, the two tests cannot be computed because $\b Z'\b Z$ is non-invertible. Thus, the three proposed tests remain well defined when the conventional projection-matrix-based tests are undefined.

\begin{center}
    Tables \ref{tab:size-h0} and \ref{tab:size-h2} should be here.
\end{center}

\subsection{Power analysis}
To compare finite-sample power, we consider $K\in\{30,300,600\}$, corresponding to low-, medium-, and high-dimensional instrument designs. We continue to set $\zeta=0.8$ and $\rho=0.2$ and consider $h\in\{0,2\}$ and $\mu^2\in\{20,120\}$. When $K=30$ or $K=300$, we compare $\operatorname{JAR}_{\operatorname{C}}$, $\operatorname{JS}_{\operatorname{C}}$, $\operatorname{CC}$, $\operatorname{AR}_{\operatorname{CLJ}}$, and $\operatorname{S}_{\operatorname{CLJ}}$. When $K=600>n$, the conventional projection matrix used by $\operatorname{AR}_{\operatorname{CLJ}}$ and $\operatorname{S}_{\operatorname{CLJ}}$ is not defined, so we report only $\operatorname{JAR}_{\operatorname{C}}$, $\operatorname{JS}_{\operatorname{C}}$, and $\operatorname{CC}$. Figures~\ref{fig:power:h=0,k=30}--\ref{fig:power:h=2,k=600} present the corresponding empirical power curves.

\begin{center}
    Figure \ref{fig:power:h=0,k=30} should be here.
\end{center}
\begin{center}
    Figure \ref{fig:power:h=2,k=30} should be here.
\end{center}

Figure~\ref{fig:power:h=0,k=30} reports the homoskedastic ($h=0$), low-dimensional ($K=30$) results. When $\mu^2=20$, $\operatorname{JAR}_{\operatorname{C}}$ has slightly higher power than $\operatorname{JS}_{\operatorname{C}}$, $\operatorname{CC}$ remains close to $\operatorname{JAR}_{\operatorname{C}}$, and $\operatorname{AR}_{\operatorname{CLJ}}$ and $\operatorname{S}_{\operatorname{CLJ}}$ have slightly lower power. When $\mu^2=120$, the tests have nearly identical power except that $\operatorname{AR}_{\operatorname{CLJ}}$ is slightly lower. Figure~\ref{fig:power:h=2,k=30} reports the corresponding heteroskedastic results. Compared with Figure~\ref{fig:power:h=0,k=30}, power declines slightly, but the main patterns remain the same.

\begin{center}
    Figure \ref{fig:power:h=0,k=300} should be here.
\end{center}
\begin{center}
    Figure \ref{fig:power:h=2,k=300} should be here.
\end{center}

Figure~\ref{fig:power:h=0,k=300} reports the homoskedastic ($h=0$), medium-dimensional ($K=300$) results. When $\mu^2=20$, $\operatorname{JS}_{\operatorname{C}}$ has higher power at some alternatives near the null, whereas $\operatorname{JAR}_{\operatorname{C}}$ has higher power at more distant alternatives. The power of $\operatorname{CC}$ remains close to the higher power of the two component tests. When $\mu^2=120$, $\operatorname{JS}_{\operatorname{C}}$ has higher power throughout the non-null values considered, and $\operatorname{CC}$ remains close to it. $\operatorname{AR}_{\operatorname{CLJ}}$ has substantially lower power for both instrument strengths; $\operatorname{S}_{\operatorname{CLJ}}$ also has lower power than $\operatorname{JS}_{\operatorname{C}}$, although the difference is smaller when $\mu^2=120$. Figure~\ref{fig:power:h=2,k=300} reports the corresponding heteroskedastic results. Power declines relative to Figure~\ref{fig:power:h=0,k=300}, but the main patterns remain the same.

\begin{center}
    Figure \ref{fig:power:h=0,k=600} should be here.
\end{center}
\begin{center}
    Figure \ref{fig:power:h=2,k=600} should be here.
\end{center}

Figure~\ref{fig:power:h=0,k=600} reports the homoskedastic ($h=0$), high-dimensional ($K=600$) results, for which only $\operatorname{JAR}_{\operatorname{C}}$, $\operatorname{JS}_{\operatorname{C}}$, and $\operatorname{CC}$ are compared. When $\mu^2=20$, $\operatorname{JS}_{\operatorname{C}}$ has higher power at some alternatives near the null, whereas $\operatorname{JAR}_{\operatorname{C}}$ has higher power at more distant alternatives. When $\mu^2=120$, $\operatorname{JS}_{\operatorname{C}}$ has higher power throughout the non-null values considered. In both cases, $\operatorname{CC}$ remains close to the component test with higher power. Figure~\ref{fig:power:h=2,k=600} reports the corresponding heteroskedastic results. Power declines relative to Figure~\ref{fig:power:h=0,k=600}, but the main patterns remain the same.

Overall, the three proposed tests have broadly similar power in the low-dimensional designs. In the medium- and high-dimensional designs, the relative power of $\operatorname{JAR}_{\operatorname{C}}$ and $\operatorname{JS}_{\operatorname{C}}$ varies with instrument strength and the alternative region: under weak instruments, $\operatorname{JS}_{\operatorname{C}}$ has an advantage at some alternatives near the null, whereas $\operatorname{JAR}_{\operatorname{C}}$ has an advantage at several more distant alternatives; under strong instruments, $\operatorname{JS}_{\operatorname{C}}$ generally has higher power. The power of $\operatorname{CC}$ remains close to the better-performing component test across these designs.

\section{Empirical application}\label{sec:empirical}
In this section, we use real data to examine the empirical performance of the proposed $\operatorname{JAR}_{\operatorname{C}}$, $\operatorname{JS}_{\operatorname{C}}$, and $\operatorname{CC}$ tests and compare them with the $\operatorname{AR}_{\operatorname{CLJ}}$ and $\operatorname{S}_{\operatorname{CLJ}}$ tests. We employ an IV regression model to study the effect of female leadership on the probability that a country is involved in a war. The data are obtained from the replication materials of \citet{dube2020queens} and are also used by \citet{ligtenberg2023inference}. The model is
\begin{equation*}
    \begin{aligned}
    \b y &= \beta \b x + \b R\b \delta + \b\varepsilon, \\
    \b x &= \b Z\b \pi + \b R\b \gamma + \b \eta,
\end{aligned}
\end{equation*}
where $\boldsymbol\delta$ and $\boldsymbol\gamma$ are the corresponding coefficient vectors on the exogenous controls. The vector $\boldsymbol y\in\mathbb R^{3586}$ indicates whether the corresponding polity--year observation is at war, $\boldsymbol x\in\mathbb R^{3586}$ indicates whether that observation is ruled by a female leader, and $\beta$ measures the effect of female leadership on the probability of war. The matrix $\boldsymbol Z\in\mathbb R^{3586\times2}$ contains two baseline instruments indicating whether the previous ruler had a male firstborn child and whether the previous ruler had a sister. These instruments are related to female leadership and, conditional on the other covariates, are assumed not to affect the probability of war directly.

The matrix $\boldsymbol R\in\mathbb R^{3586\times117}$ contains exogenous controls. We residualize $\boldsymbol x$, $\boldsymbol y$, and $\boldsymbol Z$ using $\boldsymbol M_{\boldsymbol R}=\boldsymbol I-\boldsymbol R(\boldsymbol R'\boldsymbol R)^{-1}\boldsymbol R'$. Our asymptotic analysis treats the control dimension as fixed; under standard regularity conditions, the cross-cluster dependence induced by this residualization is asymptotically negligible.

To examine a high-dimensional instrument setting, we expand the instrument set using interactions constructed from the first 20 controls, yielding 462 instruments. Related instrument-expansion constructions are also used by \citet{blandhol2022tsls} and \citet{Dovi}. Finally, the data are clustered at the reign level, yielding 176 clusters; the largest cluster contains 66 observations and the smallest contains one observation.

\begin{table}[h!]
\centering
\caption{$95\%$ confidence intervals (CIs) for $\beta$ when $K=2$.}
\label{tab:low}
\footnotesize
\begin{tabular*}{\textwidth}{@{\extracolsep{\fill}}lccccc}
\toprule
 & \multicolumn{5}{c}{\textbf{Methods}} \\
\cmidrule(lr){2-6}
   & $\boldsymbol{\mathrm{JAR}}_{\boldsymbol{\mathrm{C}}}$& $\boldsymbol{\mathrm{JS}}_{\boldsymbol{\mathrm{C}}}$ & \textbf{CC} & $\boldsymbol{\mathrm{AR}}_{\boldsymbol{\mathrm{CLJ}}}$ & $\boldsymbol{\mathrm{S}}_{\boldsymbol{\mathrm{CLJ}}}$
 \\
\midrule
CIs
& $[0.169, 0.765]$
& $[0.109, 0.885]$
& $[0.154, 0.795]$
& $[0.169, 0.772]$
& $[0.102, 0.885]$\\
Length
& 0.596
& 0.776
& 0.641
& 0.603
& 0.783\\
\bottomrule
\end{tabular*}
\end{table}

\begin{table}[h!]
\centering
\caption{$95\%$ confidence intervals (CIs) for $\beta$ when $K=462$.}
\label{tab:high}
\footnotesize
\begin{tabular*}{\textwidth}{@{\extracolsep{\fill}}lccc}
\toprule
 & \multicolumn{3}{c}{\textbf{Methods}} \\
\cmidrule(lr){2-4}
 & $\boldsymbol{\mathrm{JAR}}_{\boldsymbol{\mathrm{C}}}$ & $\boldsymbol{\mathrm{JS}}_{\boldsymbol{\mathrm{C}}}$ & \textbf{CC} \\
\midrule
CIs
& $[0.132, 0.870]$
& $[-0.170, 1.225]$
& $[0.011, 1.021]$ \\
Length
& 0.738
& 1.395
& 1.010\\
\bottomrule
\end{tabular*}
\end{table}

Tables~\ref{tab:low} and~\ref{tab:high} report the $95\%$ confidence intervals obtained by inverting the tests for $K=2$ and $K=462$, respectively. In the low-dimensional setting, the five confidence intervals are broadly similar and all are strictly positive. The intervals from $\operatorname{JAR}_{\operatorname{C}}$ and $\operatorname{JS}_{\operatorname{C}}$ are slightly shorter than those from $\operatorname{AR}_{\operatorname{CLJ}}$ and $\operatorname{S}_{\operatorname{CLJ}}$, respectively, while the $\operatorname{CC}$ interval lies between the intervals from $\operatorname{JAR}_{\operatorname{C}}$ and $\operatorname{JS}_{\operatorname{C}}$.

In the high-dimensional setting, $\boldsymbol Z'\boldsymbol Z$ is not full rank, so the projection-matrix-based $\operatorname{AR}_{\operatorname{CLJ}}$ and $\operatorname{S}_{\operatorname{CLJ}}$ tests cannot be computed, whereas $\operatorname{JAR}_{\operatorname{C}}$, $\operatorname{JS}_{\operatorname{C}}$, and $\operatorname{CC}$ remain computable. Compared with the low-dimensional setting, the confidence intervals from $\operatorname{JAR}_{\operatorname{C}}$ and $\operatorname{JS}_{\operatorname{C}}$ are wider. The conclusions from the three tests are not identical: the $95\%$ confidence intervals from $\operatorname{JAR}_{\operatorname{C}}$ and $\operatorname{CC}$ are $[0.132,0.870]$ and $[0.011,1.021]$, respectively, and both exclude zero, whereas the interval from $\operatorname{JS}_{\operatorname{C}}$, $[-0.170,1.225]$, contains zero. Thus, $\operatorname{JAR}_{\operatorname{C}}$ and $\operatorname{CC}$ continue to support a positive effect of female leadership on the probability of war in the high-dimensional instrument setting, whereas $\operatorname{JS}_{\operatorname{C}}$ cannot reject a zero effect in that setting.

\section{Conclusions}\label{sec:conclusion}
This paper studies inference in high-dimensional IV models with clustered data, allowing for weak instruments, heteroskedasticity, and a number of instruments that exceeds the sample size. By normalizing the instruments column by column, we construct a matrix that does not require inversion of $\boldsymbol Z'\boldsymbol Z$ and propose the JAR and JS tests after removing its cluster-diagonal blocks. We establish the joint asymptotic normality of the two statistics under the null hypothesis and the consistency of the corresponding variance estimators, and we study their asymptotic power under fixed and shrinking alternatives. The two tests have different local detection boundaries and different forms of leading noncentral signal, reflecting their distinct detection abilities across alternative regions.

Motivated by this complementarity, we further construct a Cauchy combination test and establish the required small-tail asymptotic approximation for the combination of the one-sided JAR and two-sided JS $p$-values under a correlation structure that may vary with the sample size. The combination test is consistent under fixed alternatives and retains the local consistency rate of JS under shrinking alternatives. The simulations show that JAR, JS, and CC generally control size well in the designs considered. The relative power of JAR and JS varies with instrument strength and the alternative region, while the power of CC is generally close to that of the better-performing component test. In the empirical application, when the instrument set is expanded to $K=462$, the comparison tests based on the conventional projection matrix cannot be computed, whereas the three proposed tests remain feasible. The confidence intervals from JAR and CC exclude a zero effect, while the interval from JS contains zero.

\section*{Conflict of interest}
The authors declare no competing interests.

\section*{Declaration of generative AI use}
During the preparation of this work, the authors used ChatGPT (OpenAI) to assist with English-language editing, including grammar and readability. All suggestions were reviewed and revised by the authors, who take full responsibility for the final content of the manuscript.

\bibliographystyle{elsarticle-harv}
\bibliography{ref}

\section*{Tables and figures}
\begin{table}[p]
\centering
\caption{Empirical rejection frequencies (in percent) under homoskedasticity ($h=0$).}
\label{tab:size-h0}
\small
\setlength{\tabcolsep}{7pt}
\renewcommand{\arraystretch}{1.05}
\begin{tabular}{ccccccc}
\toprule
$\mu^2$ & $K$ & $\operatorname{JAR}_{\operatorname C}$ & $\operatorname{JS}_{\operatorname C}$ & $\operatorname{CC}$ & $\operatorname{AR}_{\operatorname{CLJ}}$ & $\operatorname{S}_{\operatorname{CLJ}}$ \\
\midrule
20  & 10  & 6.60 & 4.60 & 5.90 & 7.00 & 4.25 \\
    & 50  & 5.65 & 4.05 & 5.35 & 5.90 & 4.15 \\
    & 100 & 6.20 & 4.40 & 5.50 & 4.85 & 4.80 \\
    & 300 & 5.40 & 3.70 & 5.00 & 4.15 & 4.80 \\
    & 490 & 6.40 & 4.20 & 5.95 & 1.55 & 4.65 \\
    & 600 & 5.30 & 4.35 & 5.10 & --   & --   \\
    & 800 & 6.40 & 4.90 & 6.05 & --   & --   \\
\addlinespace
120 & 10  & 7.90 & 5.05 & 7.35 & 6.75 & 5.00 \\
    & 50  & 7.70 & 4.85 & 6.40 & 6.30 & 4.90 \\
    & 100 & 5.90 & 5.40 & 6.30 & 3.85 & 4.40 \\
    & 300 & 5.90 & 4.15 & 5.70 & 4.15 & 4.60 \\
    & 490 & 6.40 & 4.35 & 5.65 & 1.25 & 5.25 \\
    & 600 & 5.70 & 5.25 & 6.20 & --   & --   \\
    & 800 & 5.35 & 4.65 & 5.55 & --   & --   \\
\bottomrule
\end{tabular}
\end{table}

\begin{table}[p]
\centering
\caption{Empirical rejection frequencies (in percent) under heteroskedasticity ($h=2$).}
\label{tab:size-h2}
\small
\setlength{\tabcolsep}{7pt}
\renewcommand{\arraystretch}{1.05}
\begin{tabular}{ccccccc}
\toprule
$\mu^2$ & $K$ & $\operatorname{JAR}_{\operatorname C}$ & $\operatorname{JS}_{\operatorname C}$ & $\operatorname{CC}$ & $\operatorname{AR}_{\operatorname{CLJ}}$ & $\operatorname{S}_{\operatorname{CLJ}}$ \\
\midrule
20  & 10  & 5.70 & 3.75 & 5.35 & 6.20 & 3.60 \\
    & 50  & 7.20 & 4.10 & 6.25 & 6.65 & 4.20 \\
    & 100 & 6.80 & 4.35 & 6.40 & 5.45 & 3.85 \\
    & 300 & 5.35 & 2.80 & 4.60 & 4.90 & 4.60 \\
    & 490 & 5.55 & 2.60 & 3.80 & 1.30 & 5.30 \\
    & 600 & 6.85 & 4.10 & 6.05 & --   & --   \\
    & 800 & 5.65 & 4.45 & 4.90 & --   & --   \\
\addlinespace
120 & 10  & 7.30 & 4.45 & 6.65 & 7.70 & 3.55 \\
    & 50  & 6.90 & 3.25 & 5.80 & 5.95 & 3.55 \\
    & 100 & 6.25 & 3.60 & 5.20 & 4.45 & 3.40 \\
    & 300 & 6.60 & 4.35 & 6.35 & 4.35 & 3.60 \\
    & 490 & 5.90 & 4.10 & 5.75 & 1.20 & 4.40 \\
    & 600 & 6.75 & 3.90 & 5.70 & --   & --   \\
    & 800 & 6.40 & 3.80 & 6.00 & --   & --   \\
\bottomrule
\end{tabular}
\end{table}

\setcounter{figure}{0}

\begin{figure}[h]
    \centering
    \begin{subfigure}[t]{0.45\textwidth}
        \centering
        \includegraphics[width=\linewidth]{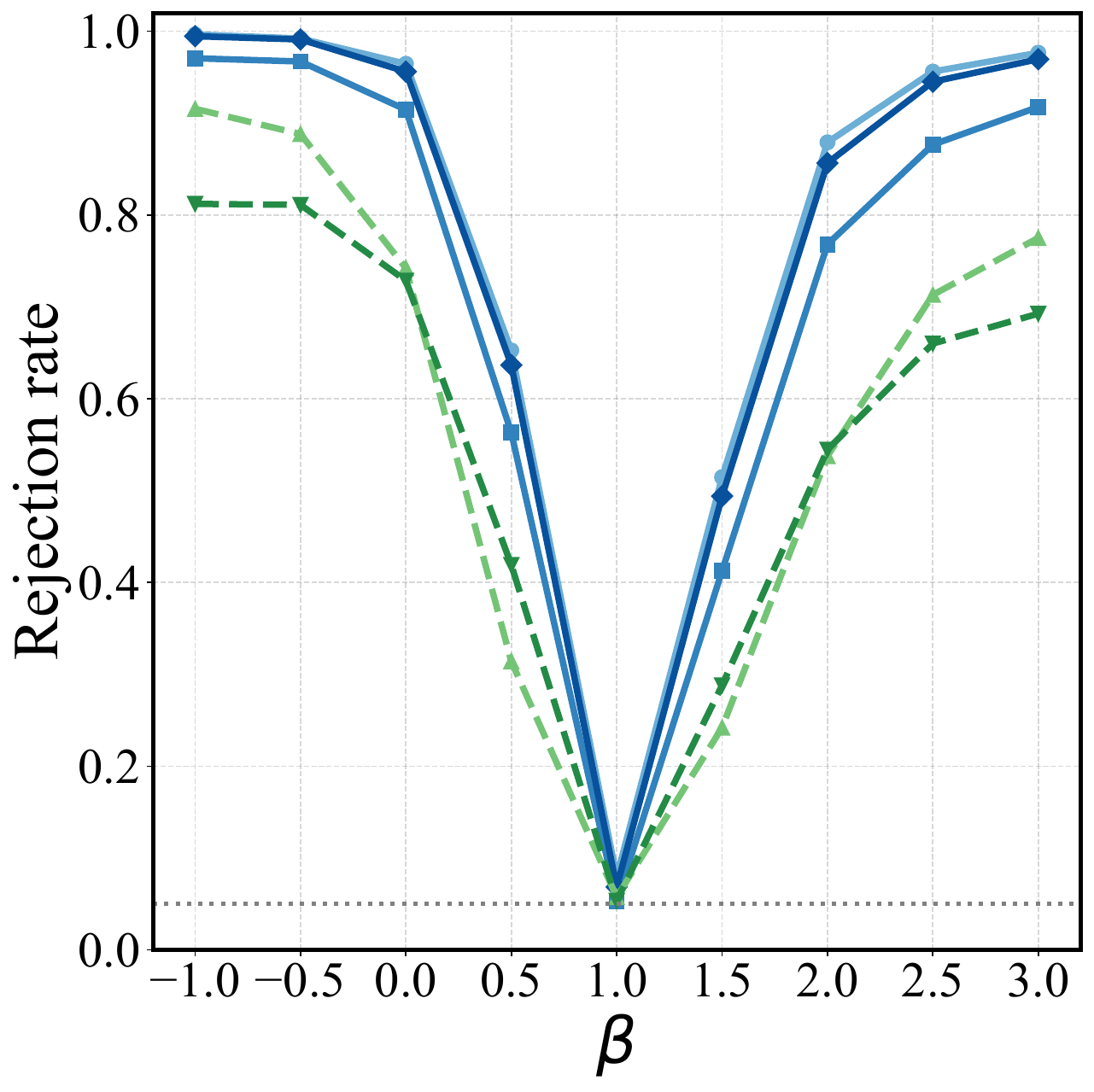}
        \caption{$h=0,\mu^2=20,K=30$}
        \label{power:weak,low}
    \end{subfigure}
    \hfill
    \begin{subfigure}[t]{0.45\textwidth}
        \centering
        \includegraphics[width=\linewidth]{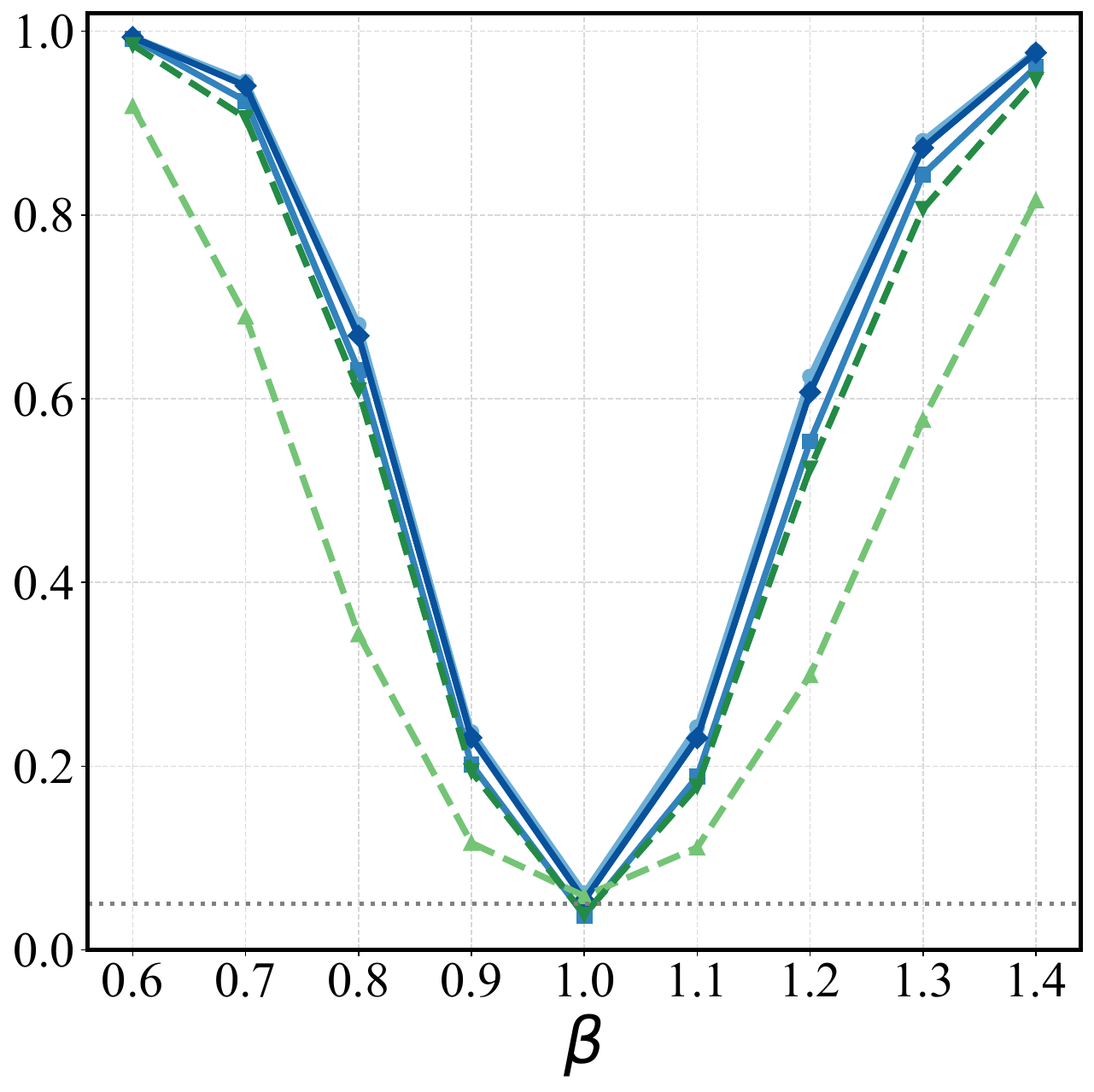}
        \caption{$h=0,\mu^2=120,K=30$}
        \label{power:strong,low}
    \end{subfigure}
    \includegraphics[width=0.6\textwidth]{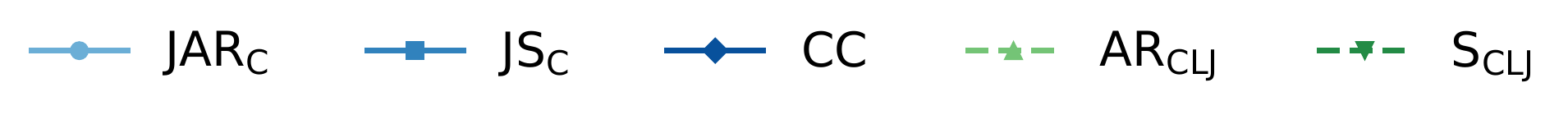}

    \caption{The rejection frequency curves under $h=0,K=30$: $\operatorname{JAR}_{\operatorname{C}}$ (light blue, solid line with filled circle markers), $\operatorname{JS}_{\operatorname{C}}$ (medium blue, solid line with filled square markers), $\operatorname{CC}$ (dark blue, solid line with filled diamond markers), $\operatorname{AR}_{\operatorname{CLJ}}$ (light green, dashed line with upward-pointing triangle markers), $\operatorname{S}_{\operatorname{CLJ}}$ (dark green, dashed line with downward-pointing triangle markers) under significance level $\alpha=0.05$.
    (a) weak IVs.
    (b) strong IVs.
    }
    \label{fig:power:h=0,k=30}
\end{figure}

\begin{figure}[h]
    \centering
    \begin{subfigure}[t]{0.45\textwidth}
        \centering
        \includegraphics[width=\linewidth]{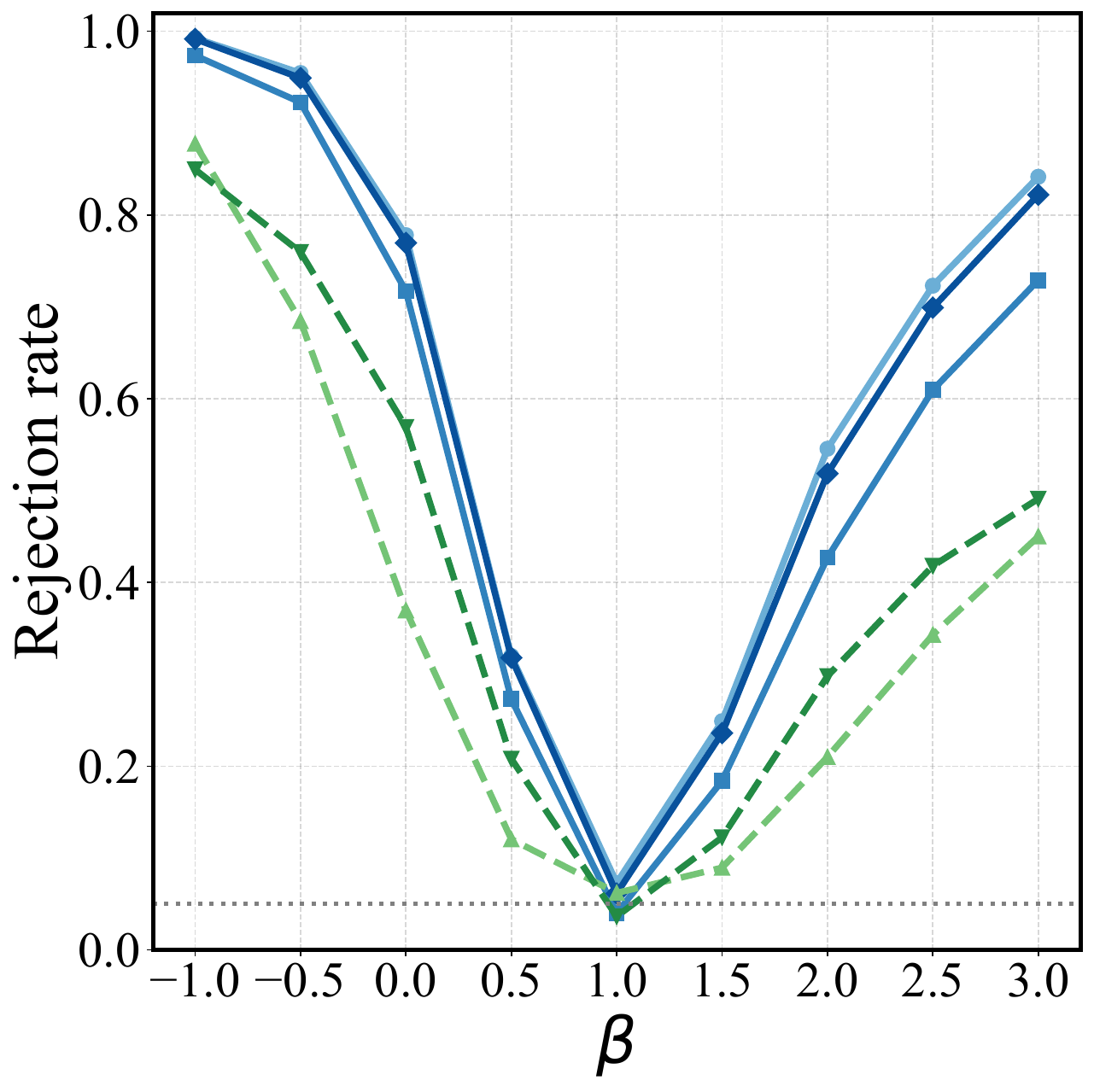}
        \caption{$h=2,\mu^2=20,K=30$}
        \label{power:yi,weak,low}
    \end{subfigure}
    \hfill
    \begin{subfigure}[t]{0.45\textwidth}
        \centering
        \includegraphics[width=\linewidth]{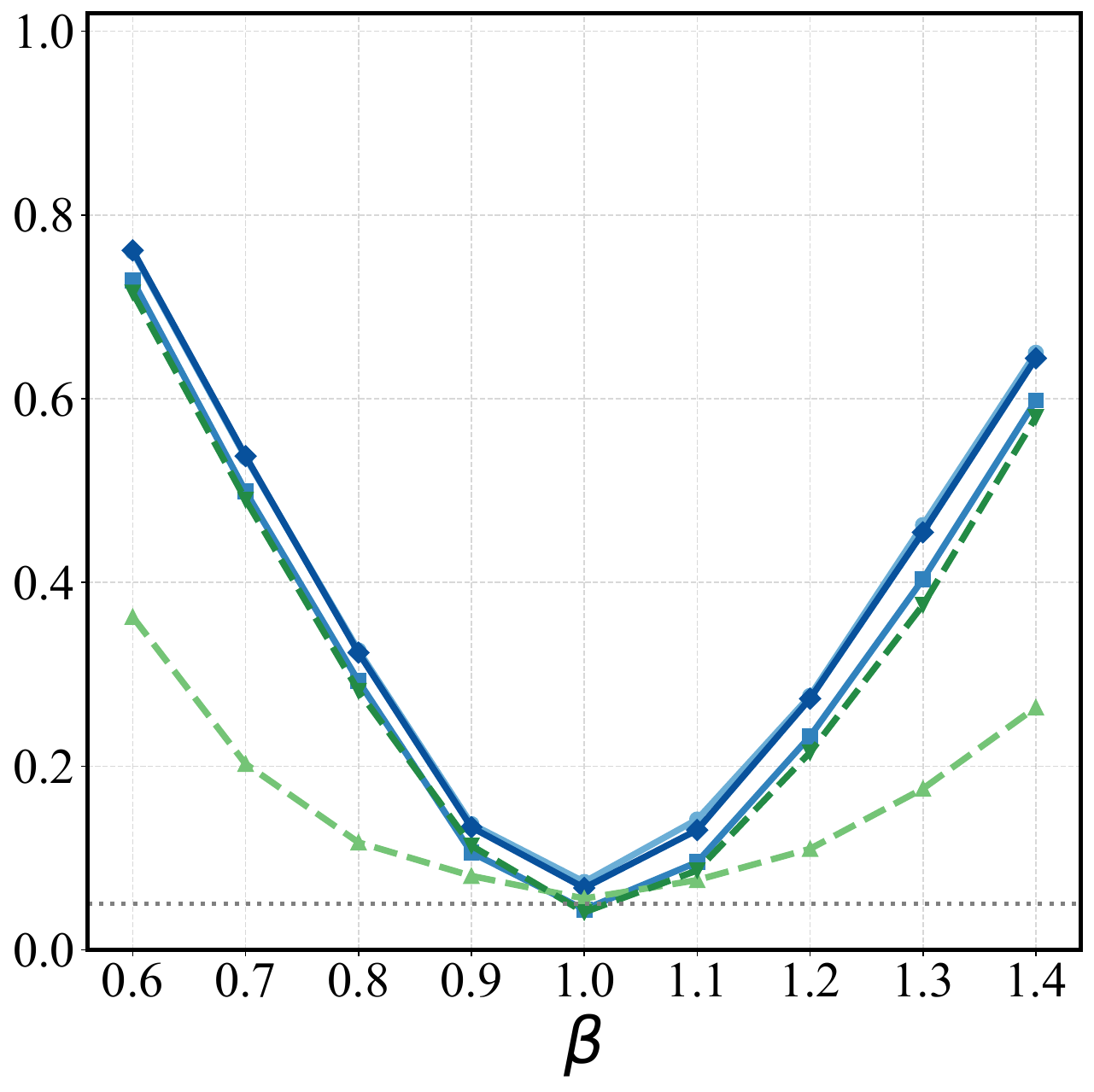}
        \caption{$h=2,\mu^2=120,K=30$}
        \label{power:yi,strong,low}
    \end{subfigure}
    \includegraphics[width=0.6\textwidth]{figures/legend.pdf}

    \caption{The rejection frequency curves under $h=2,K=30$: $\operatorname{JAR}_{\operatorname{C}}$ (light blue, solid line with filled circle markers), $\operatorname{JS}_{\operatorname{C}}$ (medium blue, solid line with filled square markers), $\operatorname{CC}$ (dark blue, solid line with filled diamond markers), $\operatorname{AR}_{\operatorname{CLJ}}$ (light green, dashed line with upward-pointing triangle markers), $\operatorname{S}_{\operatorname{CLJ}}$ (dark green, dashed line with downward-pointing triangle markers) under significance level $\alpha=0.05$.
    (a) weak IVs.
    (b) strong IVs.
    }
    \label{fig:power:h=2,k=30}
\end{figure}
\begin{figure}[h]
    \centering
    \begin{subfigure}[t]{0.45\textwidth}
        \centering
        \includegraphics[width=\linewidth]{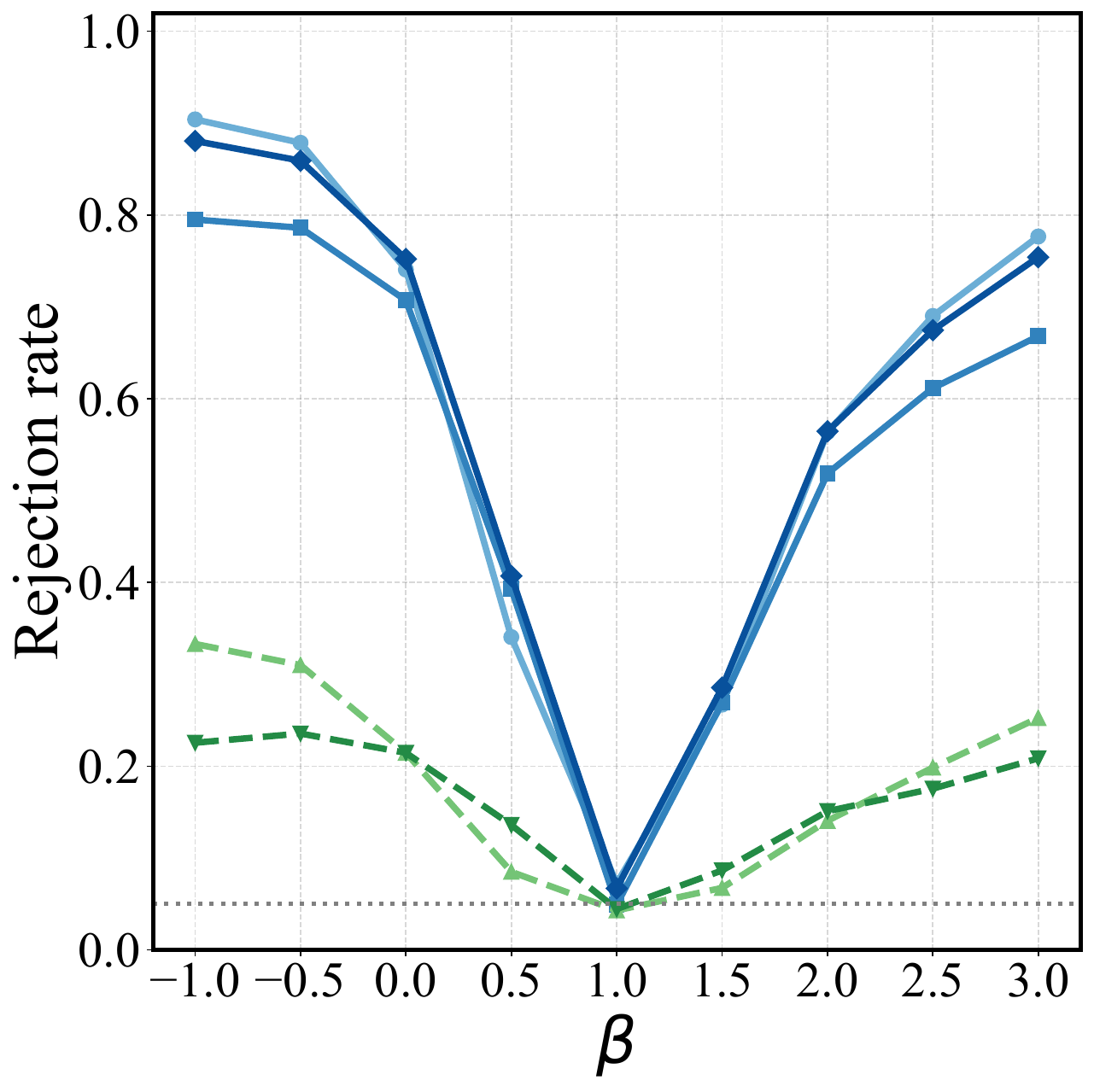}
        \caption{$h=0,\mu^2=20,K=300$}
        \label{power:weak,medium}
    \end{subfigure}
    \hfill
    \begin{subfigure}[t]{0.45\textwidth}
        \centering
        \includegraphics[width=\linewidth]{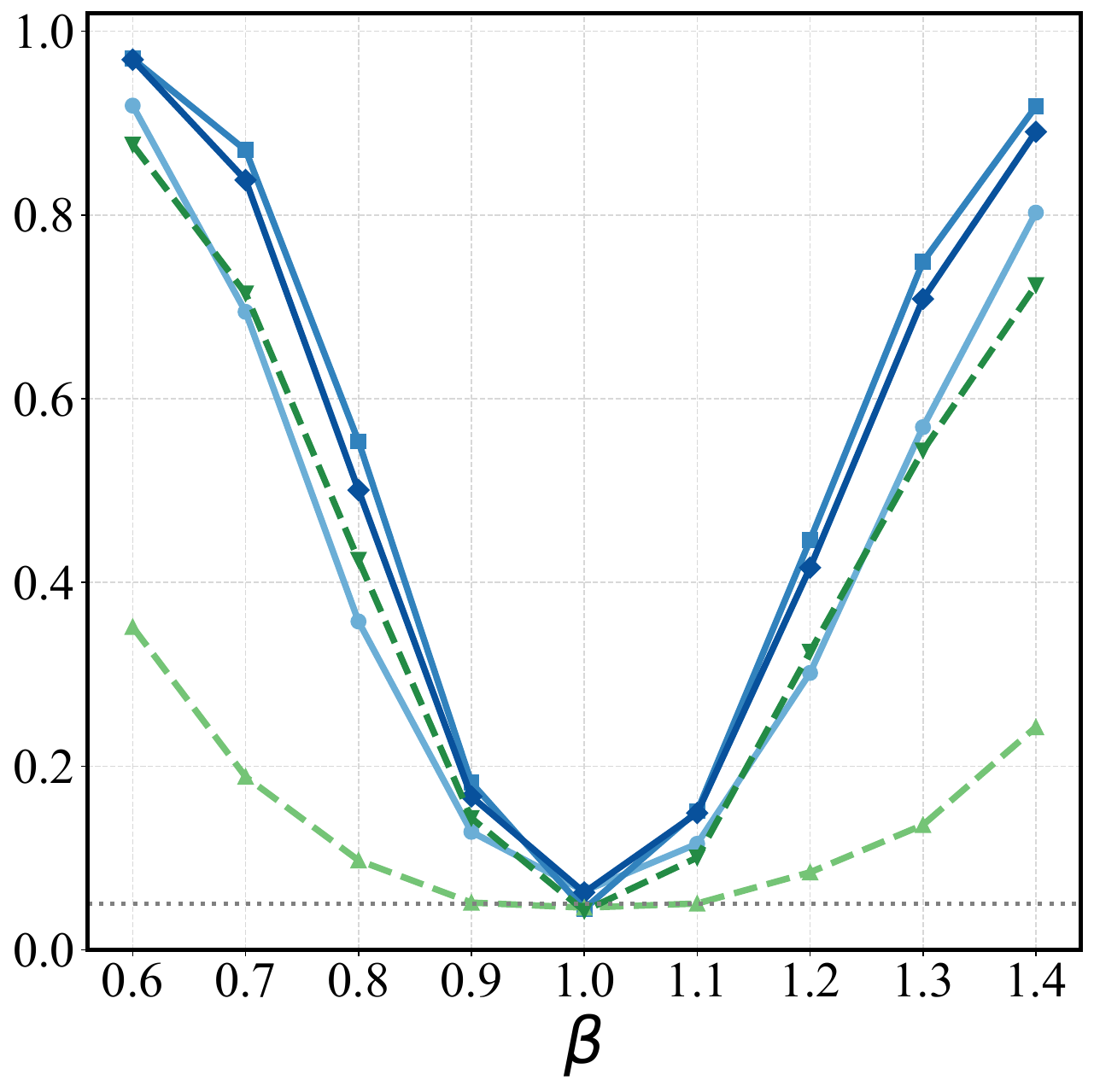}
        \caption{$h=0,\mu^2=120,K=300$}
        \label{power:strong,medium}
    \end{subfigure}
    \includegraphics[width=0.6\textwidth]{figures/legend.pdf}

    \caption{The rejection frequency curves under $h=0,K=300$: $\operatorname{JAR}_{\operatorname{C}}$ (light blue, solid line with filled circle markers), $\operatorname{JS}_{\operatorname{C}}$ (medium blue, solid line with filled square markers), $\operatorname{CC}$ (dark blue, solid line with filled diamond markers), $\operatorname{AR}_{\operatorname{CLJ}}$ (light green, dashed line with upward-pointing triangle markers), $\operatorname{S}_{\operatorname{CLJ}}$ (dark green, dashed line with downward-pointing triangle markers) under significance level $\alpha=0.05$.
    (a) weak IVs.
    (b) strong IVs.
    }
    \label{fig:power:h=0,k=300}
\end{figure}
  \begin{figure}[h]
    \centering
    \begin{subfigure}[t]{0.45\textwidth}
        \centering
        \includegraphics[width=\linewidth]{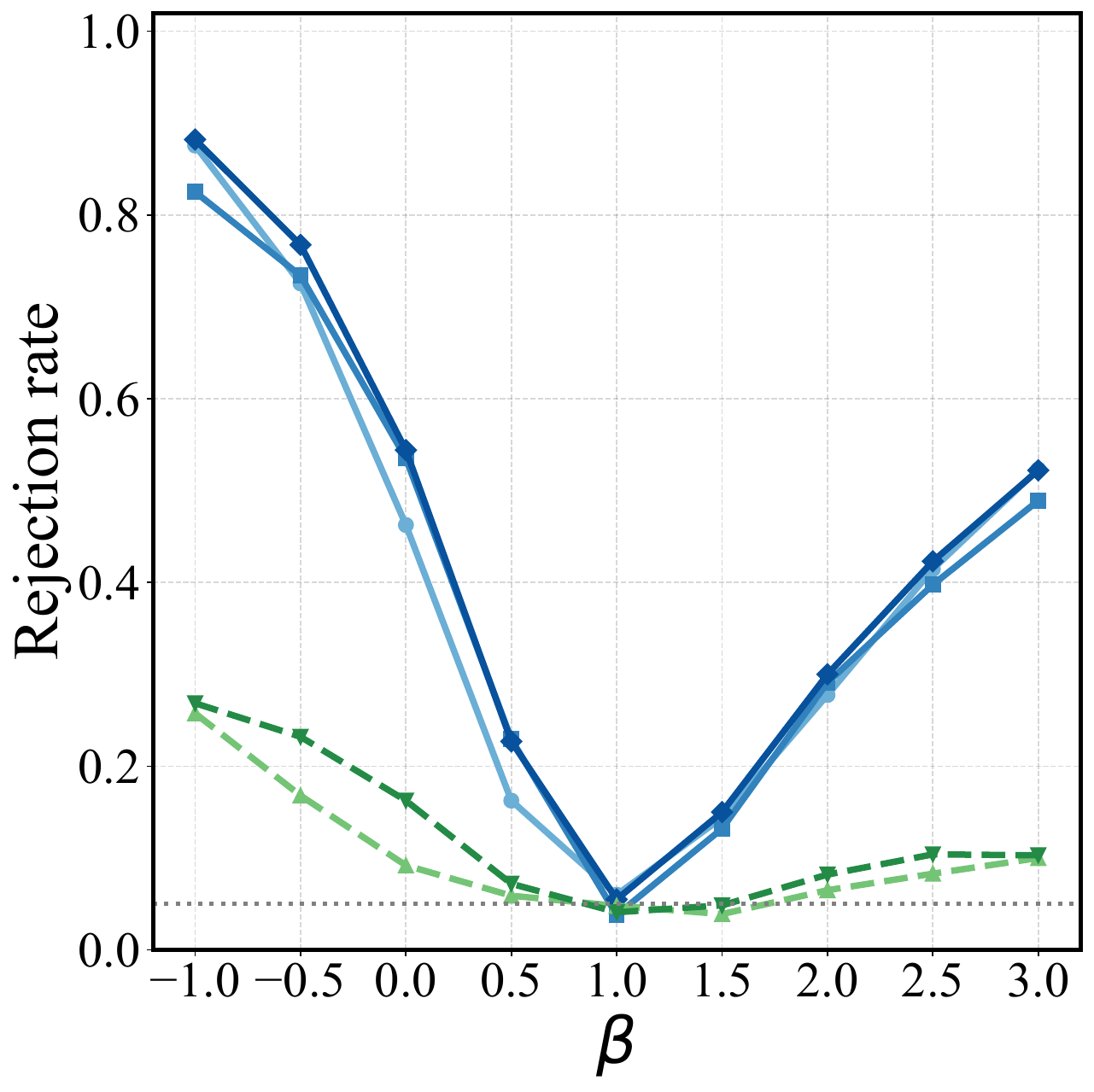}
        \caption{$h=2,\mu^2=20,K=300$}
        \label{power:yi,weak,medium}
    \end{subfigure}
    \hfill
    \begin{subfigure}[t]{0.45\textwidth}
        \centering
        \includegraphics[width=\linewidth]{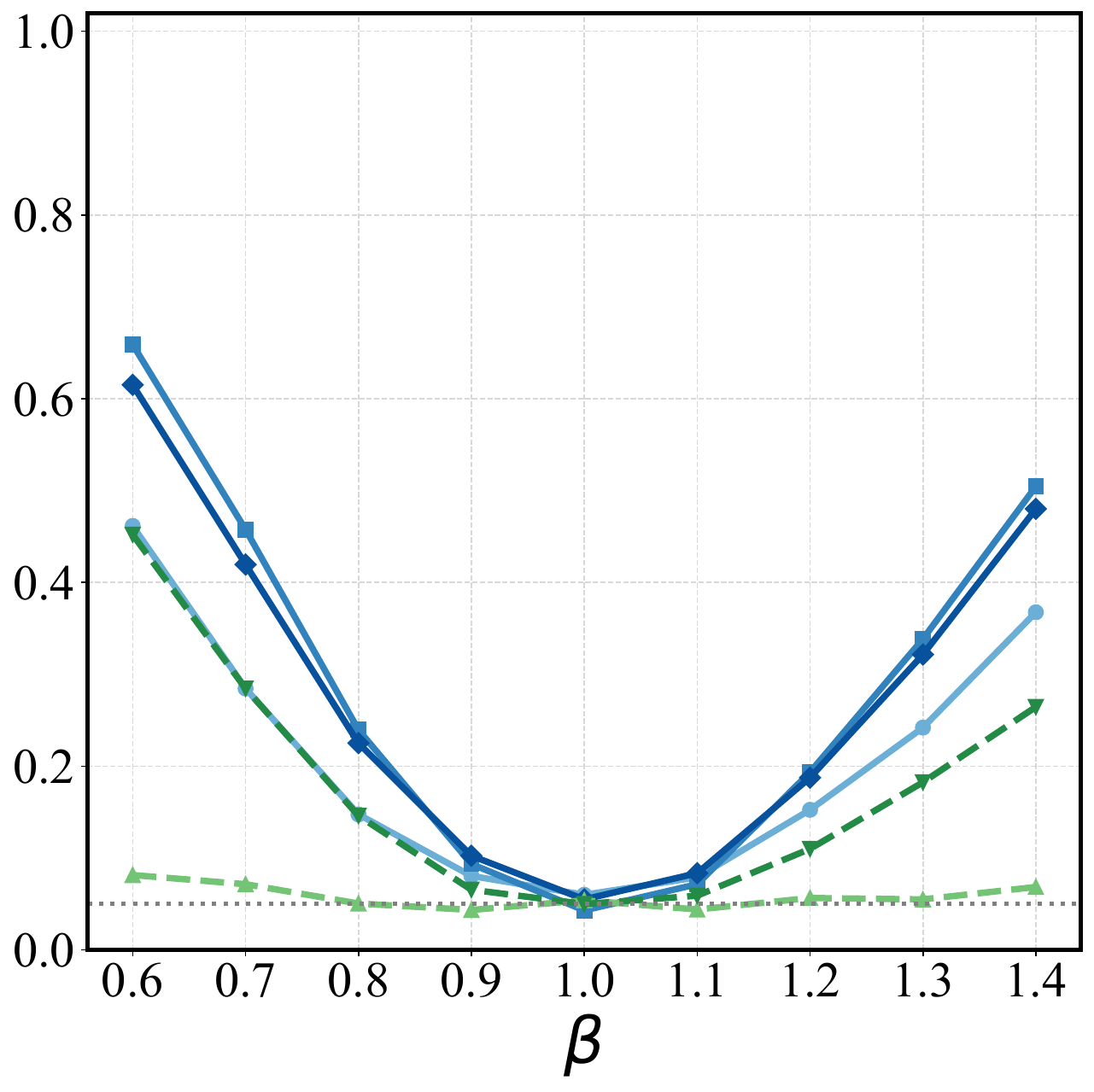}
        \caption{$h=2,\mu^2=120,K=300$}
        \label{power:yi,strong,medium}
    \end{subfigure}
    \includegraphics[width=0.6\textwidth]{figures/legend.pdf}

    \caption{The rejection frequency curves under $h=2,K=300$: $\operatorname{JAR}_{\operatorname{C}}$ (light blue, solid line with filled circle markers), $\operatorname{JS}_{\operatorname{C}}$ (medium blue, solid line with filled square markers), $\operatorname{CC}$ (dark blue, solid line with filled diamond markers), $\operatorname{AR}_{\operatorname{CLJ}}$ (light green, dashed line with upward-pointing triangle markers), $\operatorname{S}_{\operatorname{CLJ}}$ (dark green, dashed line with downward-pointing triangle markers) under significance level $\alpha=0.05$.
    (a) weak IVs.
    (b) strong IVs.
    }
    \label{fig:power:h=2,k=300}
\end{figure}

 \begin{figure}[h]
    \centering
    \begin{subfigure}[t]{0.45\textwidth}
        \centering
        \includegraphics[width=\linewidth]{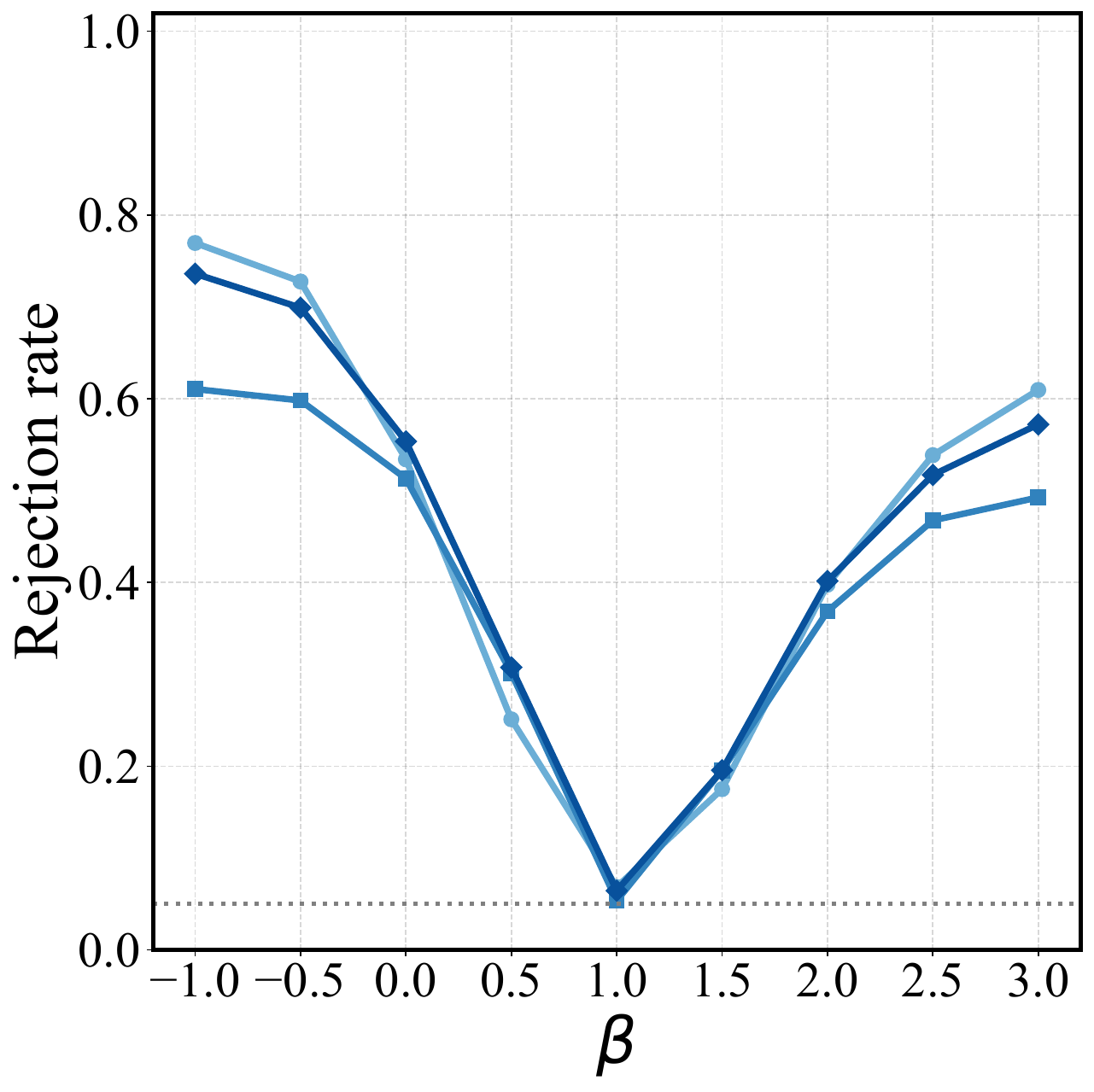}
        \caption{$h=0,\mu^2=20,K=600$}
        \label{power:weak,high}
    \end{subfigure}
    \hfill
    \begin{subfigure}[t]{0.45\textwidth}
        \centering
        \includegraphics[width=\linewidth]{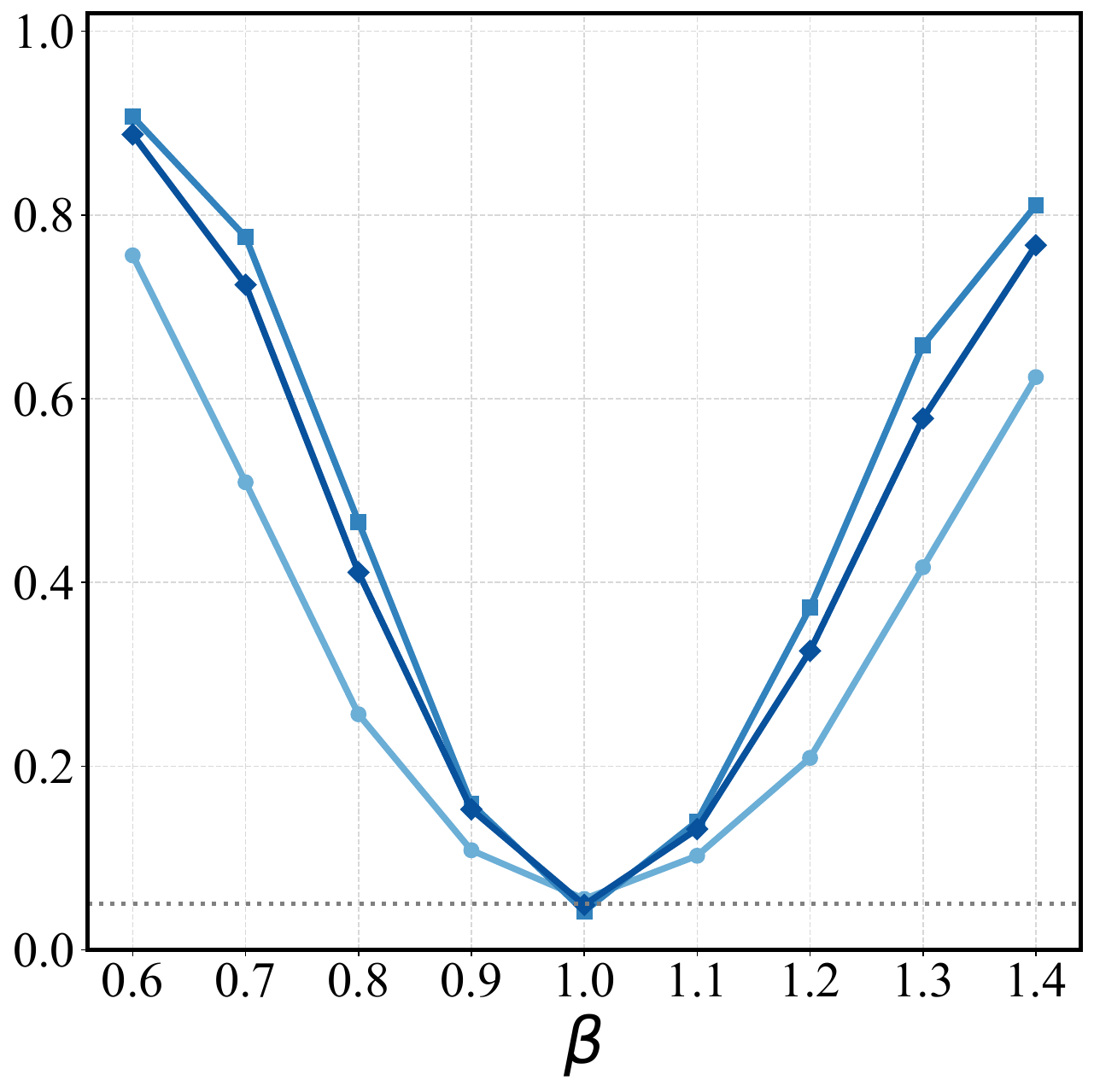}
        \caption{$h=0,\mu^2=120,K=600$}
        \label{power:strong,high}
    \end{subfigure}
    \includegraphics[width=0.3\textwidth]{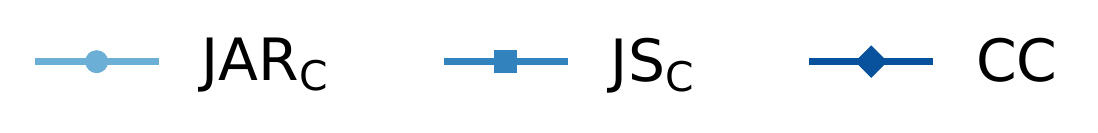}

    \caption{The rejection frequency curves under $h=0,K=600$: $\operatorname{JAR}_{\operatorname{C}}$ (light blue, solid line with filled circle markers), $\operatorname{JS}_{\operatorname{C}}$ (medium blue, solid line with filled square markers), $\operatorname{CC}$ (dark blue, solid line with filled diamond markers) under significance level $\alpha=0.05$.
    (a) weak IVs.
    (b) strong IVs.
    }
    \label{fig:power:h=0,k=600}
\end{figure}

\begin{figure}[h]
    \centering
    \begin{subfigure}[t]{0.45\textwidth}
        \centering
        \includegraphics[width=\linewidth]{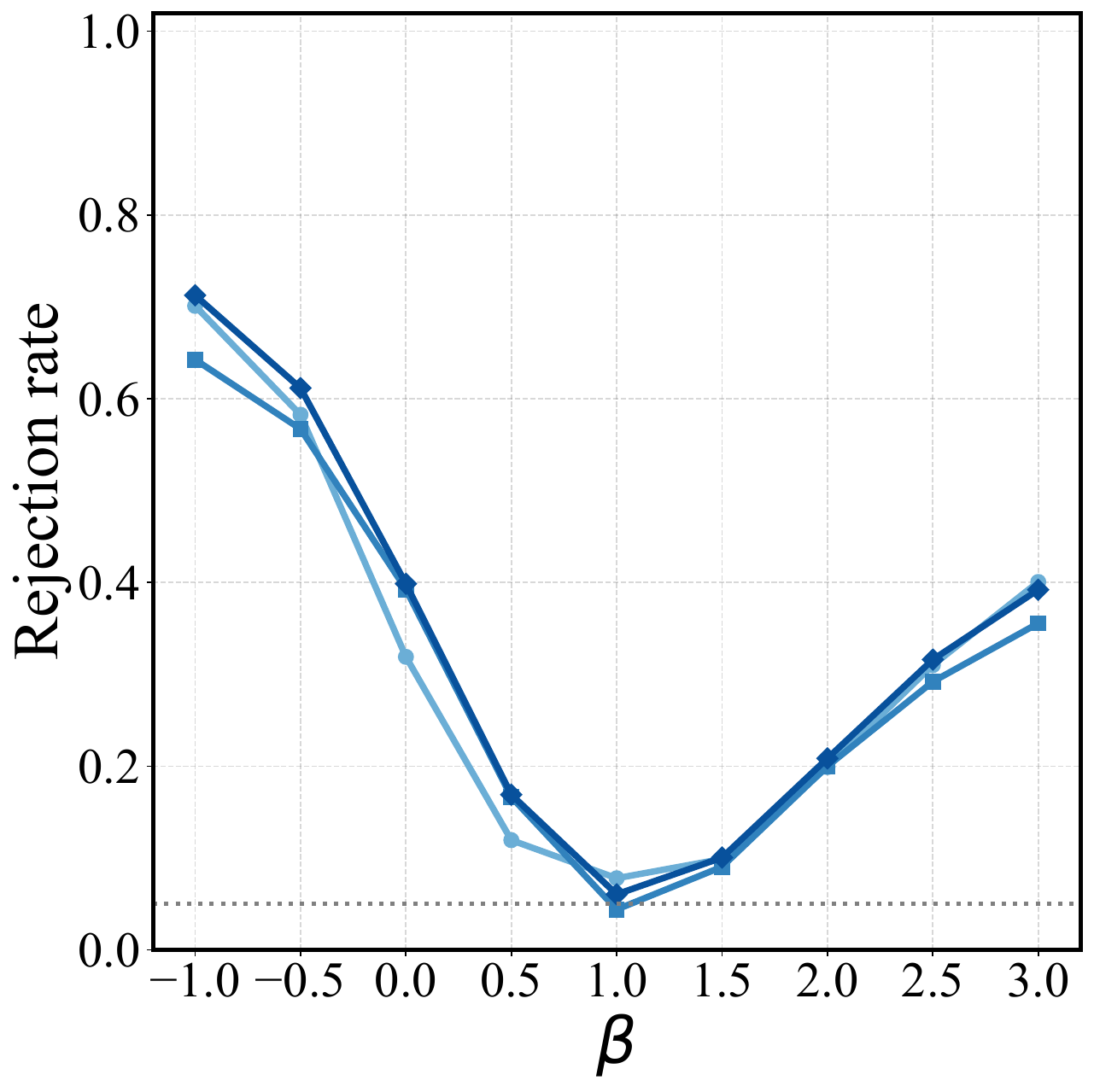}
        \caption{$h=2,\mu^2=20,K=600$}
        \label{power:yi,weak,high}
    \end{subfigure}
    \hfill
    \begin{subfigure}[t]{0.45\textwidth}
        \centering
        \includegraphics[width=\linewidth]{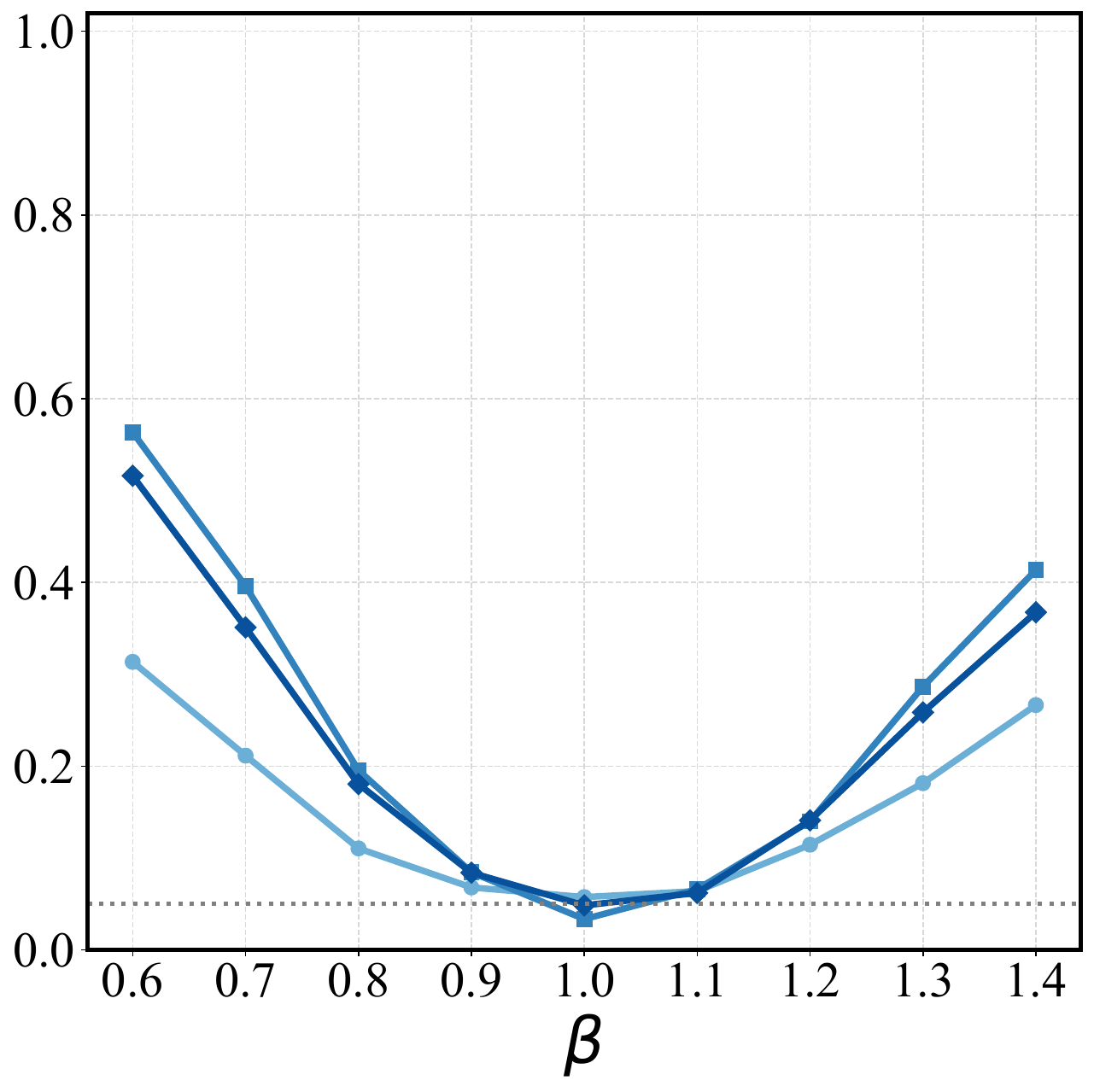}
        \caption{$h=2,\mu^2=120,K=600$}
        \label{power:yi,strong,high}
    \end{subfigure}
    \includegraphics[width=0.3\textwidth]{figures/legend2.pdf}

    \caption{The rejection frequency curves under $h=2,K=600$: $\operatorname{JAR}_{\operatorname{C}}$ (light blue, solid line with filled circle markers), $\operatorname{JS}_{\operatorname{C}}$ (medium blue, solid line with filled square markers), $\operatorname{CC}$ (dark blue, solid line with filled diamond markers) under significance level $\alpha=0.05$.
    (a) weak IVs.
    (b) strong IVs.
    }
    \label{fig:power:h=2,k=600}
\end{figure}
\FloatBarrier
\appendix

\renewcommand{\thelemma}{A.\arabic{lemma}}

\section{Proofs of theoretical results}
\subsection*{Notation}
For functions $f(n)$ and $g(n)$, we write $f(n)\lesssim g(n)$ if $f(n)\leq c\,g(n)$ for some universal constant $c\in(0,\infty)$, and similarly $f(n)\gtrsim g(n)$ if $f(n)\geq c'g(n)$ for some universal constant $c'\in(0,\infty)$. For a matrix $\b A$, $\sigma_i(\b A)$ denotes its $i$th singular value, and $\|\b A\|_{S_4}=\{\sum_i\sigma_i(\b A)^4\}^{1/4}$ denotes its Schatten-4 norm. The operator $\operatorname{vec}(\b A)$ stacks the columns of $\b A$, and $\otimes$ denotes the Kronecker product. For conformable matrices $\b A$ and $\b B$, $\b A\circ\b B$ denotes their Hadamard product, with $(\b A\circ\b B)_{ij}=a_{ij}b_{ij}$. We write $X_n=O_{\mathbb P}(a_n)$ if $X_n/a_n$ is bounded in probability and $X_n=o_{\mathbb P}(a_n)$ if $X_n/a_n\xrightarrow{\mathbb P}0$. Throughout the appendix, $\b O$ denotes a zero matrix of the dimensions implied by its context.

\subsection{The proof of Theorem~\ref{theorem1}}
\begin{proof}
Denote $\rho_n={C_{AS}}/{\sqrt{V_{AR}V_S}}$. We start the proof by establishing that $|\rho_n|$ is uniformly bounded away from one. First, we consider the properties of $V_{AR}$ and $V_S$, respectively. From Assumption \ref{var}, we have
$$\begin{aligned}
    V_{AR}&=\frac{2}{K}\sum_{g=1}^G\sum_{h\ne g}^G \mathbb E(\b \varepsilon_{[g]}^\prime\b P_{[g,h]}\b \varepsilon_{[h]}\b \varepsilon_{[h]}^\prime\b P_{[h,g]}\b\varepsilon_{[g]})\\
    &=\frac{2}{K}\sum_{g=1}^G\sum_{h\ne g}^G\operatorname{tr}(\b\Sigma_{g} \b P_{[g,h]} \b\Sigma_{h} \b P_{[h,g]})\gtrsim\frac{2}{K}\sum_{g=1}^G\sum_{h\ne g}^G\|\b P_{[g,h]}\|_F^2
\end{aligned}$$
Assumption~\ref{off} implies that
\begin{equation}\label{eq:V_AR}
V_{AR}\gtrsim\dfrac{2}{K}\Big(\sum_{g=1}^G\sum_{h=1}^G\|\b P_{[g,h]}\|_F^2-\sum_{g=1}^G\|\b P_{[g,g]}\|_F^2\Big)\gtrsim \dfrac{1}{K}\sum_{g=1}^G\sum_{h=1}^G\|\b P_{[g,h]}\|_F^2=\dfrac{\operatorname{tr}(\b P^2)}{K}.
\end{equation}
In addition, we can decompose $V_S$ into the following two components:
$$\begin{aligned}
    V_S = \frac{1}{n}\b\pi' \b Z' \b W \b\Sigma \b W \b Z \b\pi+\frac{1}{n}\sum_{g=1}^G\sum_{h\neq g}^G\mathbb E(\b\eta_{[g]}' \b P_{[g,h]} \b\varepsilon_{[h]} \b\varepsilon_{[g]}' \b P_{[g,h]} \b\eta_{[h]}+\b\eta_{[g]}' \b P_{[g,h]} \b\varepsilon_{[h]} \b\varepsilon_{[h]}' \b P_{[h,g]} \b\eta_{[g]}),
\end{aligned}$$
where $\b W$ is defined in Section~\ref{sec:model}. For the first part, combined with Assumption \ref{var}, we can conclude that $\b\pi' \b Z' \b W \b\Sigma \b W \b Z \b\pi\gtrsim \|\b W\b Z\b\pi\|_2^2=\sum_{h=1}^G\|\sum_{g\ne h}\b\pi^\prime\b Z_{[g]}^\prime\b P_{[g,h]}\|_2^2$. For the second part, from Assumption \ref{var}, we have
\[
\begin{aligned}
&\frac{1}{n}\sum_{g=1}^G\sum_{h\neq g}^G\mathbb E(\b\eta_{[g]}' \b P_{[g,h]} \b\varepsilon_{[h]} \b\varepsilon_{[g]}' \b P_{[g,h]} \b\eta_{[h]}+\b\eta_{[g]}' \b P_{[g,h]} \b\varepsilon_{[h]} \b\varepsilon_{[h]}' \b P_{[h,g]} \b\eta_{[g]})\\
=&\frac{1}{2n}\mathbb{E}\!\left(\sum_{g=1}^G\sum_{h\ne g}^G
 \boldsymbol\eta_{[g]}' \boldsymbol P_{[g,h]} \boldsymbol\varepsilon_{[h]} \boldsymbol\varepsilon_{[h]}' \boldsymbol P_{[h,g]} \boldsymbol\eta_{[g]}
+  \boldsymbol\eta_{[h]}' \boldsymbol P_{[h,g]} \boldsymbol\varepsilon_{[g]} \boldsymbol\varepsilon_{[g]}' \boldsymbol P_{[g,h]} \boldsymbol\eta_{[h]}
+ 2  \boldsymbol\eta_{[g]}' \boldsymbol P_{[g,h]} \boldsymbol\varepsilon_{[h]} \boldsymbol\varepsilon_{[g]}' \boldsymbol P_{[g,h]} \boldsymbol\eta_{[h]}
 \right) \\
=&\frac{1}{2n} \sum_{g=1}^G\sum_{h\ne g}^G \mathbb{E}\!\left(
\begin{bmatrix}
\boldsymbol\varepsilon_{[g]}' &  \boldsymbol\eta_{[g]}'
\end{bmatrix}
\begin{bmatrix}
\boldsymbol O & \boldsymbol P_{[g,h]} \\
\boldsymbol P_{[g,h]} & \boldsymbol O
\end{bmatrix}
\begin{bmatrix}
\boldsymbol\varepsilon_{[h]} \\
\boldsymbol\eta_{[h]}
\end{bmatrix}
\begin{bmatrix}
\boldsymbol\varepsilon_{[h]}' &  \boldsymbol\eta_{[h]}'
\end{bmatrix}
\begin{bmatrix}
\boldsymbol O & \boldsymbol P_{[h,g]} \\
\boldsymbol P_{[h,g]} & \boldsymbol O
\end{bmatrix}
\begin{bmatrix}
\boldsymbol\varepsilon_{[g]} \\
\boldsymbol\eta_{[g]}
\end{bmatrix}
\right)\\
=&\frac{1}{2n}\sum_{g=1}^G\sum_{h\ne g}^G \mathbb{E}\!\left(
\begin{bmatrix}
\boldsymbol\varepsilon_{[g]}' &  \boldsymbol\eta_{[g]}'
\end{bmatrix}
\begin{bmatrix}
\boldsymbol O & \boldsymbol P_{[g,h]} \\
\boldsymbol P_{[g,h]} & \boldsymbol O
\end{bmatrix}
\bm{M}_h
\begin{bmatrix}
\boldsymbol O & \boldsymbol P_{[h,g]} \\
\boldsymbol P_{[h,g]} & \boldsymbol O
\end{bmatrix}
\begin{bmatrix}
\boldsymbol\varepsilon_{[g]} \\
\boldsymbol\eta_{[g]}
\end{bmatrix}
\right) \\
\gtrsim& \frac{1}{n}\sum_{g=1}^G\sum_{h\ne g}^G \mathbb{E}\!\left(
 \boldsymbol\eta_{[g]}' \boldsymbol P_{[g,h]} \boldsymbol P_{[h,g]} \boldsymbol\eta_{[g]}
+ \boldsymbol\varepsilon_{[g]}' \boldsymbol P_{[g,h]} \boldsymbol P_{[h,g]} \boldsymbol\varepsilon_{[g]}
\right)\gtrsim\frac{1}{n}\sum_{g=1}^G\sum_{h\neq g}^G\|\b P_{[g,h]}\|_F^2\gtrsim\frac{\operatorname{tr}(\b P^2)}{n},
\end{aligned}
\]
where the last inequality can be obtained from \eqref{eq:V_AR}. Then we can conclude that
\begin{equation}\label{eq:V_S}
    V_S\gtrsim \frac{1}{n}\sum_{h=1}^G\|\sum_{g\ne h}^G\b\pi^\prime\b Z_{[g]}^\prime\b P_{[g,h]}\|_2^2+ \frac{1}{n}\operatorname{tr}(\b P^2).
\end{equation}
The expression for the covariance $C_{AS}$ is given by
\[
C_{AS}= \frac{2}{\sqrt{nK}}\sum_{g=1}^G\sum_{h\ne g}^G\mathbb E(
\b\eta_{[g]}' \b P_{[g,h]} \b\varepsilon_{[h]} \b\varepsilon_{[g]}' \b P_{[g,h]} \b\varepsilon_{[h]})=\frac{2}{\sqrt{nK}}\sum_{g=1}^G\sum_{h\ne g}^G\operatorname{tr}(\b P_{[g,h]}\b \Sigma_h\b P_{[h,g]}\b \Xi_g').
\]
In order to prove that $|\rho_n|$ is uniformly bounded away from one, we retain the preceding variance decomposition and compare the pairwise quadratic components directly. For $g<h$, define
\[
A_{gh}=2\b\varepsilon_{[g]}'\b P_{[g,h]}\b\varepsilon_{[h]},\qquad
B_{gh}=\b\eta_{[g]}'\b P_{[g,h]}\b\varepsilon_{[h]}
+\b\varepsilon_{[g]}'\b P_{[g,h]}\b\eta_{[h]}.
\]
Let $\b v_{[g]}'=(\b\varepsilon_{[g]}',\b\eta_{[g]}')$ and write
\[
\b A_{gh}^{(0)}=
\begin{bmatrix}
2\b P_{[g,h]}&\b O\\
\b O&\b O
\end{bmatrix},
\qquad
\b B_{gh}^{(0)}=
\begin{bmatrix}
\b O&\b P_{[g,h]}\\
\b P_{[g,h]}&\b O
\end{bmatrix}.
\]
Then $A_{gh}=\b v_{[g]}'\b A_{gh}^{(0)}\b v_{[h]}$ and
$B_{gh}=\b v_{[g]}'\b B_{gh}^{(0)}\b v_{[h]}$. Put
$\b u=\operatorname{vec}(\b A_{gh}^{(0)})$, $\b v=\operatorname{vec}(\b B_{gh}^{(0)})$, and
$\b H=\b M_h\otimes\b M_g$. The two coefficient matrices are orthogonal under the Frobenius inner product, so $\b u'\b v=0$, while
\[
\operatorname{Cov}(A_{gh},B_{gh})=\b u'\b H\b v,\qquad
\operatorname{Var}(A_{gh})=\b u'\b H\b u,\qquad
\operatorname{Var}(B_{gh})=\b v'\b H\b v.
\]
Under Assumption~\ref{var}, the eigenvalues of $\b H$ lie between
$C^{-2}$ and $C^2$. Since $\b u'\b v=0$, Lemma~\ref{lemma:bounded-angle}
gives
\[
|\operatorname{Cov}(A_{gh},B_{gh})|
\leq\kappa\{\operatorname{Var}(A_{gh})\operatorname{Var}(B_{gh})\}^{1/2},
\qquad
\kappa=\frac{C^2-C^{-2}}{C^2+C^{-2}}<1.
\]
Terms indexed by distinct unordered pairs are uncorrelated, even when the pairs share one cluster, because the remaining cluster has mean zero. Moreover,
$(\b Z\b\pi)'\b W\b\varepsilon$ is uncorrelated with all $A_{gh}$ and $B_{gh}$. Hence, by Cauchy's inequality over the unordered pairs,
\[
\begin{aligned}
|\operatorname{Cov}(\sqrt K\,\operatorname{JAR}_{\operatorname{C}},
\sqrt n\,\operatorname{JS}_{\operatorname{C}})|
&\leq\kappa\sum_{g<h}
\{\operatorname{Var}(A_{gh})\operatorname{Var}(B_{gh})\}^{1/2}\\
&\leq\kappa\{\operatorname{Var}(\sqrt K\,\operatorname{JAR}_{\operatorname{C}})
\operatorname{Var}(\sqrt n\,\operatorname{JS}_{\operatorname{C}})\}^{1/2}.
\end{aligned}
\]
Consequently, $|\rho_n|\leq\bar\rho$ with $\bar\rho=\kappa<1$, uniformly in $n$. Then we can rewrite the matrix $\b V$ as follows:
\[
\b V
= \begin{bmatrix}
V_{AR} & C_{AS} \\
C_{AS} &  V_{S}
\end{bmatrix}=\begin{bmatrix}
\sqrt{V_{AR}} & 0 \\
0 & \sqrt{V_S}
\end{bmatrix}
\begin{bmatrix}
1 & \rho_n \\
\rho_n & 1
\end{bmatrix}
\begin{bmatrix}
\sqrt{V_{AR}} & 0 \\
0 & \sqrt{V_S}
\end{bmatrix}.
\]

We define the intermediate correlation matrix as $\b C_{\rho_n}$. Since $|\rho_n|\leq\bar\rho<1$, both $\b C_{\rho_n}^{-1/2}$ and $\b C_{\rho_n}^{1/2}$ have uniformly bounded spectral norms. By $\operatorname{Cra\acute{m}er-Wold}$ device, to prove Theorem~\ref{theorem1}, it suffices to show that for any $\b a=(a_1,a_2)^\prime\in\mathbb R^2\setminus\{\b 0_2\}$, we have
$$(\b a^\prime\b a)^{-1/2}\b a^\prime\b V^{-1/2}\begin{bmatrix}
 \operatorname{JAR_C}\\\operatorname{JS_C}
\end{bmatrix}\overset{d}{\to}N(0,1).$$
Let\(
(t_1, t_2)
= \big(\boldsymbol{a}^\prime\boldsymbol{a}\big)^{-1/2} \boldsymbol{a}^\prime \b V^{-1/2}
\operatorname{diag}(\sqrt{V_{AR}},\sqrt{V_S}).
\)
Since $\b V\succeq(1-\bar\rho)\operatorname{diag}(V_{AR},V_S)$, it follows that $\|(t_1,t_2)\|_2^2\leq(1-\bar\rho)^{-1}$. Furthermore,
\begin{align*}
    &(\b a^\prime\b a)^{-1/2}\b a^\prime\b V^{-1/2}\begin{bmatrix}
 \operatorname{JAR_C}\\\operatorname{JS_C}
\end{bmatrix}=\frac{t_1\b\varepsilon^\prime\b W\b\varepsilon}{\sqrt{K\cdot V_{AR}}}+\frac{t_2(\b Z\b \pi+\b\eta)^\prime\b W\b\varepsilon}{\sqrt {n\cdot V_S}}\\
=&\sum_{h=1}^G\Bigr\{\frac{\sum_{g<h}2t_1\b\varepsilon_{[g]}^\prime\b P_{[g,h]}\b\varepsilon_{[h]}}{\sqrt{K\cdot V_{AR}}}+\frac{\sum_{g<h}t_2(\b\eta_{[g]}^\prime\b P_{[g,h]}\b\varepsilon_{[h]}+\b\eta_{[h]}^\prime\b P_{[h,g]}\b\varepsilon_{[g]})+t_2\big(\sum_{g\ne h}\b\pi^\prime\b Z^\prime_{[g]}\b P_{[g,h]}\big)\b\varepsilon_{[h]}}{\sqrt{n\cdot V_S}}\Bigr\}\\
=&\sum_{h=2}^Gy_{Gh} + o_{\mathbb{P}}(1).
\end{align*}
Here $y_{Gh}$ consists of three parts $y_{Gh}=B_{1h}+B_{2h}+B_{3h}$, where $B_{1h}=\dfrac{\sum_{g<h}2t_1\b\varepsilon_{[g]}^\prime\b P_{[g,h]}\b\varepsilon_{[h]}}{\sqrt{K\cdot V_{AR}}}$, $B_{2h}=\dfrac{\sum_{g<h}t_2(\b\eta_{[g]}^\prime\b P_{[g,h]}\b\varepsilon_{[h]}+\b\eta_{[h]}^\prime\b P_{[h,g]}\b\varepsilon_{[g]})}{\sqrt{n\cdot V_S}}$, $B_{3h}=\dfrac{t_2\big(\sum_{g\ne h}\b\pi^\prime\b Z^\prime_{[g]}\b P_{[g,h]}\big)\b\varepsilon_{[h]}}{\sqrt{n \cdot V_S}}$.
For notational simplicity, let
\[
\b a_h^\prime=\sum_{g\ne h}\b\pi^\prime\b Z^\prime_{[g]}\b P_{[g,h]},
\qquad A_n=\sum_{h=1}^G\|\b a_h\|_2^2.
\]
If $A_n=0$, then $\b a_h=\b 0$ for every $h$. Consequently, the $h=1$ term in Equation~\eqref{eq:B_{31}}, every $B_{3h}$, and the term $D_2$ in the proof of Proposition~\ref{prop:thm1} are identically zero. Thus, whenever Assumption~\ref{zex} is invoked for these terms, it suffices to consider $A_n>0$; no further distinction is needed when $A_n\to0$ through positive values.
The second equality holds since $\dfrac{t_2\big(\sum_{g> 1}\b\pi^\prime\b Z^\prime_{[g]}\b P_{[g,1]}\big)\b\varepsilon_{[1]}}{\sqrt{n\cdot V_S}}\overset{\mathbb P}{\to}0$. In fact, combined with Markov's inequality, Assumption~\ref{var} and Equation \eqref{eq:V_S}, we have
\begin{equation}\label{eq:B_{31}}
\begin{split}
\mathbb{P}\!\left\{
\left|\dfrac{t_2\big(\sum_{g>1}\b\pi^\prime\b Z^\prime_{[g]}\b P_{[g,1]}\big)\b\varepsilon_{[1]}}{\sqrt{n\cdot V_S}}\right|
> \epsilon
\right\}&\lesssim
\frac{\|\sum_{g=2}^G\b\pi^\prime\b Z_{[g]}^\prime\b P_{[g,1]}\|_2^2}{\sum_{h=1}^G\|\sum_{g\ne h}^G\b\pi^\prime\b Z_{[g]}^\prime\b P_{[g,h]}\|_2^2+\operatorname{tr}(\b P^2)}\\
&\leq
\frac{\max_h\|\sum_{g\ne h}^G\b\pi^\prime\b Z_{[g]}^\prime\b P_{[g,h]}\|_2^2}{\sum_{h=1}^G\|\sum_{g\ne h}^G\b\pi^\prime\b Z_{[g]}^\prime\b P_{[g,h]}\|_2^2}\to0,
\end{split}
\end{equation}
where the last convergence follows from Assumption~\ref{zex}.

Let $\mathscr{F}_h=\sigma\{(\b\varepsilon_{[1]},\b\eta_{[1]}),\ldots,(\b\varepsilon_{[h]},\b\eta_{[h]})\}$. Under the null hypothesis, by Assumption~\ref{var},
		\(
			\mathbb{E}(y_{Gh}\left|\right.\mathscr{F}_{h-1}  )
			= 0,
		\)
indicating that $\{y_{Gh}\}$ is a martingale difference sequence.
According to the martingale central limit theorem \citep{martingale}, \textbf{it suffices to prove the following conditions \eqref{lyapunov} and \eqref{方差}:}
	\begin{enumerate}
	\item Lyapunov condition:
	\begin{equation}\label{lyapunov}
	\sum_{h=2}^{G}\mathbb{E}[ y_{Gh}^4  ]\to0.
	\end{equation}
			\item Variance convergence condition:
			\begin{equation}\label{方差}
				\sum_{h=2}^{G}\mathbb{E}\left( y_{Gh}^2\left |  \right .\mathscr{F}_{h-1}    \right)\stackrel{\mathbb P}\to1.
			\end{equation}
		\end{enumerate}

\textbff{First, we want to prove the Lyapunov condition~\eqref{lyapunov}}.
Using $|a+b+c|^4\leq27(|a|^4+|b|^4+|c|^4)$ and the decomposition of $y_{Gh}$, it suffices to prove that
\begin{equation}\label{B_1}
    \sum_{h=2}^{G}\mathbb{E}(B_{1h}^4)\to0,
\end{equation}
\begin{equation}\label{B_2}
    \sum_{h=2}^{G}\mathbb{E}(B_{2h}^4)\to0,
\end{equation}
\begin{equation}\label{B_3}
    \sum_{h=2}^{G}\mathbb{E}(B_{3h}^4)\to0.
\end{equation}

\textbff{We consider the proof of Equation~\eqref{B_1}}. Combined with Equation~\eqref{eq:V_AR}, we have
\begin{align*}
    &\sum_{h=2}^G\mathbb{E}(B_{1h}^4)=\sum_{h=2}^{G}\mathbb{E}\left\{\left( \frac{\sum_{g<h}2t_1\b\varepsilon_{[g]}^\prime\b P_{[g,h]}\b\varepsilon_{[h]}}{\sqrt{K\cdot V_{AR}}}\right)^4  \right\}\lesssim\frac{\sum_{h=2}^{G}\mathbb{E}\Big\{\big( \sum_{g<h}\b\varepsilon_{[g]}^\prime\b P_{[g,h]}\b\varepsilon_{[h]}\big)^4\Big\}}{\operatorname{tr}^2(\b P^2)}  \\
    \lesssim&\frac{\sum_{h=1}^G\sum_{g< h}^G\mathbb{E}\Big\{( \b\varepsilon_{[g]}^\prime\b P_{[g,h]}\b\varepsilon_{[h]})^4\Big\}+\sum_{h=1}^G\sum_{g_1\ne g_2< h}^G\mathbb{E}\Big\{( \b\varepsilon_{[g_1]}^\prime\b P_{[g_1,h]}\b\varepsilon_{[h]})^2( \b\varepsilon_{[g_2]}^\prime\b P_{[g_2,h]}\b\varepsilon_{[h]})^2\Big\}}{\operatorname{tr}^2(\b P^2)}.
\end{align*}
For the first term in the numerator, it can be written as
\allowdisplaybreaks
\begin{align*}
    &\sum_{h=1}^G\sum_{g< h}^G\mathbb{E}\Big\{( \b\varepsilon_{[g]}^\prime\b P_{[g,h]}\b\varepsilon_{[h]})^4\Big\}\\
    =&\sum_{h=1}^G\sum_{g< h}^G\mathbb{E}\Bigr\{\operatorname{tr}(\b P_{[g,h]}\b\varepsilon_{[h]}\b\varepsilon_{[h]}^\prime\b P_{[h,g]}\b\varepsilon_{[g]}\b\varepsilon_{[g]}^\prime)\operatorname{tr}(\b P_{[g,h]}\b\varepsilon_{[h]}\b\varepsilon_{[h]}^\prime\b P_{[h,g]}\b\varepsilon_{[g]}\b\varepsilon_{[g]}^\prime)\Bigr\}\\
    =&\sum_{h=1}^G\sum_{g< h}^G\mathbb E\Big\{\operatorname{vec}(\b\varepsilon_{[g]}\b\varepsilon_{[g]}^\prime)^\prime(\b P_{[g,h]}\otimes\b P_{[g,h]})\operatorname{vec}(\b\varepsilon_{[h]}\b\varepsilon_{[h]}^\prime)\operatorname{vec}(\b\varepsilon_{[h]}\b\varepsilon_{[h]}^\prime)^\prime(\b P_{[h,g]}\otimes\b P_{[h,g]})\operatorname{vec}(\b\varepsilon_{[g]}\b\varepsilon_{[g]}^\prime)\Big\}\\
    =&\sum_{h=1}^G\sum_{g< h}^G\operatorname{tr}\Big\{(\b P_{[g,h]}\otimes\b P_{[g,h]})\mathbb E[\operatorname{vec}(\b\varepsilon_{[h]}\b\varepsilon_{[h]}^\prime)\operatorname{vec}(\b\varepsilon_{[h]}\b\varepsilon_{[h]}^\prime)^\prime](\b P_{[h,g]}\otimes\b P_{[h,g]})\mathbb E[\operatorname{vec}(\b\varepsilon_{[g]}\b\varepsilon_{[g]}^\prime)\operatorname{vec}(\b\varepsilon_{[g]}\b\varepsilon_{[g]}^\prime)^\prime]\Big\},
\end{align*}
where the second equality holds because $\operatorname{tr}(\b A\b B\b C\b D)=\operatorname{vec}(\b D^\prime)^\prime(\b C^\prime\otimes\b A)\operatorname{vec}(\b B)$\citep{magnus2019matrix}. Note that by the convexity of $\lambda_{\max}$ and Jensen's inequality, we have
\begin{equation}\label{vecvec}
\begin{aligned}
    \lambda_{\max}\big\{\mathbb E[\operatorname{vec}(\b\varepsilon_{[g]}\b\varepsilon_{[g]}^\prime)\operatorname{vec}(\b\varepsilon_{[g]}\b\varepsilon_{[g]}^\prime)^\prime]\big\}
    \le&\mathbb E\big\{\lambda_{\max}[\operatorname{vec}(\b\varepsilon_{[g]}\b\varepsilon_{[g]}^\prime)\operatorname{vec}(\b\varepsilon_{[g]}\b\varepsilon_{[g]}^\prime)^\prime]\big\}\\
    =&\mathbb E\big\{\operatorname{tr}(\b\varepsilon_{[g]}\b\varepsilon_{[g]}^\prime\b\varepsilon_{[g]}\b\varepsilon_{[g]}^\prime)\big\}=\mathbb E(\|\b\varepsilon_{[g]}\|_2^4)=O(1),
\end{aligned}
\end{equation}
where the last equality holds because of Assumption~\ref{var}. Note that
\begin{align*}
    &\sum_{h=1}^G\sum_{g< h}^G\operatorname{tr}\Big\{(\b P_{[g,h]}\otimes\b P_{[g,h]}) (\b P_{[h,g]}\otimes\b P_{[h,g]})\Big\}\\
    \le&\sum_{h=1}^G\sum_{g=1}^G\|\b P_{[g,h]}\|^4_F\le\sum_{h=1}^G\Big(\sum_{g=1}^G\|\b P_{[g,h]}\|^2_F\Big)^2=\sum_{h=1}^G\operatorname{tr}^2\{(\b P^2)_{[h,h]}\}.\\
\end{align*}

Then by Assumption~\ref{nbounded}, we can conclude that
\begin{equation}\label{eq:trP^4}
    \sum_{h=1}^G\sum_{g< h}^G\mathbb{E}\Big\{( \b\varepsilon_{[g]}^\prime\b P_{[g,h]}\b\varepsilon_{[h]})^4\Big\}\lesssim\sum_{h=1}^G\operatorname{tr}^2\{(\b P^2)_{[h,h]}\}\lesssim\sum_{h=1}^G\operatorname{tr}\{(\b P^2)_{[h,h]}^2\}=\sum_{h=1}^G\operatorname{tr}\{(\b P^4)_{[g,g]}\}=\operatorname{tr}(\b P^4).
\end{equation}
For the second term in the numerator, combined with Cauchy's inequality, Assumption~\ref{var} and Equation~\eqref{vecvec}, it can be written as
{
\allowdisplaybreaks
\begin{align}\label{crossterm}
&\sum_{h=1}^G\sum_{g_1\ne g_2< h}^G\mathbb{E}\Bigl\{\bigl(
\boldsymbol{\varepsilon}_{[g_1]}^\prime\boldsymbol{P}_{[g_1,h]}
\boldsymbol{\varepsilon}_{[h]}\bigr)^2
\bigl(
\boldsymbol{\varepsilon}_{[g_2]}^\prime\boldsymbol{P}_{[g_2,h]}
\boldsymbol{\varepsilon}_{[h]}\bigr)^2
\Bigr\} \nonumber\\[4pt]
=&\sum_{h=1}^G\sum_{g_1\ne g_2 < h}^G
\mathbb{E}\Bigl\{
\operatorname{tr}(
\boldsymbol{P}_{[g_1,h]}\boldsymbol{\varepsilon}_{[h]}\boldsymbol{\varepsilon}_{[h]}^\prime
\boldsymbol{P}_{[h,g_1]}\boldsymbol{\varepsilon}_{[g_1]}\boldsymbol{\varepsilon}_{[g_1]}^\prime)
\operatorname{tr}(
\boldsymbol{P}_{[g_2,h]}\boldsymbol{\varepsilon}_{[h]}\boldsymbol{\varepsilon}_{[h]}^\prime
\boldsymbol{P}_{[h,g_2]}\boldsymbol{\varepsilon}_{[g_2]}\boldsymbol{\varepsilon}_{[g_2]}^\prime)
\Bigr\}\\[4pt]
=&\sum_{h=1}^G\sum_{g_1\ne g_2 < h}^G\operatorname{tr}
\Big\{
(\boldsymbol{P}_{[g_1,h]}\otimes\boldsymbol{P}_{[g_1,h]})
\mathbb{E}[
\operatorname{vec}(
\boldsymbol{\varepsilon}_{[h]}\boldsymbol{\varepsilon}_{[h]}^\prime)
\operatorname{vec}(
\boldsymbol{\varepsilon}_{[h]}\boldsymbol{\varepsilon}_{[h]}^\prime)^\prime](\boldsymbol{P}_{[h,g_2]}\otimes\boldsymbol{P}_{[h,g_2]})
\operatorname{vec}(\boldsymbol{\Sigma}_{g_1})
\operatorname{vec}(\boldsymbol{\Sigma}_{g_2})^\prime\Big\}
\nonumber\\[4pt]
\lesssim&
\sum_{h=1}^G\sum_{g_1\ne g_2 < h}^G
\|\boldsymbol{P}_{[g_1,h]}\!\otimes\!\boldsymbol{P}_{[g_1,h]}\|_F\,
\|\boldsymbol{P}_{[h,g_2]}\!\otimes\!\boldsymbol{P}_{[h,g_2]}\|_F
\nonumber\\[4pt]
\le&
\sum_{h=1}^G\sum_{g_1,g_2=1}^G
\|\boldsymbol{P}_{[g_1,h]}\|_F^2\,
\|\boldsymbol{P}_{[h,g_2]}\|_F^2=\sum_{h=1}^G
\Big(
\sum_{g=1}^G
\|\boldsymbol{P}_{[g,h]}\|_F^2
\Big)^2\lesssim\operatorname{tr}(\boldsymbol{P}^4),
\nonumber
\end{align}
}
where the last inequality follows from Equation \eqref{eq:trP^4}. Then by Assumption~\ref{trP}, Equation~\eqref{B_1} has been proved.

\textbff{Next, we consider the proof of Equation~\eqref{B_2}.} From Equation \eqref{eq:V_S} and Assumption \ref{trP}, it suffices to prove that
\begin{equation}\label{B2*}
    \sum_{h=2}^G\mathbb E\Big\{\sum_{g<h}(\b\eta_{[g]}^\prime\b P_{[g,h]}\b\varepsilon_{[h]}+\b\eta_{[h]}^\prime\b P_{[h,g]}\b\varepsilon_{[g]})\Big\}^4\lesssim\operatorname{tr}(\b P^4).
\end{equation}
By $C_r$ inequality, we have
$$\begin{aligned}
    &\sum_{h=2}^G\mathbb E\Big\{\sum_{g< h}(\b\eta_{[g]}^\prime\b P_{[g,h]}\b\varepsilon_{[h]}+\b\eta_{[h]}^\prime\b P_{[h,g]}\b\varepsilon_{[g]})\Big\}^4\\
    \lesssim&
    \sum_{h=2}^G\mathbb E\Bigl(\sum_{g< h}\boldsymbol{\eta}_{[g]}^{\prime}\boldsymbol{P}_{[g,h]}\boldsymbol{\varepsilon}_{[h]}\Bigr)^4
    +\sum_{h=2}^G\mathbb E\Bigl(\sum_{g< h}\boldsymbol{\eta}_{[h]}^{\prime}\boldsymbol{P}_{[h,g]}\boldsymbol{\varepsilon}_{[g]}\Bigr)^4.
\end{aligned}$$
We just need to consider the first term and the second is symmetric. Similar to the proof of Equation~\eqref{B_1}, we can obtain that
\begin{align*}
    &\sum_{h=2}^G\mathbb E\Bigl(\sum_{g< h}\boldsymbol{\eta}_{[g]}^{\prime}\boldsymbol{P}_{[g,h]}\boldsymbol{\varepsilon}_{[h]}\Bigr)^4\\
    \leq &\underbrace{\sum_{h=1}^G\sum_{g< h}^G\mathbb E\Bigl(\boldsymbol{\eta}_{[g]}^{\prime}\boldsymbol{P}_{[g,h]}\boldsymbol{\varepsilon}_{[h]}\Bigr)^4}_{S_1}+\underbrace{\sum_{h=1}^G\sum_{g_1\ne g_2< h}^G\Big\{ \mathbb E\Bigl(\boldsymbol{\eta}_{[g_1]}^{\prime}\boldsymbol{P}_{[g_1,h]}\boldsymbol{\varepsilon}_{[h]}\Bigr)^2 \Bigl(\boldsymbol{\eta}_{[g_2]}^{\prime}\boldsymbol{P}_{[g_2,h]}\boldsymbol{\varepsilon}_{[h]}\Bigr)^2\Big\}}_{S_2}
\end{align*}
From Assumption~\ref{var}, we have
\begin{equation}\label{vecveceta}
\begin{aligned}
    \lambda_{\max}\big\{\mathbb E[\operatorname{vec}(\b\eta_{[g]}\b\eta_{[g]}^\prime)\operatorname{vec}(\b\eta_{[g]}\b\eta_{[g]}^\prime)^\prime]\big\}
    \le&\mathbb E\big\{\lambda_{\max}[\operatorname{vec}(\b\eta_{[g]}\b\eta_{[g]}^\prime)\operatorname{vec}(\b\eta_{[g]}\b\eta_{[g]}^\prime)^\prime]\big\}\\
    =&\mathbb E\big\{\operatorname{tr}(\b\eta_{[g]}\b\eta_{[g]}^\prime\b\eta_{[g]}\b\eta_{[g]}^\prime)\big\}=\mathbb E(\|\b\eta_{[g]}\|_2^4)=O(1).
\end{aligned}
\end{equation}

Then we can prove that $S_1\lesssim \operatorname{tr}(\b P^4)$ by following the same steps as the proof of Equation~\eqref{eq:trP^4}. We just need to replace $\b\varepsilon_{[g]}$ with $\b \eta_{[g]}$ and use Equation \eqref{vecveceta} to get the conclusion. Similarly, to prove that $S_2\lesssim\operatorname{tr}(\b P^4)$, we just need to replace $\b\Sigma_g$ with $\b\Omega_g$ in Equation~\eqref{crossterm}, and use the Assumption~\ref{var} to obtain the final result. Consequently, we can conclude that Equation \eqref{B2*} holds, then Equation \eqref{B_2} holds.

\textbff{Then we consider to prove Equation \eqref{B_3}.} Combined with Equation \eqref{eq:V_S} and Assumption \ref{zex}, it suffices to prove that
\begin{equation}\label{B3*}
    \sum_{h=2}^G\mathbb E\Big\{\Big(\sum_{g\ne h}^G\b\pi^\prime\b Z^\prime_{[g]}\b P_{[g,h]}\Big)\b\varepsilon_{[h]}\Bigr\}^4\lesssim \max_h\|\sum_{g\ne h}^G\b\pi^\prime\b Z_{[g]}^\prime\b P_{[g,h]}\|_2^2\Big(\sum_{h=1}^G\|\sum_{g\ne h}^G\b\pi^\prime\b Z_{[g]}^\prime\b P_{[g,h]}\|_2^2\Big).
\end{equation}
Recall that $\b a_h^\prime=\sum_{g\ne h}\b\pi^\prime\b Z^\prime_{[g]}\b P_{[g,h]}$. By Equation~\eqref{vecvec}, we have
{
\allowdisplaybreaks
\begin{align}
\sum_{h=2}^G \mathbb{E}\Big\{ (\boldsymbol{a}_h^\prime \boldsymbol{\varepsilon}_{[h]})^4 \Big\}=&\sum_{h=2}^G \mathbb{E}\Big\{\!
\operatorname{vec}(\boldsymbol{\varepsilon}_{[h]}\boldsymbol{\varepsilon}_{[h]}^\prime)^\prime
\bigl(\boldsymbol{a}_h\boldsymbol{a}_h^\prime \otimes \boldsymbol{a}_h\boldsymbol{a}_h^\prime\bigr)
\operatorname{vec}(\boldsymbol{\varepsilon}_{[h]}\boldsymbol{\varepsilon}_{[h]}^\prime)\Big\}
\nonumber\\[4pt]
=&\sum_{h=2}^G \operatorname{tr}\Big\{
\bigl(\boldsymbol{a}_h\boldsymbol{a}_h^\prime \otimes \boldsymbol{a}_h\boldsymbol{a}_h^\prime\bigr)\mathbb E[
\operatorname{vec}(\boldsymbol{\varepsilon}_{[h]}\boldsymbol{\varepsilon}_{[h]}^\prime)
\operatorname{vec}(\boldsymbol{\varepsilon}_{[h]}\boldsymbol{\varepsilon}_{[h]}^\prime)^\prime]\Big\}
\label{ah0} \\[4pt]
\lesssim&\sum_{h=2}^G
\operatorname{tr}\Big(
\boldsymbol{a}_h\boldsymbol{a}_h^\prime \otimes \boldsymbol{a}_h\boldsymbol{a}_h^\prime
\Big)=\sum_{h=2}^G \|\boldsymbol{a}_h\|_2^4.
\nonumber
\end{align}
}
Note that
\begin{equation}\label{ah}
    \sum_{h=2}^G \,\|\boldsymbol{a}_h\|_2^4\le
    \max_h\|\b a_h\|_2^2\sum_{h=2}^G\|\b a_h\|^2_2=\max_h\|\sum_{g\ne h}\b\pi^\prime\b Z_{[g]}^\prime\b P_{[g,h]}\|_2^2
    \Big(\sum_{h=2}^G\|\sum_{g\ne h}\b\pi^\prime\b Z_{[g]}^\prime\b P_{[g,h]}\|_2^2\Big),
\end{equation}
which completes the proof of Equation~\eqref{B3*} and hence of Equation~\eqref{B_3}. Together with Equations~\eqref{B_1} and~\eqref{B_2}, this establishes Equation~\eqref{lyapunov}.

\textbff{Second, we consider the proof of the condition~\eqref{方差}.}
Let $s^2=\mathbb E(\sum_{h=2}^Gy_{Gh})^2=\sum_{h=2}^G\mathbb E (y_{Gh}^2)$. Denote $C_{1h}=\sum_{g<h}\b\varepsilon_{[g]}^\prime\b P_{[g,h]}\b\varepsilon_{[h]}$, $C_{2h}=\sum_{g<h}(\b\eta_{[g]}^\prime\b P_{[g,h]}\b\varepsilon_{[h]}+\b\eta_{[h]}^\prime\b P_{[h,g]}\b\varepsilon_{[g]})$, $C_{3h}=\big(\sum_{g\ne h}\b\pi^\prime\b Z^\prime_{[g]}\b P_{[g,h]}\big)\b\varepsilon_{[h]}$.
Note that
\[s^2=\mathbb E\Big\{(\operatorname{JAR_C,JS_C})\b V^{-\frac12}\b a(\b a^\prime \b a)^{-1}\b a^\prime\b V^{-\frac12}(\operatorname{JAR_C,JS_C})^\prime\Big\}-\mathbb E(B_{31}^2)\to 1,\]
where the last equality follows from Equation~\eqref{eq:B_{31}}. It remains to prove that, for every $\epsilon>0$,
{\allowdisplaybreaks
\begin{align*}
    &\mathbb{P}\left(
    \left|
    \sum_{h=2}^G
    \mathbb{E}\left(y_{Gh}^2 \mid \mathscr{F}_{h-1}\right)
    - s^2
    \right| > \epsilon
    \right)\\
    =&\mathbb{P}\Biggl(
    \Biggl|
    \sum_{h=2}^G\Bigl\{
    \mathbb{E}\big[
    B_{1h}^2 + B_{2h}^2 + B_{3h}^2
    + 2B_{1h}B_{2h}+2B_{2h}B_{3h}+2B_{1h}B_{3h}
    \mid \mathscr{F}_{h-1}
    \big]\\
    &\quad-
    \mathbb{E}\big[
    B_{1h}^2 + B_{2h}^2 + B_{3h}^2
    + 2B_{1h}B_{2h}+2B_{2h}B_{3h}+2B_{1h}B_{3h}
    \big]\Bigl\}
    \Biggr| > \epsilon
    \Biggr)\to0.
\end{align*}
}
By Slutsky Theorem, it suffices to prove that for $\forall  i,j \in \{1,2,3\}$,
\begin{align}\label{varB}
\mathbb{P}\left(
\left|
\sum_{h=2}^{G}\Big\{
\mathbb{E}\!\left[B_{ih} B_{jh} \mid \mathscr{F}_{h-1}\right]
-
\mathbb{E}\!\left[B_{ih} B_{jh}\right]\Big\}
\right| > \epsilon
\right)\to0,
\end{align}
For simplicity, denote the instance of Equation~\eqref{varB} involving $B_{ih}$ and $B_{jh}$ by $E_{ij}$. It suffices to establish $E_{11}$, $E_{22}$, $E_{33}$, $E_{12}$, $E_{13}$, and $E_{23}$. Because $\mathbb E(B_3^2)=\mathbb E(B_3^2\mid\mathscr F_{h-1})$, \textbff{$E_{33}$ holds automatically.}

\textbff{We consider the proof of Equation $E_{22}$.} Note that
\begin{align*}
\sum_{h=2}^{G}\mathbb{E}\left[C_{2h}^2 \mid \mathscr{F}_{h-1}\right]
&=
\sum_{h=2}^{G}\mathbb{E}\left[
\left(
\sum_{g<h}\boldsymbol{\eta}_{[g]}'\boldsymbol{P}_{[g,h]}\boldsymbol{\varepsilon}_{[h]}
+
\boldsymbol{\eta}_{[h]}'\boldsymbol{P}_{[h,g]}\boldsymbol{\varepsilon}_{[g]}
\right)^2
\Big|
\mathscr{F}_{h-1}
\right]\\[4pt]
&=
\sum_{h=2}^{G}\sum_{g_1,g_2<h}
\mathbb{E}\Bigg[
\Big(
\boldsymbol{\eta}_{[g_1]}'\boldsymbol{P}_{[g_1,h]}\boldsymbol{\varepsilon}_{[h]}\boldsymbol{\varepsilon}_{[h]}'\boldsymbol{P}_{[h,g_2]}\boldsymbol{\eta}_{[g_2]}
+
\boldsymbol{\eta}_{[h]}'\boldsymbol{P}_{[h,g_1]}\boldsymbol{\varepsilon}_{[g_1]}\boldsymbol{\varepsilon}_{[g_2]}'\boldsymbol{P}_{[g_2,h]}\boldsymbol{\eta}_{[h]}\\
&\qquad\qquad
+
\boldsymbol{\eta}_{[g_1]}'\boldsymbol{P}_{[g_1,h]}\boldsymbol{\varepsilon}_{[h]}\boldsymbol{\varepsilon}_{[g_2]}'\boldsymbol{P}_{[g_2,h]}\boldsymbol{\eta}_{[h]}
+
\boldsymbol{\eta}_{[h]}'\boldsymbol{P}_{[h,g_1]}\boldsymbol{\varepsilon}_{[g_1]}\boldsymbol{\varepsilon}_{[h]}'\boldsymbol{P}_{[h,g_2]}\boldsymbol{\eta}_{[g_2]}
\Big)
\Big|
\mathscr{F}_{h-1}
\Bigg]\\[4pt]
&=
\sum_{h=2}^{G}\sum_{g_1,g_2<h}
\Big[
\boldsymbol{\eta}_{[g_1]}'\boldsymbol{P}_{[g_1,h]}\boldsymbol{\Sigma}_{h}\boldsymbol{P}_{[h,g_2]}\boldsymbol{\eta}_{[g_2]}
+
\boldsymbol{\varepsilon}_{[g_1]}'\boldsymbol{P}_{[g_1,h]}\boldsymbol{\Omega}_{h}\boldsymbol{P}_{[h,g_2]}\boldsymbol{\varepsilon}_{[g_2]}\\
&\qquad\qquad
+
\boldsymbol{\eta}_{[g_1]}'\boldsymbol{P}_{[g_1,h]}\boldsymbol{\Xi}_{h}'\boldsymbol{P}_{[h,g_2]}\boldsymbol{\varepsilon}_{[g_2]}
+
\boldsymbol{\varepsilon}_{[g_1]}'\boldsymbol{P}_{[g_1,h]}\boldsymbol{\Xi}_{h}\boldsymbol{P}_{[h,g_2]}\boldsymbol{\eta}_{[g_2]}
\Big].
\end{align*}
For simplicity, we introduce some notations. Define
\[
\quad
\boldsymbol{W}^*_{[g,h]} =
\begin{bmatrix}
\b O & \boldsymbol{P}_{[g,h]}\\
\boldsymbol{P}_{[g,h]} & \b O
\end{bmatrix},
\boldsymbol{W}^*_{[g]} =
\begin{bmatrix}
\b O & \boldsymbol{P}_{[g]}\\
\boldsymbol{P}_{[g]} & \b O
\end{bmatrix},
\quad
\boldsymbol{W}^* =
\begin{bmatrix}
\b O & \boldsymbol{P}\\
\boldsymbol{P} & \b O
\end{bmatrix},
\quad
\boldsymbol{T}^*_{g} =
\begin{bmatrix}
\boldsymbol{T}_{g} & \b O\\
\b O & \boldsymbol{T}_{g}
\end{bmatrix},
\]
where $\boldsymbol{T}_g = \text{diag}\big(\b I_{n_h}\mathbbm{1}_{\{h \ge g\}}\big)$. Moreover, we define $\b S_g=\text{diag}\big(\b I_{n_h}\mathbbm{1}_{\{h \le g\}}\big)$. Then we have
\begin{equation}\label{C221}
 \sum_{h=2}^{G}
    \mathbb{E}\left[C_{2h}^2 \mid \mathscr{F}_{h-1}\right]
    =\sum_{h=2}^{G}\sum_{g_1,g_2<h}
\boldsymbol{v}'_{[g_1]}\,
\boldsymbol{W}^*_{[g_1,h]}\,
\boldsymbol{M}_h\,
\boldsymbol{W}^*_{[h,g_2]}\,
\boldsymbol{v}_{[g_2]}.
\end{equation}
Meanwhile,
\begin{equation}\label{C222}
\begin{aligned}
\sum_{h=2}^{G}\mathbb{E}\left[C_{2h}^2 \right]
&=
\sum_{h=2}^{G}\mathbb{E}\left[
\left(
\sum_{g<h}
\boldsymbol{\eta}_{[g]}'\boldsymbol{P}_{[g,h]}\boldsymbol{\varepsilon}_{[h]}
+
\boldsymbol{\eta}_{[h]}'\boldsymbol{P}_{[h,g]}\boldsymbol{\varepsilon}_{[g]}
\right)^2
\right]\\[4pt]
&=
\sum_{h=2}^{G}\sum_{g<h}
\mathbb{E}\Big[
\boldsymbol{\eta}_{[g]}'\boldsymbol{P}_{[g,h]}\boldsymbol{\varepsilon}_{[h]}\boldsymbol{\varepsilon}_{[h]}'\boldsymbol{P}_{[h,g]}\boldsymbol{\eta}_{[g]}
+
\boldsymbol{\eta}_{[h]}'\boldsymbol{P}_{[h,g]}\boldsymbol{\varepsilon}_{[g]}\boldsymbol{\varepsilon}_{[g]}'\boldsymbol{P}_{[g,h]}\boldsymbol{\eta}_{[h]}\\
&\qquad\qquad
+
\boldsymbol{\eta}_{[g]}'\boldsymbol{P}_{[g,h]}\boldsymbol{\varepsilon}_{[h]}\boldsymbol{\varepsilon}_{[g]}'\boldsymbol{P}_{[g,h]}\boldsymbol{\eta}_{[h]}
+
\boldsymbol{\eta}_{[h]}'\boldsymbol{P}_{[h,g]}\boldsymbol{\varepsilon}_{[g]}\boldsymbol{\varepsilon}_{[h]}'\boldsymbol{P}_{[h,g]}\boldsymbol{\eta}_{[g]}
\Big]\\[4pt]
&=
\sum_{h=2}^{G}\sum_{g<h}
\Big[
\operatorname{tr}(\b P_{[g,h]}\b\Sigma_h\b P_{[h,g]}\b\Omega_g)
+
\operatorname{tr}(\b P_{[h,g]}\b\Sigma_g\b P_{[g,h]}\b\Omega_h)\\
&\qquad\qquad
+
\operatorname{tr}(\b P_{[g,h]}\b\Xi_h^\prime\b P_{[h,g]}\b\Xi^\prime_g)
+
\operatorname{tr}(\b P_{[g,h]}\b\Xi_h\b P_{[h,g]}\b\Xi_g)
\Big]\\
&=\sum_{h=2}^{G}\sum_{g<h}
\operatorname{tr}\!\left(
\boldsymbol{W}^*_{[g,h]}\,
\boldsymbol{M}_h\,
\boldsymbol{W}^*_{[h,g]}\,
\boldsymbol{M}_g
\right).
\end{aligned}
\end{equation}
Then we get the difference between Equation~\eqref{C221} and Equation~\eqref{C222} as
\begin{equation*}
    \sum_{h=2}^{G}\sum_{g<h}
\operatorname{tr}\Bigr[(\b v_{[g]}\b v_{[g]}^\prime-\b M_g)\boldsymbol{W}^*_{[g,h]}\boldsymbol{M}_h\boldsymbol{W}^*_{[h,g]}
\Big]
+\sum_{h=2}^{G}\sum_{g_1\ne g_2<h}
\boldsymbol{v}'_{[g_1]}\boldsymbol{W}^*_{[g_1,h]}\boldsymbol{M}_h\boldsymbol{W}^*_{[h,g_2]}\boldsymbol{v}_{[g_2]}
\end{equation*}
Note that $B_{2h}^2=\dfrac{t_2^2\cdot C_{2h}^2}{n\cdot V_S}$. Then By Markov's inequality and Equation \eqref{eq:V_S}, it is sufficient to prove that
\begin{equation}\label{eq:22-1}
    \mathbb E\Bigr\{\sum_{h=2}^{G}\sum_{g<h}\operatorname{tr}\Bigr[(\b v_{[g]}\b v_{[g]}^\prime-\b M_g)\boldsymbol{W}^*_{[g,h]}\boldsymbol{M}_h\boldsymbol{W}^*_{[h,g]}\Big]\Bigr\}^2=o\{\operatorname{tr}^2(\b P^2)\}.
\end{equation}
\begin{equation}\label{eq:22-2}
    \mathbb E\Big\{\Bigr(\sum_{h=2}^{G}\sum_{g_1\ne g_2<h}
\boldsymbol{v}'_{[g_1]}\boldsymbol{W}^*_{[g_1,h]}\boldsymbol{M}_h\boldsymbol{W}^*_{[h,g_2]}\boldsymbol{v}_{[g_2]}\Bigr)^2\Big\}=o\{\operatorname{tr}^2(\b P^2)\}.
\end{equation}

For Equation \eqref{eq:22-1}, we have
\begin{align*}
&\mathbb E\Bigr\{\sum_{h=2}^{G}\sum_{g<h}
\operatorname{tr}\Bigr[(\b v_{[g]}\b v_{[g]}^\prime-\b M_g)\boldsymbol{W}^*_{[g,h]}\boldsymbol{M}_h\boldsymbol{W}^*_{[h,g]}
\Big]\Bigr\}^2\\[3pt]
=&
\mathbb{E}\Bigr\{
\sum_{h_1,h_2=2}^{G}
\sum_{\substack{g_1<h_1\\ g_2<h_2}}
\operatorname{tr}\!\left[
(\boldsymbol{v}_{[g_1]}\boldsymbol{v}_{[g_1]}'-\boldsymbol{M}_{g_1})
\boldsymbol{W}_{[g_1,h_1]}^*
\boldsymbol{M}_{h_1}
\boldsymbol{W}_{[h_1,g_1]}^*
\right]
\\[3pt]
&\quad
\operatorname{tr}\left[
(\boldsymbol{v}_{[g_2]}\boldsymbol{v}_{[g_2]}'-\boldsymbol{M}_{g_2})
\boldsymbol{W}^*_{[g_2,h_2]}
\boldsymbol{M}_{h_2}
\boldsymbol{W}^*_{[h_2,g_2]}
\right]\Bigr\}\\[3pt]
=&
\mathbb{E}\Bigl\{
\sum_{g=1}^{G}
\sum_{h_1,h_2>g}^G
\operatorname{tr}\left[
(\boldsymbol{v}_{[g]}\boldsymbol{v}_{[g]}'-\boldsymbol{M}_{g})
\boldsymbol{W}^*_{[g,h_1]}
\boldsymbol{M}_{h_1}
\boldsymbol{W}^*_{[h_1,g]}
\right]\\
&\quad \operatorname{tr}\left[
(\boldsymbol{v}_{[g]}\boldsymbol{v}_{[g]}'-\boldsymbol{M}_{g})
\boldsymbol{W}^*_{[g,h_2]}
\boldsymbol{M}_{h_2}
\boldsymbol{W}^*_{[h_2,g]}
\right]\Bigr\}
\\[3pt]
=&
\mathbb{E}\Bigl\{
\sum_{g=1}^{G}
\operatorname{vec}\!\Big(
\sum_{h>g}^G
\boldsymbol{W}^*_{[g,h]}\boldsymbol{M}_h\boldsymbol{W}^*_{[h,g]}
\Big)^{\prime}
\operatorname{vec}\!\left(
\boldsymbol{v}_{[g]}\boldsymbol{v}_{[g]}'-\boldsymbol{M}_g
\right)\\[3pt]
&\quad
\operatorname{vec}\!\left(
\boldsymbol{v}_{[g]}\boldsymbol{v}_{[g]}'-\boldsymbol{M}_g
\right)^{\!\prime}
\operatorname{vec}\!\Big(
\sum_{h>g}^G
\boldsymbol{W}^*_{[g,h]}\boldsymbol{M}_h\boldsymbol{W}^*_{[h,g]}
\Big)\Bigr\}.
\end{align*}
From $C_r$ inequality and Assumptions~\ref{nbounded} and \ref{var}, we have
\begin{equation}\label{vecvecb}
\begin{aligned}
    &\lambda_{\max}\Big\{\mathbb E[\operatorname{vec}(\boldsymbol{v}_{[g]}\boldsymbol{v}_{[g]}'-\boldsymbol{M}_g)\operatorname{vec}(\boldsymbol{v}_{[g]}\boldsymbol{v}_{[g]}'-\boldsymbol{M}_g)^\prime]\Big\}\\
    \le&\mathbb E\Big\{\lambda_{\max}[\operatorname{vec}(\boldsymbol{v}_{[g]}\boldsymbol{v}_{[g]}'-\boldsymbol{M}_g^\prime)\operatorname{vec}(\boldsymbol{v}_{[g]}\boldsymbol{v}_{[g]}'-\boldsymbol{M}_g)^\prime]\Big\}\\
    =&\mathbb E\Big\{\operatorname{vec}(\boldsymbol{v}_{[g]}\boldsymbol{v}_{[g]}'-\boldsymbol{M}_g^\prime)^\prime\operatorname{vec}(\boldsymbol{v}_{[g]}\boldsymbol{v}_{[g]}'-\boldsymbol{M}_g^\prime)\Big\}\\
    =&\mathbb E(\|\b v_{[g]}\|_2^2)^2+\|\b M_g\|_F^2\\
    \lesssim&\mathbb E(\|\b \varepsilon_{[g]}\|_2^4)+\mathbb E(\|\b \eta_{[g]}\|_2^4)+n_g\lambda^2_{\max}(\b M_g)\\
    =&O(1).
\end{aligned}
\end{equation}

Then by Assumption~\ref{var}, we have
$$\begin{aligned}
&\mathbb{E}\Bigl\{
\sum_{g=1}^{G}
\operatorname{vec}\!\Big(
\sum_{h>g}^G
\boldsymbol{W}^*_{[g,h]}\boldsymbol{M}_h\boldsymbol{W}^*_{[h,g]}
\Big)^{\prime}
\operatorname{vec}\!\left(
\boldsymbol{v}_{[g]}\boldsymbol{v}_{[g]}'-\boldsymbol{M}_g
\right)\\
&\quad
\operatorname{vec}\!\left(
\boldsymbol{v}_{[g]}\boldsymbol{v}_{[g]}'-\boldsymbol{M}_g
\right)^{\!\prime}
\operatorname{vec}\!\Big(
\sum_{h>g}^G
\boldsymbol{W}^*_{[g,h]}\boldsymbol{M}_h\boldsymbol{W}^*_{[h,g]}
\Big)\Bigr\}.\\
\lesssim&
\sum_{g=1}^{G}
\operatorname{vec}\!\Big(
\sum_{h>g}^G
\boldsymbol{W}^*_{[g,h]}\boldsymbol{M}_h\boldsymbol{W}_{[h,g]}^*
\Big)^{\prime}
\operatorname{vec}\!\Big(
\sum_{h>g}^G
\boldsymbol{W}^*_{[g,h]}\boldsymbol{M}_h\boldsymbol{W}_{[h,g]}^*
\Big)
\\
=&
\sum_{g=1}^{G}
\operatorname{vec}\!\left(
\boldsymbol{W}_{[g]}^*\boldsymbol{T}_{g+1}^{*}\boldsymbol{M}\boldsymbol{T}_{g+1}^{*}\boldsymbol{W}_{[g]}^{*\prime}
\right)^{\!\prime}
\operatorname{vec}\!\left(
\boldsymbol{W}_{[g]}^*\boldsymbol{T}_{g+1}^{*}\boldsymbol{M}\boldsymbol{T}_{g+1}^{*}\boldsymbol{W}_{[g]}^{*\prime}
\right)
\\
=&
\sum_{g=1}^{G}
\operatorname{tr}\!\left(
\boldsymbol{W}_{[g]}^*\boldsymbol{T}_{g+1}^{*}\boldsymbol{M}\boldsymbol{T}_{g+1}^{*}
\boldsymbol{W}_{[g]}^{*\prime}
\boldsymbol{W}_{[g]}^*\boldsymbol{T}_{g+1}^{*}\boldsymbol{M}\boldsymbol{T}_{g+1}^{*}
\boldsymbol{W}_{[g]}^{*\prime}
\right)\\
\le&\sum_{g=1}^G \|\b W_{[g]}^{*\prime}\b W_{[g]}^*\|_F^2\|\boldsymbol{T}_{g+1}^{*}\|_2^2\|\boldsymbol{M}\|_2^2\|\boldsymbol{T}_{g+1}^{*}\|_2^2\\
\lesssim&\sum_{g=1}^G\operatorname{tr}\{(\b P_{[g]}^\prime\b P_{[g]})^2\}\le\operatorname{tr}\Big\{\Big(\sum_{g=1}^G\b P_{[g]}^\prime\b P_{[g]}\Big)^2\Big\}=\operatorname{tr}(\b P^4).
\end{aligned}$$
By Assumption~\ref{trP}, we can conclude that Equation~\eqref{eq:22-1} holds.

For Equation \eqref{eq:22-2}, by Assumption~\ref{var}, we have
\allowdisplaybreaks
\begin{align*}
&
\mathbb{E}\Big\{
\Big(
\sum_{h=2}^{G}\sum_{g\ne l<h}
\boldsymbol{v}_{[g]}'\boldsymbol{W}^*_{[g,h]}\boldsymbol{M}_h
\boldsymbol{W}^*_{[h,l]}\boldsymbol{v}_{[l]}
\Big)^{2}\Big\}\\[4pt]
=&
\sum_{h_1,h_2=2}^{G}\sum_{g\ne l<\min\{h_1,h_2\}}\mathbb{E}\Big(
\boldsymbol{v}_{[g]}'\boldsymbol{W}^*_{[g,h_1]}\boldsymbol{M}_{h_1}
\boldsymbol{W}^*_{[h_1,l]}\boldsymbol{v}_{[l]}\,
\boldsymbol{v}_{[g]}'\boldsymbol{W}^*_{[g,h_2]}\boldsymbol{M}_{h_2}
\boldsymbol{W}^*_{[h_2,l]}\boldsymbol{v}_{[l]}\Big)\\[4pt]
=&
\sum_{g=1}^G\sum_{l\ne g}^G\sum_{h_1,h_2\ge\max\{g,l\}}^G
\operatorname{tr}\!\Big(
\boldsymbol{M}_g
\boldsymbol{W}^*_{[g,h_1]}\boldsymbol{M}_{h_1}
\boldsymbol{W}^*_{[h_1,l]}\boldsymbol{M}_l
\boldsymbol{W}^*_{[l,h_2]}\boldsymbol{M}_{h_2}
\boldsymbol{W}^*_{[h_2,g]}
\Big)\\[4pt]
=&\sum_{g=1}^G\sum_{l\ne g}^G
\operatorname{tr}\!\Big\{
\boldsymbol{M}_g
\Big(\sum_{h\ge\max\{g,l\}}
\boldsymbol{W}^*_{[g,h]}\boldsymbol{M}_h
\boldsymbol{W}^*_{[h,l]}
\Big)
\boldsymbol{M}_l
\Big(\sum_{h\ge\max\{g,l\}}
\boldsymbol{W}^*_{[g,h]}\boldsymbol{M}_h
\boldsymbol{W}^*_{[h,l]}
\Big)^{\!\prime}
\Big\}\\[4pt]
\lesssim&
\sum_{g=1}^G\sum_{l<g}
\operatorname{tr}\!\Big(
\boldsymbol{W}_{[g]}^{*}
\boldsymbol{T}^{*}_g
\boldsymbol{M}
\boldsymbol{T}^{*}_g
\boldsymbol{W}_{[l]}^{*\prime}
\boldsymbol{W}_{[l]}^{*}
\boldsymbol{T}^{*}_g
\boldsymbol{M}
\boldsymbol{T}^{*}_g
\boldsymbol{W}_{[g]}^{*\prime}
\Big)\\[4pt]
=&\sum_{g=1}^G
\operatorname{tr}\!\Big\{
\boldsymbol{W}_{[g]}^{*}
\boldsymbol{T}^{*}_g
\boldsymbol{M}
\boldsymbol{T}^{*}_g
\Big(\sum_{l<g}
\boldsymbol{W}_{[l]}^{*\prime}
\boldsymbol{W}_{[l]}^{*}
\Big)
\boldsymbol{T}^{*}_g
\boldsymbol{M}
\boldsymbol{T}^{*}_g
\boldsymbol{W}_{[g]}^{*\prime}
\Big\}\\
=&\sum_{g=1}^G
\operatorname{tr}\!\Big(
\boldsymbol{W}_{[g]}^{*}
\boldsymbol{T}^{*}_g
\boldsymbol{M}
\boldsymbol{T}^{*}_g
\b W^*\b S^*_{g-1}\b W^*
\boldsymbol{T}^{*}_g
\boldsymbol{M}
\boldsymbol{T}^{*}_g
\boldsymbol{W}_{[g]}^{*\prime}
\Big)\\
\le\;& \sum_{g=1}^G
\operatorname{tr}\!\Big\{ (\boldsymbol{W}_{[g]}^\ast)\T\boldsymbol{W}_{[g]}^\ast \Big\}\,
\big\|\boldsymbol{T}_g^\ast \boldsymbol{M}\boldsymbol{T}_g^\ast\big\|_2^{\,2}\,
\big\|\boldsymbol{W}^\ast\big\|_2^{\,2}
\\
\lesssim\;& \lambda_{\max}(\boldsymbol{P}^2)
\operatorname{tr}(\sum_{g=1}^G \boldsymbol{P}_{[g]}\T\boldsymbol{P}_{[g]})
= \lambda_{\max}^2(\boldsymbol{P})\operatorname{tr}(\boldsymbol{P}^2).
\end{align*}
By Assumption~\ref{trP}, note that
\begin{equation}\label{eq:lamdaP}
    \frac{\lambda_{\max}^2(\b P)}{\tr(\b P^2)}=\sqrt{\frac{\lambda_{\max}^4(\b P)}{\tr^2(\b P^2)}}\leq\sqrt{\frac{\operatorname{tr}(\bm{P}^4)}{\tr^2(\b P^2)}}\to0.
\end{equation}
Then we can obtain that Equation \eqref{eq:22-2} holds.
Then by Assumption~\ref{trP}, we can conclude that Equation \eqref{eq:22-2} holds, which completes the proof of Equation $E_{22}$.

\textbff{Now we consider the proof of Equation $E_{11}$.} It is a simpler case of $E_{22}$. Note that
\begin{align*}
\sum_{h=2}^{G}\mathbb{E}\left[C_{1h}^2 \mid \mathscr{F}_{h-1}\right]
&=
\sum_{h=2}^{G}\mathbb{E}\left[
\Big(
\sum_{g<h}\boldsymbol{\varepsilon}_{[g]}'\boldsymbol{P}_{[g,h]}\boldsymbol{\varepsilon}_{[h]}
\Big)^2
\Big|
\mathscr{F}_{h-1}
\right]\\[4pt]
&=
\sum_{h=2}^{G}\sum_{g_1,g_2<h}
\mathbb{E}\Big[
\boldsymbol{\varepsilon}_{[g_1]}'\boldsymbol{P}_{[g_1,h]}\boldsymbol{\varepsilon}_{[h]}\boldsymbol{\varepsilon}_{[h]}'\boldsymbol{P}_{[h,g_2]}\boldsymbol{\varepsilon}_{[g_2]}
\Big|
\mathscr{F}_{h-1}
\Big]\\[4pt]
&=
\sum_{h=2}^{G}\sum_{g_1,g_2<h}
\boldsymbol{\varepsilon}_{[g_1]}'\boldsymbol{P}_{[g_1,h]}\boldsymbol{\Sigma}_{h}\boldsymbol{P}_{[h,g_2]}\boldsymbol{\varepsilon}_{[g_2]}.
\end{align*}
On the other hand,
\begin{align*}
\sum_{h=2}^{G}\mathbb{E}\left[C_{1h}^2 \right]
&=
\sum_{h=2}^{G}\mathbb{E}\left[
\Big(
\sum_{g<h}
\boldsymbol{\varepsilon}_{[g]}'\boldsymbol{P}_{[g,h]}\boldsymbol{\varepsilon}_{[h]}
\Big)^2
\right]\\[4pt]
&=
\sum_{h=2}^{G}\sum_{g<h}
\mathbb{E}\Big(
\boldsymbol{\varepsilon}_{[g]}'\boldsymbol{P}_{[g,h]}\boldsymbol{\varepsilon}_{[h]}\boldsymbol{\varepsilon}_{[h]}'\boldsymbol{P}_{[h,g]}\boldsymbol{\varepsilon}_{[g]}
\Big)\\[4pt]
&=
\sum_{h=2}^{G}\sum_{g<h}
\operatorname{tr}(\b P_{[g,h]}\b\Sigma_h\b P_{[h,g]}\b\Sigma_g).
\end{align*}
Note that $B_{1h}^2=\dfrac{t_1^2\cdot C_{1h}^2}{K\cdot V_{AR}}$. Then we just need to replace $\boldsymbol{v}$, $\boldsymbol{W}^*$, and $\boldsymbol{M}$ in Equation~\eqref{C221} and Equation~\eqref{C222} with $\boldsymbol{\varepsilon}$, $\boldsymbol{P}$, and $\boldsymbol{\Sigma}$, respectively, and then repeat exactly the same steps. Finally, combined with Assumption~\ref{trP} and Equation~\eqref{eq:V_AR}, Equation $E_{11}$ will be proved.

\textbff{Next we consider the proof of Equation $E_{13}$.} Obviously, $\mathbb E(C_{1h}C_{3h})=0$.
\begin{equation}\label{C13}
\begin{aligned}
    \sum_{h=2}^G\mathbb E \left[ C_{1h}C_{3h}|\mathscr F_{h-1}\right]=&\sum_{h=2}^G\mathbb E \left[\Bigr(\sum_{g<h}\b\varepsilon_{[g]}^\prime\b P_{[g,h]}\b\varepsilon_{[h]}\Bigr)\Bigr(\sum_{g\ne h}\b\pi^\prime\b Z^\prime_{[g]}\b P_{[g,h]}\Bigr)\b\varepsilon_{[h]}\Big|\mathscr F_{h-1}\right]\\
    =&\sum_{h=2}^G\mathbb E \left[\Bigr(\sum_{g< h}\b\varepsilon_{[g]}^\prime\b P_{[g,h]}\b\varepsilon_{[h]}\Bigr)\Bigr(\sum_{g\ne h}\b\pi^\prime\b Z^\prime_{[g]}\b P_{[g,h]}\Bigr)\b\varepsilon_{[h]}\Big|\mathscr F_{h-1}\right]\\
    =&\sum_{h=2}^G \sum_{g< h}\b\varepsilon_{[g]}^\prime\b P_{[g,h]}\b\Sigma_h\b a_h.
\end{aligned}
\end{equation}
Denote $\b L$ as the lower-triangular block matrix of $\b P$ with its $(h,g)$th block entry $ \b L_{[h,g]} =  \mathbbm{1}_{h>g}\b P_{[h,g]}$. From Assumption \ref{var}, we have
\begin{align*}
\mathbb{E}\Big\{\Big(\sum_{h=2}^G\sum_{g< h}
\boldsymbol{\varepsilon}_{[g]}^\prime
\boldsymbol{P}_{[g,h]}\boldsymbol{\Sigma}_h\boldsymbol{a}_h\Big)^2\Big\}
&=\sum_{h,h'=2}^G\sum_{g<h}\sum_{g'<h'}
\mathbb{E}\left[
(\boldsymbol{\varepsilon}_{[g]}^\prime\boldsymbol{P}_{[g,h]}\boldsymbol{\Sigma}_h\boldsymbol{a}_h)
(\boldsymbol{a}_{h'}^\prime\boldsymbol{\Sigma}_{h'}\boldsymbol{P}_{[h',g']}\boldsymbol{\varepsilon}_{[g']})
\right]\\
&
\le\sum_{h,h'=2}^G\sum_{g<\min(h,h')}
\operatorname{tr}\!\Big(
\boldsymbol{P}_{[g,h]}\boldsymbol{\Sigma}_h\boldsymbol{a}_h
\boldsymbol{a}_{h'}^\prime\boldsymbol{\Sigma}_{h'}\boldsymbol{P}_{[h',g]}
\Big)\\
&
\le\sqrt{\sum_{h,h'=2}^G\|\sum_{g<\min(h,h')}\b P_{[h',g]}\b P_{[g,h]}\|_F^2}\sqrt{\sum_{h,h'=2}\|\b\Sigma_h\b a_h\b a_{h'}\b \Sigma_{h'}\|_F^2}\\
&\lesssim
\sum_{h,h'=2}^G\|\sum_{g=1}^G \b L_{[h',g]}\b L_{[h,g]}\T\|_F\sum_{h=1}^G\|\b a_h\|^2_2\\
&\le
\sqrt{\|\b L\b L\T\|_F^2}\sum_{h=1}^G\|\b a_h\|^2_2\\
&\lesssim\sqrt{\tr(\b P^4)}\sum_{h=1}^G\|\b a_h\|^2_2,
\end{align*}
where the last inequality holds by Lemma~\ref{lemma:triangle}. Then by Markov's inequality, Assumption \ref{trP}, Equations \eqref{eq:V_AR} and \eqref{eq:V_S}, Equation $E_{13}$ has been proved.

\textbff{We then consider the proof of Equation $E_{23}$.} Obviously, $\mathbb E(C_{2h}C_{3h})=0$.
\begin{align*}
    \sum_{h=2}^G\mathbb E\left[C_{2h}C_{3h}|\mathscr F_{h-1}\right]=&\sum_{h=2}^G\mathbb E\left[\Bigr\{\sum_{g<h}(\b\eta_{[g]}^\prime\b P_{[g,h]}\b\varepsilon_{[h]}+\b\eta_{[h]}^\prime\b P_{[h,g]}\b\varepsilon_{[g]})\Bigr\}\b a_h\b\varepsilon_{[h]}\Big|\mathscr F_{h-1}\right]\\
    =&\sum_{h=2}^G
\Bigg[
\Big(\sum_{g<h}\boldsymbol{\eta}_{[g]}^\prime\boldsymbol{P}_{[g,h]}\Big)
\boldsymbol{\Sigma}_h
\b a_h
+\Big(\sum_{g<h}\boldsymbol{\varepsilon}_{[g]}^\prime\boldsymbol{P}_{[g,h]}\Big)
\boldsymbol{\Xi}_h
\b a_h
\Bigg].
\end{align*}
Note that $B_{2h}B_{3h}=\dfrac{t_2^2C_{2h}C_{3h}}{n\cdot V_{S}}$. Combined with Equation \eqref{eq:V_S}, we just need to replace $\b\varepsilon$ and $\b\Sigma$ in Equation~\eqref{C13} with
$\b \eta$ and $\b\Xi$ then Equation $E_{23}$ will be proved.

\textbff{Finally, we consider the proof of Equation $E_{12}$.} Note that
\begin{equation}\label{C121}
\begin{aligned}
\sum_{h=2}^G\mathbb E\left[C_{1h}C_{2h}\mid\mathscr F_{h-1}\right]
&=\sum_{h=2}^{G}\mathbb{E}\Biggl[\Big(\sum_{g<h}\boldsymbol{\varepsilon}_{[h]}^{\prime}\boldsymbol{P}_{[h,g]}\boldsymbol{\varepsilon}_{[g]}\Big)
\Big(\sum_{g<h}\boldsymbol{\eta}_{[h]}^{\prime}\boldsymbol{P}_{[h,g]}\boldsymbol{\varepsilon}_{[g]}
+\boldsymbol{\eta}_{[g]}^{\prime}\boldsymbol{P}_{[g,h]}\boldsymbol{\varepsilon}_{[h]}\Big)
\Big|\mathscr{F}_{h-1}\Biggr]\\
&=\sum_{h=2}^{G}\sum_{g<h}\mathbb{E}\Bigl(
\boldsymbol{\varepsilon}_{[h]}^{\prime}\boldsymbol{P}_{[h,g]}\boldsymbol{\varepsilon}_{[g]}
\boldsymbol{\varepsilon}_{[g]}^{\prime}\boldsymbol{P}_{[g,h]}\boldsymbol{\eta}_{[h]}
+\boldsymbol{\varepsilon}_{[h]}^{\prime}\boldsymbol{P}_{[h,g]}\boldsymbol{\varepsilon}_{[g]}
\boldsymbol{\varepsilon}_{[h]}^{\prime}\boldsymbol{P}_{[h,g]}\boldsymbol{\eta}_{[g]}
\Bigm|\mathscr{F}_{h-1}\Bigr)\\
&=\sum_{h=2}^{G}\sum_{g<h}
\Bigl(
\boldsymbol{\varepsilon}_{[g]}^{\prime}\boldsymbol{P}_{[g,h]}\boldsymbol{\Xi}_h\boldsymbol{P}_{[h,g]}\boldsymbol{\varepsilon}_{[g]}
+\boldsymbol{\varepsilon}_{[g]}^{\prime}\boldsymbol{P}_{[g,h]}\boldsymbol{\Sigma}_h\boldsymbol{P}_{[h,g]}\boldsymbol{\eta}_{[g]}
\Bigr).
\end{aligned}
\end{equation}

On the other hand,
\begin{equation}\label{C122}
\begin{aligned}
    \sum_{h=2}^{G}\mathbb{E}\left[C_{1h}C_{2h}\right]
&=\sum_{h=2}^{G}\mathbb{E}\Biggl[
\Big\{\sum_{g<h}
\boldsymbol{\varepsilon}_{[h]}^{\prime}\boldsymbol{P}_{[h,g]}\boldsymbol{\varepsilon}_{[g]}
\Big\}
\Big\{\sum_{g<h}
\big(
\boldsymbol{\eta}_{[h]}^{\prime}\boldsymbol{P}_{[h,g]}\boldsymbol{\varepsilon}_{[g]}
+\boldsymbol{\eta}_{[g]}^{\prime}\boldsymbol{P}_{[g,h]}\boldsymbol{\varepsilon}_{[h]}
\big)
\Big\}
\Biggr]\\
&=\sum_{h=2}^{G}\sum_{g<h}\mathbb{E}\Bigl(
\boldsymbol{\varepsilon}_{[h]}^{\prime}\boldsymbol{P}_{[h,g]}\boldsymbol{\varepsilon}_{[g]}\,
\boldsymbol{\eta}_{[h]}^{\prime}\boldsymbol{P}_{[h,g]}\boldsymbol{\varepsilon}_{[g]}
+\boldsymbol{\varepsilon}_{[h]}^{\prime}\boldsymbol{P}_{[h,g]}\boldsymbol{\varepsilon}_{[g]}\,
\boldsymbol{\eta}_{[g]}^{\prime}\boldsymbol{P}_{[g,h]}\boldsymbol{\varepsilon}_{[h]}
\Bigr) \\
&=\sum_{h=2}^{G}\sum_{g<h}
\Bigl\{
\operatorname{tr}\!\big(\boldsymbol{P}_{[h,g]}\boldsymbol{\Sigma}_{g}\boldsymbol{P}_{[g,h]}\boldsymbol{\Xi}_{h}\big)
+\operatorname{tr}\!\big(\boldsymbol{P}_{[h,g]}\boldsymbol{\Xi}^\prime_{g}\boldsymbol{P}_{[g,h]}\boldsymbol{\Sigma}_{h}\big)
\Bigr\}.
\end{aligned}
\end{equation}
Then we get the difference between Equation~\eqref{C121} and Equation~\eqref{C122} as
\[
\sum_{h=2}^{G}\sum_{g<h}
\Bigl\{
\operatorname{tr}\!\big[(\b \varepsilon_{[g]}\b\varepsilon^\prime_{[g]}-\b\Sigma_g)\boldsymbol{P}_{[g,h]}\boldsymbol{\Xi}_{h}\b P_{[h,g]}\big]
+\operatorname{tr}\!\big[(\b \eta_{[g]}\b\varepsilon^\prime_{[g]}-\b\Xi_g)\boldsymbol{P}_{[g,h]}\boldsymbol{\Sigma}_{h}\b P_{[h,g]}\big]
\Bigr\}.
\]
Note that we just need to consider the first term, because we can replace $\b\varepsilon$, $\b\Sigma$ and $\b\Xi$ in the first term with
$\b \eta$, $\b\Xi$ and $\b\Sigma$ in the second term. Note that $B_{1h}B_{2h}=\dfrac{t_1t_2C_{1h}C_{2h}}{\sqrt{n\cdot K \cdot V_{AR}\cdot V_{S}}}$. Then combined with Markov's inequality, Equation~\eqref{eq:V_AR} and \eqref{eq:V_S}, it suffices to prove
\begin{equation}\label{eq:E_12}
 \mathbb{E}\Bigg[
\Bigg(
\sum_{h=2}^{G} \sum_{g<h}
\operatorname{tr}\!\Big(
(\boldsymbol{\varepsilon}_{[g]}\boldsymbol{\varepsilon}_{[g]}\T
- \boldsymbol{\Sigma}_g)
\boldsymbol{P}_{[g, h]} \boldsymbol{\Xi}_{h} \boldsymbol{P}_{[h, g]}
\Big)
\Bigg)^2
\Bigg]
= o\!\left\{\operatorname{tr}^2(\boldsymbol{P}^2)\right\}.
\end{equation}
Then, by Assumption~\ref{var},
\begin{align*}
&\mathbb{E}\Biggl(\Big\{\sum_{h=2}^{G} \sum_{g<h} \operatorname{tr}\!\left[\left(\b\varepsilon_{[g]}\boldsymbol{\varepsilon}_{[g]}^{\prime}-\boldsymbol{\Sigma}_g\right) \boldsymbol{P}_{[g, h]} \boldsymbol{\Xi}_{h} \boldsymbol{P}_{[h, g]}\right]\Big\}^{2} \Biggr) \\ =&\mathbb{E}\Bigl\{\sum_{g=1}^G\sum_{h_1,h_2>g}^G \operatorname{tr}\left[\left(\b\varepsilon_{[g]}\boldsymbol{\varepsilon}_{[g]}^{\prime}-\boldsymbol{\Sigma}_g\right) \boldsymbol{P}_{[g, h_1]} \boldsymbol{\Xi}_{h_1} \boldsymbol{P}_{[h_1, g]}\right] \\ &\quad \operatorname{tr}\left[\left(\b\varepsilon_{[g]}\boldsymbol{\varepsilon}_{[g]}^{\prime}-\boldsymbol{\Sigma}_g\right) \boldsymbol{P}_{[g, h_2]} \boldsymbol{\Xi}_{h_2} \boldsymbol{P}_{[h_2, g]}\right]\Bigr\}\\
=& \mathbb{E}\Big\{\sum_{g=1}^{G} \operatorname{vec}\!\left(\boldsymbol T_g \boldsymbol{\Xi} \boldsymbol T_g\right)^{\prime}\left(\boldsymbol{P}_{[g]}^{\prime} \otimes \boldsymbol{P}_{[g]}^{\prime}\right) \operatorname{vec}\!\left(\b\varepsilon_{[g]}\boldsymbol{\varepsilon}_{[g]}^{\prime}-\boldsymbol{\Sigma}_g\right) \\& \quad \operatorname{vec}\!\left(\b\varepsilon_{[g]}\boldsymbol{\varepsilon}_{[g]}^{\prime}-\boldsymbol{\Sigma}_g\right)^{\prime}\left(\boldsymbol{P}_{[g]} \otimes \boldsymbol{P}_{[g]}\right) \operatorname{vec}\!\left(\boldsymbol{T}_{g} \boldsymbol{\Xi} \boldsymbol{T}_{g}\right) \Big\} \\ \lesssim& \sum_{g=1}^{G}  \operatorname{vec}\!\left(\boldsymbol T_g \boldsymbol{\Xi} \boldsymbol T_g\right)^{\prime}\left(\boldsymbol{P}_{[g]}^{\prime} \otimes \boldsymbol{P}_{[g]}^{\prime}\right) \left(\boldsymbol{P}_{[g]} \otimes \boldsymbol{P}_{[g]}\right) \operatorname{vec}\!\left(\boldsymbol{T}_{g} \boldsymbol{\Xi} \boldsymbol{T}_{g}\right)\\
=&\sum_{g=1}^{G}
\operatorname{tr}\!\left[
(\boldsymbol{P}_{[g]}^{\prime}\boldsymbol{P}_{[g]})
(\boldsymbol{T}_g\boldsymbol{\Xi}\boldsymbol{T}_g)
(\boldsymbol{P}_{[g]}^{\prime}\boldsymbol{P}_{[g]})
(\boldsymbol{T}_g\boldsymbol{\Xi}\boldsymbol{T}_g)^{\prime}
\right]\\
\lesssim&\sum_{g=1}^{G}
\operatorname{tr}\!\left[
(\boldsymbol{P}_{[g]}^{\prime}\boldsymbol{P}_{[g]})^2
\right]\le\operatorname{tr}\Big\{(\sum_{g=1}^G\b P_{[g]}^\prime\b P_{[g]})^2\Big\}=\operatorname{tr}(\b P^4),
\end{align*}
where the first inequality holds similarly to Equation~\eqref{vecvecb}, just replacing $\b v$ and $\b M$ with $\b\varepsilon$ and $\b \Sigma$, respectively. Then from Assumption~\ref{trP}, Equation \eqref{eq:E_12} holds, indicating that Equation $E_{12}$ holds.

We have proved Equations $E_{11}$, $ E_{22}$, $E_{33}$, $E_{12}$, $E_{13}$, $E_{23}$, then Equation~\eqref{方差} has been proved. Combined with Equation~\eqref{lyapunov}, we finish our proof.

\end{proof}

\subsection{The proof of Theorem~\ref{alter:S}}
\begin{proof}
($\mathrm{i}$)
    Note that $\b e=\b y-\beta_0\b x=\b y-\beta\b x+\Delta\b x=\b \varepsilon+\Delta\b x$, then
    \[
        \sum_{g=1}^G\sum_{h\ne g}^G\b x_{[g]}^\prime\b P_{[g,h]}\b e_{[h]}=\sum_{g=1}^G\sum_{h\ne g}^G\b x_{[g]}^\prime\b P_{[g,h]}\b \varepsilon_{[h]}+\sum_{g=1}^G\sum_{h\ne g}^G\b x_{[g]}^\prime\b P_{[g,h]}\b x_{[h]}\Delta.
    \]
    Furthermore, we have
    \[
        \sum_{g=1}^G\sum_{h\ne g}^G\b x_{[g]}^\prime\b P_{[g,h]}\b x_{[h]}=\underbrace{\sum_{g=1}^G\sum_{h\ne g}^G\b \eta_{[g]}^\prime\b P_{[g,h]}\b \eta_{[h]}}_{G_1}+\underbrace{2\sum_{g=1}^G\sum_{h\ne g}^G\b \pi\T\b Z_{[g]}^\prime\b P_{[g,h]}\b \eta_{[h]}}_{G_2}+\underbrace{\sum_{g=1}^G\sum_{h\ne g}^G\b \pi\T\b Z_{[g]}^\prime\b P_{[g,h]}\b Z_{[h]}\b\pi}_{G_3}.
    \]

Now we prove $G_1=o_\mathbb P(G_3)$ and $G_2=o_\mathbb P(G_3)$, then $\sum_{g\ne h}\b x_{[g]}^\prime\b P_{[g,h]}\b x_{[h]}=G_3\{1+o_\mathbb P(1)\}$. For $G_1$, by Assumption~\ref{var}, we have
$$\begin{aligned}
     \mathbb E\Big(\sum_{g=1}^G\sum_{h\ne g}^G\b \eta_{[g]}^\prime\b P_{[g,h]}\b \eta_{[h]}\Big)^2&=2\sum_{g=1}^G\sum_{h\ne g}^G \mathbb E\Big(\b\eta_{[g]}^\prime\b P_{[g,h]}\b \eta_{[h]}\b \eta_{[h]}\T\b P_{[h,g]}\b\eta_{[g]}\Big)\\
     &=2\sum_{g=1}^G\sum_{h\ne g}^G \operatorname{tr}\!\Big(\b\Omega_g\b P_{[g,h]}\b\Omega_h\b P_{[h,g]}\Big)\\
     &\lesssim\sum_{g=1}^G\sum_{h\ne g}^G\|\b P_{[h,g]}\|_F^2\le\operatorname{tr}(\b P^2).
\end{aligned}$$
For $G_2$, by Assumption~\ref{var}, we have
$$\begin{aligned}
    \mathbb E\Big(\sum_{g=1}^G\sum_{h\ne g}^G\b \pi\T \b Z_{[g]}^\prime\b P_{[g,h]}\b \eta_{[h]}\Big)^2&=\sum_{h=1}^G\sum_{g,l\ne h}^G \mathbb E\Big(\b\pi\T\b Z_{[g]}^\prime\b P_{[g,h]}\b \eta_{[h]}\b \eta_{[h]}\T\b P_{[h,l]}\b\Z_{[l]}\b\pi\Big)\\
    &=\sum_{h=1}^G\sum_{g,l\ne h}^G \b\pi\T\b Z_{[g]}^\prime\b P_{[g,h]}\b\Omega_h\b P_{[h,l]}\b\Z_{[l]}\b\pi\\
    &\lesssim \sum_{h=1}^G\Big(\sum_{g=1}^G\b\pi\T\b Z_{[g]}^\prime\b W_{[g,h]}\Big)\Big(\sum_{g=1}^G\b\pi\T\b Z_{[g]}^\prime\b W_{[g,h]}\Big)^\prime\\
    &\lesssim \|\b W\b Z\b\pi\|_2^2+\tr(\b P^2).
\end{aligned}$$
Then by ${\tr(\b P^2)}/{\mathcal C^2}\to0$, Lemma~\ref{lemma:1} and Markov's inequality, we get the conclusion.

Similarly, we can obtain that
\[
        \sum_{g=1}^G\sum_{h\ne g}^G\b x_{[g]}^\prime\b P_{[g,h]}\b \varepsilon_{[h]}=\sum_{g=1}^G\sum_{h\ne g}^G\b \eta_{[g]}^\prime\b P_{[g,h]}\b \varepsilon_{[h]}+\sum_{g=1}^G\sum_{h\ne g}^G\b \pi\T\b Z_{[g]}^\prime\b P_{[g,h]}\b \varepsilon_{[h]}.
    \]
For the first part, from Assumption~\ref{var}, we have
\begin{align*}
\mathbb E\Big(\sum_{g=1}^G\sum_{h\ne g}^G\b \eta_{[g]}^\prime\b P_{[g,h]}\b \varepsilon_{[h]}\Big)^2&=\sum_{g=1}^G\sum_{h\ne g}^G\Big\{ \mathbb E(\b\eta_{[g]}^\prime\b P_{[g,h]}\b \varepsilon_{[h]}\b \varepsilon_{[h]}\T\b P_{[h,g]}\b\eta_{[g]})+\mathbb E(\b\eta_{[g]}^\prime\b P_{[g,h]}\b \eta_{[h]}\b \varepsilon_{[h]}\T\b P_{[h,g]}\b\varepsilon_{[g]})\Big\}\\
&\lesssim\sum_{g=1}^G\sum_{h\ne g}^G\|\b P_{[h,g]}\|_F^2\le\operatorname{tr}(\b P^2),
\end{align*}
The second part is analogous to $G_2$, with $\b\eta$ replaced by $\b\varepsilon$. The same argument gives $\sum_{g=1}^G\sum_{h\ne g}^G\b\pi\T\b Z_{[g]}^\prime\b P_{[g,h]}\b\varepsilon_{[h]}=o_{\mathbb P}(G_3)$. Therefore, $\sum_{g=1}^G\sum_{h\ne g}^G\b x_{[g]}^\prime\b P_{[g,h]}\b e_{[h]}=\Delta\mathcal C\{1+o_{\mathbb P}(1)\}$.

On the other hand, we have
\begin{align*}
    n\widehat{V}_{S}
&= \sum_{h=1}^G\sum_{g_1, g_2\ne h}^G
\boldsymbol{x}'_{[g_1]} \boldsymbol{P}_{[g_1,h]}
\boldsymbol e_{[h]}
\boldsymbol e'_{[h]}
\boldsymbol{P}_{[h,g_2]} \boldsymbol{x}_{[g_2]}
+ \sum_{g=1}^G\sum_{h\neq g}^G
\boldsymbol{x}'_{[g]} \boldsymbol{P}_{[g,h]}
\boldsymbol e_{[h]}
\boldsymbol e'_{[g]}
\boldsymbol{P}_{[g,h]} \boldsymbol{x}_{[h]}\\
&=
\underbrace{\sum_{h=1}^G \sum_{g_1,g_2\ne h}^G
\boldsymbol{x}'_{[g_1]} \boldsymbol{P}_{[g_1,h]}
\boldsymbol{\varepsilon}_{[h]} \boldsymbol{\varepsilon}'_{[h]}
\boldsymbol{P}_{[h,g_2]} \boldsymbol{x}_{[g_2]}
+
\sum_{g=1}^G\sum_{h\neq g}^G
\boldsymbol{x}'_{[g]} \boldsymbol{P}_{[g,h]}
\boldsymbol{\varepsilon}_{[h]} \boldsymbol{\varepsilon}'_{[g]}
\boldsymbol{P}_{[g,h]} \boldsymbol{x}_{[h]}}_{K_1}
\\[4pt]
&\quad
+
2\Delta \underbrace{\Bigg[
\sum_{h=1}^G \sum_{g_1,g_2\ne h}^G
\boldsymbol{x}'_{[g_1]} \boldsymbol{P}_{[g_1,h]}
\boldsymbol{\varepsilon}_{[h]} \boldsymbol{x}'_{[h]}
\boldsymbol{P}_{[h,g_2]} \boldsymbol{x}_{[g_2]}+
\sum_{g=1}^G\sum_{h\neq g}^G
\boldsymbol{x}'_{[g]} \boldsymbol{P}_{[g,h]}
\boldsymbol{\varepsilon}_{[h]} \boldsymbol{x}'_{[g]}
\boldsymbol{P}_{[g,h]} \boldsymbol{x}_{[h]}
\Bigg]}_{K_2}
\\[4pt]
&\quad
+
\Delta^2 \underbrace{
\Bigg[
\sum_{h=1}^G \sum_{g_1,g_2\ne h}^G
\boldsymbol{x}'_{[g_1]} \boldsymbol{P}_{[g_1,h]}
\boldsymbol{x}_{[h]} \boldsymbol{x}'_{[h]}
\boldsymbol{P}_{[h,g_2]} \boldsymbol{x}_{[g_2]}
+
\sum_{g=1}^G\sum_{h\neq g}^G
\boldsymbol{x}'_{[g]} \boldsymbol{P}_{[g,h]}
\boldsymbol{x}_{[h]} \boldsymbol{x}'_{[g]}
\boldsymbol{P}_{[g,h]} \boldsymbol{x}_{[h]}
\Bigg]}_{K_3}.
\end{align*}

For the first part of $K_1$, from Assumption \ref{var}, we have
\allowdisplaybreaks
\begin{align*}
&\mathbb E\Big|\sum_{h=1}^G \sum_{g_1,g_2\ne h}^G
\boldsymbol{x}'_{[g_1]} \boldsymbol{P}_{[g_1,h]}
\boldsymbol{\varepsilon}_{[h]} \boldsymbol{\varepsilon}'_{[h]}
\boldsymbol{P}_{[h,g_2]} \boldsymbol{x}_{[g_2]}\Big|\\
=&\sum_{h=1}^G\mathbb E \Big\{\Big(\sum_{g\ne h}^G\boldsymbol{x}'_{[g]} \boldsymbol{P}_{[g,h]}\Big)\b\Sigma_h\Big(\sum_{g\ne h}^G\boldsymbol{P}_{[h,g]} \boldsymbol{x}_{[g]}\Big)\Big\}\\
\lesssim&\sum_{h=1}^G\mathbb E \Big\{\Big[\sum_{g=1}^G(\boldsymbol{\pi}'\b Z_{[g]}\T+\b\eta_{[g]}') \boldsymbol{W}_{[g,h]}\Big]\Big[\sum_{g=1}^G\boldsymbol{W}_{[h,g]}(\b Z_{[g]}\boldsymbol{\pi}+\b\eta_{[g]})\Big]\Big\}\\
\lesssim&\sum_{h=1}^G\Big(\sum_{g=1}^G\boldsymbol{\pi}'\b Z_{[g]}\T \boldsymbol{W}_{[g,h]}\Big)\Big(\sum_{g=1}^G\boldsymbol{W}_{[h,g]} \boldsymbol{Z}_{[g]}\b\pi\Big)+\mathbb E\Big\{\sum_{h=1}^G\Big(\sum_{g=1}^G\boldsymbol{\eta}_{[g]}\T \boldsymbol{W}_{[g,h]}\Big)\Big(\sum_{g=1}^G\boldsymbol{W}_{[h,g]} \boldsymbol{\eta}_{[g]}\Big)\Big\}\\
\lesssim&\|\b W\b Z\b\pi\|_2^2+\tr(\b P^2).
\end{align*}

For the second part of $K_1$, we have
\begin{align*}
   & \mathbb E\Big|\sum_{g=1}^G\sum_{h\ne g}^G
\boldsymbol{x}'_{[g]} \boldsymbol{P}_{[g,h]}
\boldsymbol{\varepsilon}_{[h]} \boldsymbol{\varepsilon}'_{[g]}
\boldsymbol{P}_{[g,h]} \boldsymbol{x}_{[h]}\Big|\\
\le&\sum_{g=1}^G\sum_{h\ne g}^G\mathbb E\Big|\operatorname{vec}(\b\varepsilon_{[h]}\b x_{[h]}')'(\b P_{[h,g]}\otimes\b P_{[h,g]})\operatorname{vec}(\b x_{[g]}\b\varepsilon_{[g]}')\Big|\\
\lesssim&\sum_{g=1}^G\sum_{h\ne g}^G\|\b P_{[h,g]}\|_F^2\mathbb E\big(\|\operatorname{vec}(\b x_{[g]} \b\varepsilon_{[g]}')\|_2\big)\mathbb E\big(\|\operatorname{vec}(\b x_{[h]} \b\varepsilon_{[h]}')\|_2\big).
\end{align*}
From Assumption \ref{var}, we have
\begin{equation}\label{eq:F}
    \begin{aligned}
    \mathbb E\big(\|\operatorname{vec}(\b x_{[g]} \b\varepsilon_{[g]}')\|_2\big)&\leq \sqrt{\mathbb E\big\{\!\operatorname{tr}(\b \varepsilon_{[g]}\b x_{[g]}'\b x_{[g]}\b \varepsilon_{[g]}')\big\}}\\
    &\lesssim \sqrt{\mathbb E (\|\b \varepsilon_{[g]}\|_2^2\|\b Z_{[g]}\b\pi\|_2^2)+\mathbb E (\|\b \varepsilon_{[g]}\|_2^2\|\b \eta_{[g]}\|_2^2)}\\
    &=O(1).
\end{aligned}
\end{equation}
\begin{equation}\label{eq:F_x}
    \begin{aligned}
    \mathbb E\big(\|\operatorname{vec}(\b x_{[g]} \b x_{[g]}')\|_2\big)&\leq \sqrt{\mathbb E\big\{\!\operatorname{tr}(\b x_{[g]}\b x_{[g]}'\b x_{[g]}\b x_{[g]}')\big\}}\\
    &\lesssim \sqrt{\mathbb E \|\b\eta_{[g]}\|_2^4+\|\b Z_{[g]}\b\pi\|_2^4}\\
    &=O(1).
\end{aligned}
\end{equation}
Then we have
$$\mathbb E\Big|\sum_{g=1}^G\sum_{h\ne g}^G
\boldsymbol{x}'_{[g]} \boldsymbol{P}_{[g,h]}
\boldsymbol{\varepsilon}_{[h]} \boldsymbol{\varepsilon}'_{[g]}
\boldsymbol{P}_{[g,h]} \boldsymbol{x}_{[h]}\Big|\leq\sum_{g=1}^G\sum_{h\neq g}^G\|\b P_{[h,g]}\|_F^2\leq\operatorname{tr}(\bm{P}^2).$$
By Markov's inequality, we have $K_1=O_{\mathbb P}\{\tr(\b P^2)+\|\b W\b Z\b\pi\|_2^2\}$.

For the first part of $K_2$, combined with Equation \eqref{eq:F}, we have
\begin{align*}
&\mathbb E\Big|\sum_{h=1}^G \sum_{g_1,g_2\ne h}^G
\boldsymbol{x}'_{[g_1]} \boldsymbol{P}_{[g_1,h]}
\boldsymbol{\varepsilon}_{[h]} \boldsymbol{x}'_{[h]}
\boldsymbol{P}_{[h,g_2]} \boldsymbol{x}_{[g_2]}\Big|\\
\leq&\mathbb E\Big\{\sum_{h=1}^G \Big|\Big(\sum_{g\ne h}^G\boldsymbol{x}'_{[g]} \boldsymbol{P}_{[g,h]}\Big)\b\varepsilon_{[h]}\b x\T_{[h]}\Big(\sum_{g\ne h}^G\boldsymbol{P}_{[h,g]} \boldsymbol{x}_{[g]}\Big)\Big|\Big\}\\
\leq&\mathbb E\Big(\sum_{h=1}^G \big\|\sum_{g=1}^G\boldsymbol{x}'_{[g]} \boldsymbol{W}_{[g,h]}\big\|_2^2\Big)\cdot\mathbb E\|\b\varepsilon_{[h]}\b x\T_{[h]}\|_F\\
\lesssim&\sum_{h=1}^G\Big(\sum_{g=1}^G\boldsymbol{\pi}'\b Z_{[g]}\T \boldsymbol{W}_{[g,h]}\Big)\Big(\sum_{g=1}^G\boldsymbol{W}_{[h,g]} \boldsymbol{Z}_{[g]}\b\pi\Big)+\sum_{h=1}^G\mathbb E\Big\{\Big(\sum_{g=1}^G\boldsymbol{\eta}_{[g]}\T \boldsymbol{W}_{[g,h]}\Big)\Big(\sum_{g=1}^G\boldsymbol{W}_{[h,g]} \boldsymbol{\eta}_{[g]}\Big)\Big\}\\
\lesssim&\|\b W\b Z\b\pi\|_2^2+\tr(\b P^2).
\end{align*}

For the second part of $K_2$, combined with Equations \eqref{eq:F} and \eqref{eq:F_x}, we have
\begin{align*}
   & \mathbb E\Big|\sum_{g=1}^G\sum_{h\ne g}^G
\boldsymbol{x}'_{[g]} \boldsymbol{P}_{[g,h]}
\boldsymbol{\varepsilon}_{[h]} \boldsymbol{x}'_{[g]}
\boldsymbol{P}_{[g,h]} \boldsymbol{x}_{[h]}\Big|\\
\le&\sum_{g=1}^G\sum_{h\ne g}^G\mathbb E\Big|\operatorname{vec}(\b\varepsilon_{[h]}\b x_{[h]}')'(\b P_{[h,g]}\otimes\b P_{[h,g]})\operatorname{vec}(\b x_{[g]}\b x_{[g]}')\Big|\\
\lesssim&\sum_{g=1}^G\sum_{h\ne g}^G\|\b P_{[h,g]}\|_F^2\mathbb E\big(\|\operatorname{vec}(\b x_{[g]} \b x_{[g]}')\|_2\big)\mathbb E\big(\|\operatorname{vec}(\b \varepsilon_{[h]} \b x_{[h]}')\|_2\big)\\
\lesssim&\sum_{g=1}^G\sum_{h\ne g}^G\|\b P_{[h,g]}\|_F^2\le\operatorname{tr}(\b P^2).
\end{align*}
By Markov's inequality, we have $K_2=O_{\mathbb P}\{\tr(\b P^2)+\|\b W\b Z\b\pi\|_2^2\}$.

For the first part of $K_3$, we have
\begin{align*}
&\sum_{h=1}^G \sum_{g_1,g_2\ne h}^G
\boldsymbol{x}'_{[g_1]} \boldsymbol{P}_{[g_1,h]}
\boldsymbol{x}_{[h]} \boldsymbol{x}'_{[h]}
\boldsymbol{P}_{[h,g_2]} \boldsymbol{x}_{[g_2]} \\
=&
\sum_{h=1}^G \Big\{
\sum_{g\ne h}^G
(\boldsymbol{Z}_{[g]}\b\pi+\boldsymbol{\eta}_{[g]})'
\boldsymbol{P}_{[g,h]}
(\boldsymbol{Z}_{[h]}\b\pi+\boldsymbol{\eta}_{[h]})
\Big\}^{2} \\
\lesssim&
\sum_{h=1}^G \Big(
\sum_{g\ne h}^G
\b\pi\T\boldsymbol{Z}'_{[g]}\boldsymbol{P}_{[g,h]}\boldsymbol{Z}_{[h]}\b\pi
\Big)^{2}
+
\sum_{h=1}^G \Big(
\sum_{g\ne h}^G
\boldsymbol{\eta}'_{[g]}\boldsymbol{P}_{[g,h]}\boldsymbol{Z}_{[h]}\b\pi
\Big)^{2} \\
&\quad
+
\sum_{h=1}^G \Big(
\sum_{g\ne h}^G
\b\pi\T\boldsymbol{Z}'_{[g]}\boldsymbol{P}_{[g,h]}\boldsymbol{\eta}_{[h]}
\Big)^{2}
+
\sum_{h=1}^G \Big(
\sum_{g\ne h}^G
\boldsymbol{\eta}'_{[g]}\boldsymbol{P}_{[g,h]}\boldsymbol{\eta}_{[h]}
\Big)^{2},
\end{align*}
where the last inequality holds because of $C_r$ inequality.

For the first term, by Assumption \ref{var}, we have
\[
    \sum_{h=1}^G \Big(
\sum_{g\ne h}^G
\b\pi\T\boldsymbol{Z}'_{[g]}\boldsymbol{P}_{[g,h]}\boldsymbol{Z}_{[h]}\b\pi
\Big)^{2}\lesssim\sum_{h=1}^G\Big\|
\sum_{g=1}^G
\b\pi\T\boldsymbol{Z}'_{[g]}\boldsymbol{W}_{[g,h]}
\Big\|_2^2\lesssim\|\b W\b Z\b\pi\|_2^2+\operatorname{tr}(\b P^2).
\]

For the second term, by Assumption \ref{var}, we have
\[
    \sum_{h=1}^G \mathbb E\Big(
\sum_{g\ne h}^G
\boldsymbol{\eta}'_{[g]}\boldsymbol{P}_{[g,h]}\boldsymbol{Z}_{[h]}\b\pi
\Big)^{2}\lesssim \sum_{h=1}^G \sum_{g\ne h}^G\operatorname{tr}(\b P_{[g,h]}\b P_{[h,g]}\b \Omega_g)\lesssim\sum_{h=1}^G \sum_{g\ne h}^G\b \|\b P_{[g,h]}\|_F^2\le\tr(\b P^2).
\]

For the third term, by Assumption \ref{var}, we have
\[
    \sum_{g=1}^G \mathbb E\Big(
\sum_{h\ne g}^G
\boldsymbol{\eta}'_{[g]}\boldsymbol{P}_{[g,h]}\boldsymbol{Z}_{[h]}\b\pi
\Big)^{2}\lesssim\sum_{h=1}^G\Big\|
\sum_{g=1}^G
\b\pi\T\boldsymbol{Z}'_{[g]}\boldsymbol{W}_{[g,h]}
\Big\|_2^2\lesssim\|\b W\b Z\b\pi\|_2^2+\operatorname{tr}(\b P^2).
\]

For the fourth term, by Assumption \ref{var}, we have
\[
    \sum_{h=1}^G \mathbb E\Big(
\sum_{g\ne h}^G
\boldsymbol{\eta}'_{[g]}\boldsymbol{P}_{[g,h]}\boldsymbol{\eta}_{[h]}
\Big)^{2}\lesssim\sum_{h=1}^G \sum_{g\ne h}^G\mathbb E\Big(
\boldsymbol{\eta}'_{[g]}\boldsymbol{P}_{[g,h]}\boldsymbol{P}_{[h,g]}\b\eta_{[g]}
\Big)\lesssim\sum_{h=1}^G \sum_{g\ne h}^G\b \|\b P_{[g,h]}\|_F^2\le\tr(\b P^2).
\]

For the second part of $K_3$, combined with Equation \eqref{eq:F_x}, we have
\begin{align*}
   & \mathbb E\Big|\sum_{g=1}^G\sum_{h\ne g}^G
\boldsymbol{x}'_{[g]} \boldsymbol{W}_{[g,h]}
\boldsymbol{x}_{[h]} \boldsymbol{x}'_{[g]}
\boldsymbol{W}_{[g,h]} \boldsymbol{x}_{[h]}\Big|\\
\le&\sum_{g=1}^G\sum_{h\ne g}^G\mathbb E\Big|\operatorname{vec}(\b x_{[h]}\b x_{[h]}')'(\b P_{[h,g]}\otimes\b P_{[h,g]})\operatorname{vec}(\b x_{[g]}\b x_{[g]}')\Big|\\
\lesssim&\sum_{g=1}^G\sum_{h\ne g}^G\|\b P_{[h,g]}\|_F^2\mathbb E\big(\|\operatorname{vec}(\b x_{[g]} \b x_{[g]}')\|_2\big)\mathbb E\big(\|\operatorname{vec}(\b x_{[h]} \b x_{[h]}')\|_2\big)\\
\lesssim&\sum_{g=1}^G\sum_{h\ne g}^G\|\b P_{[h,g]}\|_F^2\le\operatorname{tr}(\b P^2).
\end{align*}
By Markov's inequality, we have $K_3=O_{\mathbb P}\{\tr(\b P^2)+\|\b W\b Z\b\pi\|_2^2\}$.

As a result, we can conclude that
\begin{equation}\label{eq:hatV_s}
    n\widehat{V}_S=(1+|\Delta|+\Delta^2)O_{\mathbb P}\{\tr(\b P^2)+\|\b W\b Z\b\pi\|_2^2\}.
\end{equation}

Then combined with Equation \eqref{eq:hatV_s} and Lemma~\ref{lemma:1}, we have for a fixed $\Delta\neq 0$,
\begin{equation*}
\begin{aligned}
    &\mathbb P\Big(\frac{\big|\sum_{g=1}^G\sum_{h\ne g}^G\b x_{[g]}^\prime\b P_{[g,h]}\b e_{[h]}\big|}{\sqrt{n\widehat{V}_S}}<C\Big)\\
    =&\mathbb P\Big(\frac{\Delta^2\mathcal{C}^2\{1+o_{\mathbb P}(1)\}}{(1+|\Delta|+\Delta^2)O_{\mathbb P}\{\tr(\b P^2)+\|\b W\b Z\b\pi\|_2^2\}}<C^2\Big)\\
    =&\mathbb P\Big(\frac{\mathcal{C}^2}{\tr(\b P^2)+\|\b W\b Z\b\pi\|_2^2}<O_{\mathbb P}(1)\Big)\to0,
\end{aligned}
\end{equation*}
which is
equivalent to $\mathbb P\big(|\!T_{\operatorname{JS}}\!|>z_{\alpha/2}\big)\to1$.

For parts (ii) and (iii), let
\[
R_n=\sum_{g=1}^G\sum_{h\ne g}^G\b x_{[g]}'\b P_{[g,h]}\b\varepsilon_{[h]},
\qquad
S_n=\sum_{g=1}^G\sum_{h\ne g}^G\b x_{[g]}'\b P_{[g,h]}\b x_{[h]}.
\]
Since $\b x=\b Z\b\pi+\b\eta$, we have
\[
S_n-\mathcal C
=\sum_{g=1}^G\sum_{h\ne g}^G
\b\eta_{[g]}'\b P_{[g,h]}\b\eta_{[h]}
+2\sum_{g=1}^G\sum_{h\ne g}^G
\b\pi'\b Z_{[g]}'\b P_{[g,h]}\b\eta_{[h]}.
\]
By cluster independence and Assumption~\ref{var},
\begin{align*}
&\mathbb E\left(\sum_{g=1}^G\sum_{h\ne g}^G
\b\eta_{[g]}'\b P_{[g,h]}\b\eta_{[h]}\right)^2\\
={}&2\sum_{g=1}^G\sum_{h\ne g}^G
\operatorname{tr}(\b\Omega_g\b P_{[g,h]}\b\Omega_h\b P_{[h,g]})
\lesssim\operatorname{tr}(\b P^2),\\
&\mathbb E\left(\sum_{g=1}^G\sum_{h\ne g}^G
\b\pi'\b Z_{[g]}'\b P_{[g,h]}\b\eta_{[h]}\right)^2\\
={}&\sum_{h=1}^G\left(\sum_{g\ne h}\b\pi'\b Z_{[g]}'\b P_{[g,h]}\right)
\b\Omega_h
\left(\sum_{g\ne h}\b P_{[h,g]}\b Z_{[g]}\b\pi\right)
\lesssim\|\b W\b Z\b\pi\|_2^2.
\end{align*}
Consequently,
\[
\mathbb E(S_n-\mathcal C)^2
\lesssim\operatorname{tr}(\b P^2)+\|\b W\b Z\b\pi\|_2^2.
\]
Assumption~\ref{assump:poweranalysis1} and Lemma~\ref{lemma:1} imply
\[
\frac{\operatorname{tr}(\b P^2)+\|\b W\b Z\b\pi\|_2^2}{\mathcal C^2}\to0.
\]
Therefore, Chebyshev's inequality gives $S_n/\mathcal C\xrightarrow{\mathbb P}1$.
Moreover, Theorem~\ref{theorem1} gives
\[
\frac{R_n}{\sqrt{nV_S}}\xrightarrow{d} N(0,1),
\qquad
nV_S\asymp\operatorname{tr}(\b P^2)+\|\b W\b Z\b\pi\|_2^2.
\]

For a sequence $\Delta_n\to0$, the decomposition of $n\widehat V_S$ into
$K_1$, $K_2$, and $K_3$ gives
\begin{align*}
n\widehat V_S(\Delta_n)-n\widehat V_S(0)
=O_{\mathbb P}\Big[&\{\lvert\Delta_n\rvert+\Delta_n^2\}
\{\operatorname{tr}(\b P^2)+\|\b W\b Z\b\pi\|_2^2\}\Big].
\end{align*}
Consequently, Proposition~\ref{prop:thm1} and the preceding order for $nV_S$ yield
\begin{align*}
\frac{\widehat V_S(\Delta_n)}{V_S}
={}&\frac{\widehat V_S(0)}{V_S}
+O_{\mathbb P}\left[
\{\lvert\Delta_n\rvert+\Delta_n^2\}
\frac{\operatorname{tr}(\b P^2)+\|\b W\b Z\b\pi\|_2^2}{nV_S}
\right]
\xrightarrow{\mathbb P}1.
\end{align*}

$(\mathrm{ii})$ Suppose that
$\lvert\Delta_n\rvert/a_{\operatorname{JS},n}\to\infty$. Since
$a_{\operatorname{JS},n}=\sqrt{nV_S}/\mathcal C$, we have
\[
\frac{R_n}{\Delta_n\mathcal C}
=\frac{R_n}{\sqrt{nV_S}}\frac{a_{\operatorname{JS},n}}{\Delta_n}
=o_{\mathbb P}(1).
\]
It follows that
\begin{align*}
\frac{T_{\operatorname{JS}}}
{\Delta_n/a_{\operatorname{JS},n}}
={}&\left(\frac{R_n}{\Delta_n\mathcal C}
+\frac{S_n}{\mathcal C}\right)
\left\{\frac{V_S}{\widehat V_S(\Delta_n)}\right\}^{1/2}
\xrightarrow{\mathbb P}1.
\end{align*}
Thus $\lvert T_{\operatorname{JS}}\rvert\xrightarrow{\mathbb P}\infty$ and
$\mathbb P(\lvert T_{\operatorname{JS}}\rvert>z_{\alpha/2})\to1$.

$(\mathrm{iii})$ Assumption~\ref{assump:poweranalysis1} and Lemma~\ref{lemma:1}
also give
\[
a_{\operatorname{JS},n}^2
\asymp\frac{\operatorname{tr}(\b P^2)+\|\b W\b Z\b\pi\|_2^2}
{\mathcal C^2}\to0.
\]
Hence, if $\Delta_n=c\,a_{\operatorname{JS},n}$, then $\Delta_n\to0$ and
\begin{align*}
T_{\operatorname{JS}}
={}&\left\{\frac{V_S}{\widehat V_S(\Delta_n)}\right\}^{1/2}
\left(\frac{R_n}{\sqrt{nV_S}}+c\frac{S_n}{\mathcal C}\right)
\xrightarrow{d} N(c,1)
\end{align*}
by Slutsky's theorem. Therefore,
\[
\mathbb P(\lvert T_{\operatorname{JS}}\rvert>z_{\alpha/2})
\to1-\Phi(z_{\alpha/2}-c)+\Phi(-z_{\alpha/2}-c).
\]
This completes the proof.
\end{proof}

\subsection{The proof of Theorem~\ref{alter:AR}}
\begin{proof}
$(\mathrm{i})$
Note that $\b e=\b y-\beta_0\b x=\b y-\beta\b x+\Delta\b x=\b\varepsilon+\Delta\b x$, then
    \[
        \sum_{g=1}^G\sum_{h\neq g}^G\b e_{[g]}^\prime\b P_{[g,h]}\b e_{[h]}=\sum_{g=1}^G\sum_{h\neq g}^G\b\varepsilon_{[g]}\T\b P_{[g,h]}\b\varepsilon_{[h]}+2\Delta\sum_{g=1}^G\sum_{h\neq g}^G\b x_{[g]}^\prime\b P_{[g,h]}\b \varepsilon_{[h]}+\Delta^2\sum_{g=1}^G\sum_{h\neq g}^G\b x_{[g]}^\prime\b P_{[g,h]}\b x_{[h]}.
    \]
For the first part,
\begin{align*}
\mathbb E\Big\{\Big(\sum_{g=1}^G\sum_{h\neq g}^G\b \varepsilon_{[g]}^\prime\b P_{[g,h]}\b \varepsilon_{[h]}\Big)^2\Big\}&=2\sum_{g=1}^G\sum_{h\neq g}^G \mathbb E\Big(\b\varepsilon_{[g]}^\prime\b P_{[g,h]}\b \varepsilon_{[h]}\b \varepsilon_{[h]}\T\b P_{[h,g]}\b\varepsilon_{[g]}\Big)\\&\lesssim\sum_{g=1}^G\sum_{h\neq g}^G\|\b P_{[g,h]}\|_F^2\le\operatorname{tr}(\b P^2).
\end{align*}
Note that the second and third parts are same in the proof of Theorem~\ref{alter:S}. Then we conclude that $ \sum_{g=1}^G\sum_{h\neq g}^G\b e_{[g]}^\prime\b P_{[g,h]}\b e_{[h]}=\Delta^2\mathcal{C}\{1+o_{\mathbb P}(1)\}.$

On the other hand, we have
\begin{align*}
K\widehat{V}_{AR}
&= 2\sum_{g=1}^G\sum_{h \ne g}^G
\boldsymbol e'_{[g]} \boldsymbol{P}_{[g,h]}
\boldsymbol e_{[h]} \,
\boldsymbol e'_{[h]} \boldsymbol{P}_{[h,g]}
\boldsymbol e_{[g]} \\
&=
2\sum_{g=1}^G\sum_{h \ne g}^G
\Big[
\underbrace{
\big(\boldsymbol{\varepsilon}'_{[g]}\boldsymbol{P}_{[g,h]}\boldsymbol{\varepsilon}_{[h]}\big)
\big(\boldsymbol{\varepsilon}'_{[h]}\boldsymbol{P}_{[h,g]}\boldsymbol{\varepsilon}_{[g]}\big)
}_{J_1}
+ 4\Delta\,
\underbrace{
\big(\boldsymbol{x}'_{[g]}\boldsymbol{P}_{[g,h]}\boldsymbol{\varepsilon}_{[h]}\big)
\big(\boldsymbol{\varepsilon}'_{[h]}\boldsymbol{P}_{[h,g]}\boldsymbol{\varepsilon}_{[g]}\big)
}_{J_2}
\\
&\quad
+ 2\Delta^2\,
\underbrace{
\big(\boldsymbol{x}'_{[g]}\boldsymbol{P}_{[g,h]}\boldsymbol{x}_{[h]}\big)
\big(\boldsymbol{\varepsilon}'_{[h]}\boldsymbol{P}_{[h,g]}\boldsymbol{\varepsilon}_{[g]}\big)
}_{J_3}
+ 2\Delta^2\,
\underbrace{
\big(\boldsymbol{x}'_{[g]}\boldsymbol{P}_{[g,h]}\boldsymbol{\varepsilon}_{[h]}\big)
\big(\boldsymbol{x}'_{[h]}\boldsymbol{P}_{[h,g]}\boldsymbol{\varepsilon}_{[g]}\big)
}_{J_4}
\\
&\quad+ 2\Delta^2\,
\underbrace{
\big(\boldsymbol{x}'_{[g]}\boldsymbol{P}_{[g,h]}\boldsymbol{\varepsilon}_{[h]}\big)
\big(\boldsymbol{\varepsilon}'_{[h]}\boldsymbol{P}_{[h,g]}\boldsymbol{x}_{[g]}\big)
}_{J_5}
+ 4\Delta^3\,
\underbrace{
\big(\boldsymbol{x}'_{[g]}\boldsymbol{P}_{[g,h]}\boldsymbol{x}_{[h]}\big)
\big(\boldsymbol{x}'_{[h]}\boldsymbol{P}_{[h,g]}\boldsymbol{\varepsilon}_{[g]}\big)
}_{J_6}
\\
&\quad
+ \Delta^4\,
\underbrace{
\big(\boldsymbol{x}'_{[g]}\boldsymbol{P}_{[g,h]}\boldsymbol{x}_{[h]}\big)
\big(\boldsymbol{x}'_{[h]}\boldsymbol{P}_{[h,g]}\boldsymbol{x}_{[g]}\big)
}_{J_7}
\Big].
\end{align*}

For $J_1$, by Assumption \ref{var}, we have
\[
\mathbb E\Big|\sum_{g=1}^G\sum_{h\ne g}^G\big(\boldsymbol{\varepsilon}'_{[g]}\boldsymbol{P}_{[g,h]}\boldsymbol{\varepsilon}_{[h]}\big)
\big(\boldsymbol{\varepsilon}'_{[h]}\boldsymbol{P}_{[h,g]}\boldsymbol{\varepsilon}_{[g]}\big)\Big|\lesssim\sum_{g=1}^G\sum_{h\ne g}^G\|\b P_{[g,h]}\|_F^2\le\tr(\b P^2).
\]

For $J_2$, by Assumption \ref{var} and Equation \eqref{eq:F}, we have
\[
\mathbb E\Big|\sum_{g=1}^G\sum_{h\ne g}^G\big(\boldsymbol{x}'_{[g]}\boldsymbol{P}_{[g,h]}\boldsymbol{\varepsilon}_{[h]}\big)
\big(\boldsymbol{\varepsilon}'_{[h]}\boldsymbol{P}_{[h,g]}\boldsymbol{\varepsilon}_{[g]}\big)\Big|\lesssim\sum_{g=1}^G\sum_{h\ne g}^G\|\b P_{[g,h]}\|_F^2\le\tr(\b P^2).
\]

For $J_3$, by Assumption \ref{var} and Equation \eqref{eq:F}, we have
\[
\mathbb E\Big|\sum_{h\ne g}\big(\boldsymbol{x}'_{[g]}\boldsymbol{P}_{[g,h]}\boldsymbol{x}_{[h]}\big)
\big(\boldsymbol{\varepsilon}'_{[h]}\boldsymbol{P}_{[h,g]}\boldsymbol{\varepsilon}_{[g]}\big)\Big|\lesssim\sum_{g=1}^G\sum_{h\ne g}^G\|\b P_{[g,h]}\|_F^2\le\tr(\b P^2).
\]

For $J_5$, by Assumption \ref{var} and Equation \eqref{eq:F_x}, we have
\[
\mathbb E\Big|\sum_{h\ne g}\big(\boldsymbol{x}'_{[g]}\boldsymbol{P}_{[g,h]}\boldsymbol{\varepsilon}_{[h]}\big)
\big(\boldsymbol{\varepsilon}'_{[h]}\boldsymbol{P}_{[h,g]}\boldsymbol{x}_{[g]}\big)\Big|\lesssim\sum_{g=1}^G\sum_{h\ne g}^G\|\b P_{[g,h]}\|_F^2\le\tr(\b P^2).
\]

The bounds for $J_4$, $J_6$, and $J_7$ follow from the same arguments used in the proof of Theorem~\ref{alter:S}. Markov's inequality then gives
\begin{equation}\label{eq:hatV_A}
    K\widehat{V}_{AR}=O_{\mathbb{P}}\{(1+|\Delta|+\Delta^2+|\Delta|^3+\Delta^4)\tr(\b P^2)\}.
\end{equation}

Combined with Assumption \ref{assump:poweranalysis1} and Equation \eqref{eq:hatV_A}, we have for a fixed $\Delta\neq 0$,
\begin{equation*}
\begin{aligned}
    \mathbb P\Big(\frac{\sum_{g=1}^G\sum_{h\ne g}^G\b e_{[g]}^\prime\b P_{[g,h]}\b e_{[h]}}{\sqrt{K\widehat{V}_{AR}}}<C\Big)=&\mathbb P\Big(\frac{\Delta^4\mathcal{C}^2\{1+o_{\mathbb P}(1)\}}{(1+|\Delta|+\Delta^2+
    |\Delta|^3+\Delta^4)O_{\mathbb P}\{\tr(\b P^2)\}}<C^2\Big)\\
    =&\mathbb P\Big(\frac{\mathcal{C}^2}{\tr(\b P^2)}<O_{\mathbb P}(1)\Big)\to0,
\end{aligned}
\end{equation*}
which is equivalent to $\mathbb P\big(T_{\operatorname{JAR}}>z_{\alpha}\big)\to1$.

For parts (ii) and (iii), let
\[
Q_n=\sum_{g=1}^G\sum_{h\ne g}^G\b\varepsilon_{[g]}'\b P_{[g,h]}\b\varepsilon_{[h]},
\qquad
R_n=\sum_{g=1}^G\sum_{h\ne g}^G\b x_{[g]}'\b P_{[g,h]}\b\varepsilon_{[h]},
\qquad
S_n=\sum_{g=1}^G\sum_{h\ne g}^G\b x_{[g]}'\b P_{[g,h]}\b x_{[h]}.
\]
Theorem~\ref{theorem1} gives
\[
\frac{Q_n}{\sqrt{KV_{AR}}}\xrightarrow{d} N(0,1),\qquad
\frac{R_n}{\sqrt{nV_S}}\xrightarrow{d} N(0,1).
\]
Since $\b x=\b Z\b\pi+\b\eta$,
\[
S_n-\mathcal C
=\sum_{g=1}^G\sum_{h\ne g}^G
\b\eta_{[g]}'\b P_{[g,h]}\b\eta_{[h]}
+2\sum_{g=1}^G\sum_{h\ne g}^G
\b\pi'\b Z_{[g]}'\b P_{[g,h]}\b\eta_{[h]}.
\]
By cluster independence and Assumption~\ref{var},
\begin{align*}
&\mathbb E\left(\sum_{g=1}^G\sum_{h\ne g}^G
\b\eta_{[g]}'\b P_{[g,h]}\b\eta_{[h]}\right)^2
\lesssim\operatorname{tr}(\b P^2),\\
&\mathbb E\left(\sum_{g=1}^G\sum_{h\ne g}^G
\b\pi'\b Z_{[g]}'\b P_{[g,h]}\b\eta_{[h]}\right)^2
\lesssim\|\b W\b Z\b\pi\|_2^2.
\end{align*}
It follows from Assumption~\ref{assump:poweranalysis1} and Lemma~\ref{lemma:1} that
\[
\mathbb E(S_n-\mathcal C)^2
\lesssim\operatorname{tr}(\b P^2)+\|\b W\b Z\b\pi\|_2^2
=o(\mathcal C^2).
\]
Thus $S_n/\mathcal C\xrightarrow{\mathbb P}1$.

For a sequence $\Delta_n\to0$, the bounds for $J_1,\ldots,J_7$ give
\[
K\widehat V_{AR}(\Delta_n)
=K\widehat V_{AR}(0)
+O_{\mathbb P}\{(|\Delta_n|+\Delta_n^2+|\Delta_n|^3+\Delta_n^4)
\operatorname{tr}(\b P^2)\}.
\]
Since $KV_{AR}\asymp\operatorname{tr}(\b P^2)$, Proposition~\ref{prop:thm1}
implies
\begin{align*}
\frac{\widehat V_{AR}(\Delta_n)}{V_{AR}}
={}&\frac{\widehat V_{AR}(0)}{V_{AR}}
+O_{\mathbb P}\left[
(|\Delta_n|+\Delta_n^2+|\Delta_n|^3+\Delta_n^4)
\frac{\operatorname{tr}(\b P^2)}{KV_{AR}}
\right]
\xrightarrow{\mathbb P}1.
\end{align*}

The two detection rates satisfy
\[
\left(\frac{a_{\operatorname{JS},n}}{a_{\operatorname{JAR},n}}\right)^2
=\frac{nV_S}{\mathcal C\sqrt{KV_{AR}}}
\asymp\frac{\|\b P\|_F}{\mathcal C}
+\frac{\|\b W\b Z\b\pi\|_2^2}{\mathcal C\|\b P\|_F}\to0,
\]
where Assumption~\ref{assump:poweranalysis1} and Lemma~\ref{lemma:1} give the
last convergence.

$(\mathrm{ii})$ If $\Delta_n\to0$ and
$|\Delta_n|/a_{\operatorname{JAR},n}\to\infty$, then
\begin{align*}
\frac{Q_n}{\Delta_n^2\mathcal C}
={}&\frac{Q_n}{\sqrt{KV_{AR}}}
\left(\frac{a_{\operatorname{JAR},n}}{|\Delta_n|}\right)^2
=o_{\mathbb P}(1),\\
\frac{R_n}{|\Delta_n|\mathcal C}
={}&\frac{R_n}{\sqrt{nV_S}}
\frac{a_{\operatorname{JS},n}}{|\Delta_n|}
=o_{\mathbb P}(1).
\end{align*}
The second convergence uses
$a_{\operatorname{JS},n}/a_{\operatorname{JAR},n}\to0$ and
$a_{\operatorname{JAR},n}/|\Delta_n|\to0$.
Therefore,
\begin{align*}
\frac{T_{\operatorname{JAR}}}
{(\Delta_n/a_{\operatorname{JAR},n})^2}
={}&\left(\frac{Q_n}{\Delta_n^2\mathcal C}
+\frac{2R_n}{\Delta_n\mathcal C}
+\frac{S_n}{\mathcal C}\right)
\left\{\frac{V_{AR}}{\widehat V_{AR}(\Delta_n)}\right\}^{1/2}
\xrightarrow{\mathbb P}1.
\end{align*}
It follows that $T_{\operatorname{JAR}}\xrightarrow{\mathbb P}\infty$ and
$\mathbb P(T_{\operatorname{JAR}}>z_\alpha)\to1$.

$(\mathrm{iii})$ Assumption~\ref{assump:poweranalysis1} gives
\[
a_{\operatorname{JAR},n}^2
=\frac{\sqrt{KV_{AR}}}{\mathcal C}
\asymp\frac{\{\operatorname{tr}(\b P^2)\}^{1/2}}{\mathcal C}\to0.
\]
Hence, if $\Delta_n=c\,a_{\operatorname{JAR},n}$, then $\Delta_n\to0$ and
\begin{align*}
T_{\operatorname{JAR}}
={}&\left\{\frac{V_{AR}}{\widehat V_{AR}(\Delta_n)}\right\}^{1/2}
\left\{
\frac{Q_n}{\sqrt{KV_{AR}}}
+2c\frac{a_{\operatorname{JS},n}}{a_{\operatorname{JAR},n}}
\frac{R_n}{\sqrt{nV_S}}
+c^2\frac{S_n}{\mathcal C}
\right\}
\xrightarrow{d} N(c^2,1)
\end{align*}
by Slutsky's theorem. Therefore,
\[
\mathbb P(T_{\operatorname{JAR}}>z_\alpha)
\to1-\Phi(z_\alpha-c^2).
\]
This completes the proof.
\end{proof}
\subsection{The proof of Proposition~\ref{prop:thm1}}
\begin{proof}
First, we want to prove that $\b V^{-1/2}\bm{\widehat{V}}\b V^{-1/2}\xrightarrow{\mathbb P}\b I_2$. Denote
$$\b S=\operatorname{diag}\Big\{\dfrac{\tr(\b P^2)}{K},\dfrac{\operatorname{tr}(\b P^2)+\sum_{h=1}^G\|\sum_{g\ne h}^G\b\pi\T\b Z_{[g]}\T\b P_{[g,h]}\|_2^2}{n}\Big\},$$
and
$$a^2=\dfrac{K\cdot V_{AR}}{\tr(\b P^2)},~~~~b^2=\dfrac{n\cdot V_S}{\sum_{h=1}^G\|\sum_{g\ne h}^G\b\pi\T\b Z_{[g]}\T\b P_{[g,h]}\|_2^2+\tr(\b P^2)}.$$
Combined with Equations~\eqref{eq:V_AR} and \eqref{eq:V_S}, we can obtain that $a^2\gtrsim 1$ and $b^2\gtrsim 1$. Similar to the proofs of Equations~\eqref{eq:V_AR} and \eqref{eq:V_S}, we can obtain that
\begin{equation}\label{eq:VV}
    V_{AR}\lesssim\frac{\operatorname{tr}(\b P^2)}{K}~~~\text{and}~~~V_{S}\lesssim\frac{\operatorname{tr}(\b P^2)+\sum_{h=1}^G\|\sum_{g\ne h}^G\b\pi\T\b Z_{[g]}\T\b P_{[g,h]}\|_2^2}{n},
\end{equation}
indicating that $a^2\lesssim 1$ and $b^2\lesssim 1$. Then we have $\b S^{-\frac12}\b V\b S^{-\frac12}=\operatorname{diag}(|a|,|b|)\b C_{\rho_n}\operatorname{diag}(|a|,|b|)$. By $|\rho_n|\leq\bar\rho<1$, this matrix has eigenvalues uniformly bounded above and away from zero. Consequently, $\|\b V^{-1/2}\b S^{1/2}\|_2=O(1)$, and
\[
\b V^{-1/2}(\widehat{\b V}-\b V)\b V^{-1/2}
=\b V^{-1/2}\b S^{1/2}
\{\b S^{-1/2}(\widehat{\b V}-\b V)\b S^{-1/2}\}
\b S^{1/2}\b V^{-1/2}.
\]
It therefore suffices to prove $\b S^{-1/2}(\widehat{\b V}-\b V)\b S^{-1/2}\xrightarrow{\mathbb P}\b O$, which is equivalent to
\begin{equation}\label{eq:ARV}
    \frac{K\cdot(\widehat{V}_{AR}-V_{AR})}{\operatorname{tr}(\b P^2)}\xrightarrow{\mathbb P}0.
\end{equation}
\begin{equation}\label{eq:COV}
    \frac{\sqrt{nK}\cdot(\widehat{C}_{AS}-C_{AS})}{\sqrt{\operatorname{tr}(\b P^2)\big\{\operatorname{tr}(\b P^2)+\sum_{h=1}^G\|\sum_{g\ne h}^G\b\pi\T\b Z_{[g]}\T\b P_{[g,h]}\|_2^2\big\}}}\xrightarrow{\mathbb P}0.
\end{equation}
\begin{equation}\label{eq:SV}
    \frac{n\cdot(\widehat{V}_{S}-V_{S})}{\operatorname{tr}(\b P^2)+\sum_{h=1}^G\|\sum_{g\ne h}^G\b\pi\T\b Z_{[g]}\T\b P_{[g,h]}\|_2^2}\xrightarrow{\mathbb P}0.
\end{equation}

\textbff{First, we consider the proof of Equation~\eqref{eq:ARV}.} Let $\mathscr{D}(\boldsymbol A)$ denote the operator that retains only the diagonal blocks of $\boldsymbol A$, note that \begin{align*}
K\widehat{V}_{AR}= 2\operatorname{tr}\!\left\{\mathscr D({\boldsymbol{\varepsilon}\boldsymbol{\varepsilon}'})
\b W
\mathscr D({\boldsymbol{\varepsilon}\boldsymbol{\varepsilon}'})
\b W\right\}.
\end{align*}
Let $\boldsymbol{H} = \boldsymbol{\Sigma} - \mathscr D({\boldsymbol{\varepsilon}\boldsymbol{\varepsilon}'})$
and $\b{H}_g = \boldsymbol{\Sigma}_g - \boldsymbol{\varepsilon}_{[g]}\boldsymbol{\varepsilon}'_{[g]}$, note that $\mathbb E \b H=\b 0$, then
\begin{align*}
K\cdot (V_{AR} - \widehat{V}_{AR})
&= 2\operatorname{tr}\!\left(
-\boldsymbol{H}\b W\boldsymbol{H}\b W
+ \boldsymbol{H}\b W\boldsymbol{\Sigma}\b W
+ \boldsymbol{\Sigma}\b W\boldsymbol{H}\b W
\right).
\end{align*}
For the first term, by Assumption \ref{var}, we have
 \allowdisplaybreaks
\begin{align*}
\mathbb E \Big\{\big[\!\operatorname{tr}(\boldsymbol{H}\b W\boldsymbol{H}\b W)\big]^2\Big\}&=\mathbb{E}\Big\{
\Bigl[\sum_{g=1}^G\sum_{h\ne g}^G
\operatorname{tr}\!\left(
\boldsymbol{H}_g\boldsymbol{P}_{[g,h]}\boldsymbol{H}_h\boldsymbol{P}_{[h,g]}
\right)\Bigr]^2\Big\}\\
&=2\mathbb{E}\Big\{
\sum_{g=1}^G\sum_{h\ne g}^G
\operatorname{tr}(\boldsymbol{H}_g\boldsymbol{P}_{[g,h]}\boldsymbol{H}_{h}\boldsymbol{P}_{[h,g]})
\operatorname{tr}(\boldsymbol{H}_g\boldsymbol{P}_{[g,h]}\boldsymbol{H}_{h}\boldsymbol{P}_{[h,g]})\Big\}\\
&\lesssim\mathbb{E}\Big\{
\sum_{g=1}^G\sum_{h\ne g}^G
\operatorname{tr}(\boldsymbol{H}_g\boldsymbol{P}_{[g,h]}\boldsymbol{P}_{[h,g]}\boldsymbol{H}_{g})
\operatorname{tr}(\boldsymbol{H}_h\boldsymbol{P}_{[h,g]}\boldsymbol{P}_{[g,h]}\boldsymbol{H}_{h})\Big\}
\\[3pt]
&\lesssim
\sum_{g=1}^G\sum_{h\ne g}^G\operatorname{tr}^2(
\boldsymbol{P}_{[h,g]}\boldsymbol{P}_{[g,h]}
)\leq\sum_{g=1}^G\sum_{h\ne g}^G\|\b P_{[g,h]}\|_F^4\lesssim\operatorname{tr}(\b P^4),
\end{align*}
 where the first inequality holds because of Cauchy's inequality and the second inequality holds because by Assumption~\ref{var},
 \begin{equation}\label{DgDg}
 \begin{aligned}
     \lambda_{\max}[\mathbb E(\b H_g\b H_g)]&\lesssim\lambda_{\max}[\mathbb E(\b \Sigma_g\b\Sigma_g)]+\lambda_{\max}[\mathbb E(\b \Sigma_g\b\varepsilon_{[g]}\b\varepsilon_{[g]}^\prime)]+\lambda_{\max}[\mathbb E(\b\varepsilon_{[g]}\b\varepsilon_{[g]}^\prime\b\varepsilon_{[g]}\b\varepsilon_{[g]}^\prime)]\\
     &\lesssim\mathbb E[\lambda_{\max}(\b \Sigma_g\b\Sigma_g)]+\lambda_{\max}\{\mathbb E[\operatorname{tr}(\b\varepsilon_{[g]}\b\varepsilon_{[g]}^\prime\b\varepsilon_{[g]}\b\varepsilon_{[g]}^\prime)]\}\\
     &=O(1).
 \end{aligned}
 \end{equation}

Now we just prove the second term, the third term is symmetric. Combined with Assumption \ref{var} and Equation \eqref{DgDg}, we have
\begin{align*}
\mathbb E \Big\{\big[\!\operatorname{tr}(\boldsymbol{H}\b W\boldsymbol{\Sigma}\b W)\big]^2\Big\}&=\mathbb{E}\Big\{
\Bigl[\sum_{g=1}^G\sum_{h\ne g}^G
\operatorname{tr}\!\left(
\boldsymbol{H}_g\boldsymbol{P}_{[g,h]}\boldsymbol{\Sigma}_h\boldsymbol{P}_{[h,g]}
\right)\Bigr]^2\Big\}\\
&=\mathbb E\Big\{\sum_{g=1}^G\sum_{h_1\neq g}^G\sum_{h_2\neq g}^G\operatorname{tr}\!\left(
\boldsymbol{H}_g\boldsymbol{P}_{[g,h_1]}\boldsymbol{\Sigma}_{h_1}\boldsymbol{P}_{[h_1,g]}
\right)\operatorname{tr}\!\left(
\boldsymbol{H}_g\boldsymbol{P}_{[g,h_2]}\boldsymbol{\Sigma}_{h_2}\boldsymbol{P}_{[h_2,g]}
\right)\Big\}\\
&\lesssim\mathbb E\Big\{\sum_{g=1}^G\big\|\sum_{h\neq g}^G\b P_{[g,h]}\b\Sigma_h\b P_{[h,g]}\big\|_F^2\|\b H_g\|_F^2\Big\}
\\[3pt]
&\lesssim\sum_{g=1}^G\big\|\sum_{h=1}^G\b P_{[g,h]}\b P_{[h,g]}\big\|_F^2\lesssim
\sum_{g=1}^G\|(\b P^2)_{[g,g]}\|_F^2\lesssim\operatorname{tr}(\b P^4).
\end{align*}

As a result, combined with Markov's inequality and Assumption \ref{trP}, we can conclude that Equation \eqref{eq:ARV} holds true.

 \textbff{Next, we consider the proof of Equation~\eqref{eq:COV}}. Note that
 \begin{align*}
     \sqrt{nK}\cdot C_{AS}&=2\sum_{g=1}^G\sum_{h\ne g}^G\mathbb E\{\operatorname{tr}(\b P_{[g,h]}\b \varepsilon_{[h]}\b \varepsilon_{[h]}^\prime\b P_{[h,g]}\b \varepsilon_{[g]}\b\eta_{[g]}^\prime)\}=2\sum_{g=1}^G\sum_{h\ne g}^G\operatorname{tr}(\b P_{[g,h]}\b\Sigma_h\b P_{[h,g]}\b\Xi_g^\prime)\\
     \sqrt{nK}\cdot \widehat{C}_{AS}&=2\sum_{g=1}^G\sum_{h\ne g}^G\operatorname{tr}(\b P_{[g,h]}\b\varepsilon_{[h]}\b\varepsilon_{[h]}^\prime\b P_{[h,g]}\b\varepsilon_{[g]}\b\eta_{[g]}^\prime)+2\sum_{g=1}^G\sum_{h\ne g}^G\operatorname{tr}(\b P_{[g,h]}\b\varepsilon_{[h]}\b\varepsilon_{[h]}^\prime\b P_{[h,g]}\b\varepsilon_{[g]}\b\pi^\prime\b Z_{[g]}^\prime),
 \end{align*}
For $\sqrt{nK}\,C_{AS}$ and the first term of $\sqrt{nK}\,\widehat C_{AS}$, the required bounds follow from those for $K V_{AR}$ and $K\widehat V_{AR}$ after replacing $\b\Xi$ and $\b\eta$ with $\b\Sigma$ and $\b\varepsilon$, respectively.

For the second term of $\sqrt{nK}\cdot \widehat{C}_{AS}$, write $\b s_g=\b Z_{[g]}\b\pi$ and $\b F_h=\b\varepsilon_{[h]}\b\varepsilon_{[h]}'-\b\Sigma_h$. Then
\begin{align*}
U&=\sum_{g=1}^G\sum_{h\ne g}^G
\b s_g'\b P_{[g,h]}\b\varepsilon_{[h]}\b\varepsilon_{[h]}'\b P_{[h,g]}\b\varepsilon_{[g]}
=U_0+U_1,\\
U_0&=\sum_{g=1}^G\b s_g'(\b W\b\Sigma\b W)_{[g,g]}\b\varepsilon_{[g]},
\qquad
U_1=\sum_{g=1}^G\sum_{h\ne g}^G f_{gh},
\end{align*}
where $f_{gh}=\b s_g'\b P_{[g,h]}\b F_h\b P_{[h,g]}\b\varepsilon_{[g]}$.
By cluster independence and Assumption~\ref{var},
\[
\mathbb E(U_0^2)\lesssim
\sum_{g=1}^G\|(\b W\b\Sigma\b W)_{[g,g]}\|_F^2
\leq\|\b W\b\Sigma\b W\|_F^2
\lesssim\operatorname{tr}(\b P^4).
\]
Here $\|\b W\b\Sigma\b W\|_F\leq\|\b\Sigma\|_2\|\b W\|_{S_4}^2$ and $\|\b W\|_{S_4}\leq2\|\b P\|_{S_4}$, since retaining the diagonal blocks is an average of orthogonal sign conjugations and hence contracts the Schatten-4 norm.
Moreover, $f_{gh}$ has conditional mean zero given either cluster $g$ or cluster $h$. Thus only identical or reversed cluster pairs contribute to $\mathbb E(U_1^2)$. Equation~\eqref{eq:ee-Sigma}, cluster independence, and Assumption~\ref{var} give $\mathbb E(f_{gh}^2)\lesssim\|\b P_{[g,h]}\|_F^4$. Consequently,
\[
\mathbb E(U_1^2)
\leq2\sum_{g=1}^G\sum_{h\ne g}^G\mathbb E(f_{gh}^2)
\lesssim\sum_{g=1}^G\sum_{h\ne g}^G\|\b P_{[g,h]}\|_F^4
\lesssim\operatorname{tr}(\b P^4).
\]
It follows that $\mathbb E(U^2)\leq2\mathbb E(U_0^2)+2\mathbb E(U_1^2)\lesssim\operatorname{tr}(\b P^4)$.

As a result, combined with Markov's inequality and Assumption \ref{trP}, we can conclude that Equation \eqref{eq:COV} holds true.

\textbff{Finally, we consider the proof of Equation~\eqref{eq:SV}.} Note that
\begin{align*}
n\cdot\widehat{V}_{S} =&\sum_{g=1}^G\sum_{h\neq g}^G \Big(\boldsymbol{\eta}_{[g]}^{\prime}\boldsymbol{P}_{[g,h]}\boldsymbol{\varepsilon}_{[h]}\boldsymbol{\varepsilon}_{[g]}^{\prime}\boldsymbol{P}_{[g,h]}\boldsymbol{\eta}_{[h]} +\boldsymbol{\pi}^{\prime}\boldsymbol{Z}_{[g]}^{\prime}\boldsymbol{P}_{[g,h]}\boldsymbol{\varepsilon}_{[h]}\boldsymbol{\varepsilon}_{[h]}^{\prime}\boldsymbol{P}_{[h,g]}\boldsymbol{\eta}_{[g]}\\ & + \boldsymbol{\pi}^{\prime}\boldsymbol{Z}_{[g]}^{\prime}\boldsymbol{P}_{[g,h]}\boldsymbol{\varepsilon}_{[h]}\boldsymbol{\varepsilon}_{[g]}^{\prime}\boldsymbol{P}_{[g,h]}\boldsymbol{Z}_{[h]}\boldsymbol{\pi} +\boldsymbol{\eta}_{[g]}^{\prime}\boldsymbol{P}_{[g,h]}\boldsymbol{\varepsilon}_{[h]}\boldsymbol{\varepsilon}_{[h]}^{\prime}\boldsymbol{P}_{[h,g]}\boldsymbol{Z}_{[g]}\boldsymbol{\pi}\\ & +\boldsymbol{\eta}_{[g]}^{\prime}\boldsymbol{P}_{[g,h]}\boldsymbol{\varepsilon}_{[h]}\boldsymbol{\varepsilon}_{[g]}^{\prime}\boldsymbol{P}_{[g,h]}\boldsymbol{Z}_{[h]}\boldsymbol{\pi} +\boldsymbol{\pi}^{\prime}\boldsymbol{Z}_{[g]}^{\prime}\boldsymbol{P}_{[g,h]}\boldsymbol{\varepsilon}_{[h]}\boldsymbol{\varepsilon}_{[g]}^{\prime}\boldsymbol{P}_{[g,h]}\boldsymbol{\eta}_{[h]} \Big)\\
&+\sum_{h=1}^{G}\sum_{g_1\ne h}^G\sum_{g_2\ne h}^G
\Big(
\boldsymbol{\pi}^{\prime}\boldsymbol{Z}_{[g_1]}^{\prime}\boldsymbol{P}_{[g_1,h]}\boldsymbol{\varepsilon}_{[h]}\boldsymbol{\varepsilon}_{[h]}^{\prime}\boldsymbol{P}_{[h,g_2]}\boldsymbol{Z}_{[g_2]}\boldsymbol{\pi}
+\boldsymbol{\eta}_{[g_1]}^{\prime}\boldsymbol{P}_{[g_1,h]}\boldsymbol{\varepsilon}_{[h]}\boldsymbol{\varepsilon}_{[h]}^{\prime}\boldsymbol{P}_{[h,g_2]}\boldsymbol{\eta}_{[g_2]}\Bigr)\\
&+\sum_{h=1}^G\sum_{g_1\ne g_2\ne h}^G\Big(\boldsymbol{\pi}^{\prime}\boldsymbol{Z}_{[g_1]}^{\prime}\boldsymbol{P}_{[g_1,h]}\boldsymbol{\varepsilon}_{[h]}\boldsymbol{\varepsilon}_{[h]}^{\prime}\boldsymbol{P}_{[h,g_2]}\boldsymbol{\eta}_{[g_2]}+\boldsymbol{\eta}_{[g_1]}^{\prime}\boldsymbol{P}_{[g_1,h]}\boldsymbol{\varepsilon}_{[h]}\boldsymbol{\varepsilon}_{[h]}^{\prime}\boldsymbol{P}_{[h,g_2]}\boldsymbol{Z}_{[g_2]}\boldsymbol{\pi}
\Big).
\end{align*}
Meanwhile, we have
\begin{align*}
n\cdot V_S=&
\sum_{h=1}^{G}\sum_{g_1\ne h}^G\sum_{g_2\ne h}^G
\boldsymbol{\pi}^{\prime}\boldsymbol{Z}_{[g_1]}^{\prime}\boldsymbol{P}_{[g_1,h]}\b\Sigma_h\boldsymbol{P}_{[h,g_2]}\boldsymbol{Z}_{[g_2]}\boldsymbol{\pi}\\
&+\sum_{g=1}^G\sum_{h\neq g}^G\operatorname{tr}\!\left(\boldsymbol{\Xi}_{g}\boldsymbol{P}_{[g,h]}\boldsymbol{\Xi}_{h}\boldsymbol{P}_{[h,g]}\right)
+\sum_{g=1}^G\sum_{h\neq g}^G\operatorname{tr}\!\left(\boldsymbol{\Omega}_{g}\boldsymbol{P}_{[g,h]}\boldsymbol{\Sigma}_{h}\boldsymbol{P}_{[h,g]}\right).
\end{align*}
Then we can obtain that
{
\allowdisplaybreaks
\begin{align*}
n\cdot(\widehat{V}_S - V_S)=&
\underbrace{
\sum_{g=1}^G\sum_{h\neq g}^G
\boldsymbol{\eta}_{[g]}^{\prime}\boldsymbol{P}_{[g,h]}\boldsymbol{\varepsilon}_{[h]}\boldsymbol{\varepsilon}_{[g]}^{\prime}\boldsymbol{P}_{[g,h]}\boldsymbol{\eta}_{[h]}-\sum_{g=1}^G\sum_{h\neq g}^G\operatorname{tr}(
\boldsymbol{\Xi}_{g}\boldsymbol{P}_{[g,h]}\boldsymbol{\Xi}_{h}\boldsymbol{P}_{[h,g]})}_{D_1}
\\[4pt]
&+
\underbrace{
\sum_{h=1}^{G}\sum_{g_1\ne h}^G\sum_{g_2\ne h}^G
\boldsymbol{\pi}^{\prime}\boldsymbol{Z}_{[g_1]}^{\prime}\boldsymbol{P}_{[g_1,h]}(\boldsymbol{\varepsilon}_{[h]}
\boldsymbol{\varepsilon}_{[h]}^{\prime}-\b\Sigma_h)\boldsymbol{P}_{[h,g_2]}\boldsymbol{Z}_{[g_2]}\boldsymbol{\pi}}_{D_2}
\\[4pt]
&+
\underbrace{
\sum_{h=1}^{G}\sum_{g_1\ne h}^G\sum_{g_2\ne h}^G
\boldsymbol{\eta}_{[g_1]}^{\prime}\boldsymbol{P}_{[g_1,h]}\boldsymbol{\varepsilon}_{[h]}
\boldsymbol{\varepsilon}_{[h]}^{\prime}\boldsymbol{P}_{[h,g_2]}\boldsymbol{\eta}_{[g_2]}
-
\sum_{g=1}^G\sum_{h\neq g}^G\operatorname{tr}(
\boldsymbol{\Omega}_{g}\boldsymbol{P}_{[g,h]}\boldsymbol{\Sigma}_{h}\boldsymbol{P}_{[h,g]})}_{D_3}
\\[4pt]
&+
\underbrace{\sum_{g=1}^G\sum_{h\neq g}^G
\boldsymbol{\pi}^{\prime}\boldsymbol{Z}_{[g]}^{\prime}\boldsymbol{P}_{[g,h]}\boldsymbol{\varepsilon}_{[h]}
\boldsymbol{\varepsilon}_{[g]}^{\prime}\boldsymbol{P}_{[g,h]}\boldsymbol{Z}_{[h]}\boldsymbol{\pi}}_{D_4}+2
\underbrace{\sum_{g=1}^G\sum_{h\neq g}^G
\boldsymbol{\eta}_{[g]}^{\prime}\boldsymbol{P}_{[g,h]}\boldsymbol{\varepsilon}_{[h]}
\boldsymbol{\varepsilon}_{[g]}^{\prime}\boldsymbol{P}_{[g,h]}\boldsymbol{Z}_{[h]}\boldsymbol{\pi}}_{D_5}
\\[4pt]
&+2
\underbrace{\sum_{h=1}^G\sum_{g_1\ne h}^G\sum_{g_2\ne h}^G
\boldsymbol{\pi}^{\prime}\boldsymbol{Z}_{[g_1]}^{\prime}\boldsymbol{P}_{[g_1,h]}\boldsymbol{\varepsilon}_{[h]}
\boldsymbol{\varepsilon}_{[h]}^{\prime}\boldsymbol{P}_{[h,g_2]}\boldsymbol{\eta}_{[g_2]}}_{D_6}.
\end{align*}
}

\textbff{For $D_1$}, similar to the proof of Equation~\eqref{eq:ARV}, we can obtain that $\mathbb E(D_1^2)\lesssim\operatorname{tr}(\b P^4)$. Then by Assumption \ref{trP}, we have $\mathbb E(D_1^2)=o\{\operatorname{tr}^2(\b P^2)\}$.

\textbff{For $D_2$}, combined with Equation \eqref{ah}, we have
\begin{align*}
    \mathbb E(D_2^2)=&\mathbb E\Big\{\Big(\sum_{h=1}^{G}\sum_{g_1\ne h}^G\sum_{g_2\ne h}^G\boldsymbol{\pi}^{\prime}\boldsymbol{Z}_{[g_1]}^{\prime}\boldsymbol{P}_{[g_1,h]}(\boldsymbol{\varepsilon}_{[h]}\boldsymbol{\varepsilon}_{[h]}^{\prime}-\b\Sigma_h)\boldsymbol{P}_{[h,g_2]}\boldsymbol{Z}_{[g_2]}\boldsymbol{\pi}\Big)^2\Big\}\\
    =&\mathbb E\Big\{\sum_{h=1}^G\b a_h^\prime(\b\varepsilon_{[h]}\b\varepsilon_{[h]}^\prime-\b\Sigma_h)\b a_h\b a_h^\prime(\b\varepsilon_{[h]}\b\varepsilon_{[h]}^\prime-\b\Sigma_h)\b a_h\Big\}\\
    \leq&\mathbb E\Big\{\sum_{h=1}^G\|\b a_h\|^4_2\|\b\varepsilon_{[h]}\b\varepsilon_{[h]}^\prime-\b\Sigma_h\|_F^2\Big\}\\
    \lesssim&\max_h\|\sum_{g\ne h}^G\b\pi\T\b Z_{[g]}\T\b P_{[g,h]}\|_2^2\Big(\sum_{h=1}^G\|\sum_{g\ne h}^G\b\pi\T\b Z_{[g]}\T\b P_{[g,h]}\|_2^2\Big),
\end{align*}
where the first inequality follows from Assumption~\ref{var}, since
\begin{equation}\label{eq:ee-Sigma}
    \mathbb E(\|\b\varepsilon_{[h]}\b\varepsilon_{[h]}^\prime-\b\Sigma_h\|_F^2)\lesssim \mathbb E(\|\b\varepsilon_{[h]}\|_2^4)+\|\b\Sigma_h\|_F^2=O(1).
\end{equation}
Furthermore, by Assumption \ref{zex}, we have $\mathbb E(D_2^2)=o\big\{(\sum_{h=1}^G\|\sum_{g\ne h}^G\b\pi\T\b Z_{[g]}\T\b P_{[g,h]}\|_2^2)^2\big\}$.

\textbff{For $D_3$}, note that
\begin{align*}
    &\sum_{h=1}^G\sum_{g_1\ne h}^G\sum_{g_2\ne h}^G\boldsymbol{\eta}_{[g_1]}^{\prime}\boldsymbol{P}_{[g_1,h]}\boldsymbol{\varepsilon}_{[h]}\boldsymbol{\varepsilon}_{[h]}^{\prime}\boldsymbol{P}_{[h,g_2]}\boldsymbol{\eta}_{[g_2]}-\sum_{g=1}^G\sum_{h\neq g}^G\operatorname{tr}(\boldsymbol{\Omega}_{g}\boldsymbol{P}_{[g,h]}\boldsymbol{\Sigma}_{h}\boldsymbol{P}_{[h,g]})\\
    =&\sum_{h=1}^G\sum_{g_1,g_2\ne h}^G\Big\{\boldsymbol{\eta}_{[g_1]}^{\prime}\boldsymbol{P}_{[g_1,h]}(\boldsymbol{\varepsilon}_{[h]}\boldsymbol{\varepsilon}_{[h]}^{\prime}-\b\Sigma_h)\b P_{[h,g_2]}\b\eta_{[g_2]}\Big\}\\
    &+\sum_{h=1}^G\sum_{g_1,g_2\ne h}^G\Big\{\boldsymbol{\eta}_{[g_1]}^{\prime}\boldsymbol{P}_{[g_1,h]}\b\Sigma_h\boldsymbol{P}_{[h,g_2]}\boldsymbol{\eta}_{[g_2]}-\mathbb E(\b\eta_{[g_1]}^\prime\boldsymbol{P}_{[g_1,h]}\boldsymbol{\Sigma}_{h}\boldsymbol{P}_{[h,g_2]}\b\eta_{[g_2]})\Big\},
\end{align*}
For the first part, let $\b b_h=\sum_{g\ne h}^G\b P_{[h,g]}\b\eta_{[g]}$, we have
$$\sum_{h=1}^G\sum_{g_1,g_2\ne h}^G\Big\{\boldsymbol{\eta}_{[g_1]}^{\prime}\boldsymbol{P}_{[g_1,h]}(\boldsymbol{\varepsilon}_{[h]}\boldsymbol{\varepsilon}_{[h]}^{\prime}-\b\Sigma_h)\b P_{[h,g_2]}\b\eta_{[g_2]}\Big\}=\sum_{h=1}^G\b b_h'(\boldsymbol{\varepsilon}_{[h]}\boldsymbol{\varepsilon}_{[h]}^{\prime}-\b\Sigma_h)\b b_h.$$
Let $q_h=\b b_h'\b F_h\b b_h$, with $\b F_h$ as defined above. Since $\b b_h$ is independent of cluster $h$, Equation~\eqref{eq:ee-Sigma} gives
\[
\sum_{h=1}^G\mathbb E(q_h^2)
\lesssim\sum_{h=1}^G\mathbb E(\|\b b_h\|_2^4)\,
\mathbb E(\|\b F_h\|_F^2)
\lesssim\sum_{h=1}^G\mathbb E(\|\b b_h\|_2^4)
\lesssim\operatorname{tr}(\b P^4),
\]
where the last inequality holds because by Assumption \ref{var},
\begin{align*}
    \sum_{h=1}^G\mathbb E(\|\b b_h\|^4_2)\lesssim&\sum_{g=1}^G\sum_{h\ne g}^G\mathbb E\Big(\b\eta_{[g]}\T\b P_{[g,h]}\b P_{[h,g]}\b\eta_{[g]}\b\eta_{[g]}\T\b P_{[g,h]}\b P_{[h,g]}\b\eta_{[g]}\Big)\\
    &\quad+\sum_{h=1}^G\sum_{g_1\ne g_2\ne h}^G\mathbb E\Big(\b\eta_{[g_1]}\T\b P_{[g_1,h]}\b P_{[h,g_1]}\b\eta_{[g_1]}\b\eta_{[g_2]}\T\b P_{[g_2,h]}\b P_{[h,g_2]}\b\eta_{[g_2]}\Big)\\
    &\quad+\sum_{h=1}^G\sum_{g_1\ne g_2\ne h}^G\mathbb E\Big(\b\eta_{[g_1]}\T\b P_{[g_1,h]}\b P_{[h,g_2]}\b\eta_{[g_2]}\b\eta_{[g_2]}\T\b P_{[g_2,h]}\b P_{[h,g_1]}\b\eta_{[g_1]}\Big)\\
    \lesssim&\sum_{g=1}^G\sum_{h\ne g}^G\|\b P_{[g,h]}\|_F^4+\sum_{h=1}^G\sum_{g_1\ne g_2\ne h}^G\|\b P_{[h,g_1]}\|_F^2\|\b P_{[h,g_2]}\|_F^2\\
    \lesssim&\sum_{h=1}^G\Big(\sum_{g\ne h}^G\|\b P_{[h,g]}\|_F^2\Big)^2\lesssim\tr(\b P^4).
\end{align*}
For $h\ne\ell$, set $\b A=\b P_{[h,\ell]}$ and write $\b b_h=\b A\b\eta_{[\ell]}+\b c_h$ and $\b b_\ell=\b A'\b\eta_{[h]}+\b c_\ell$, where $\b c_h$ and $\b c_\ell$ contain only clusters outside $\{h,\ell\}$. Expanding the product and using cluster independence and zero means yields
\begin{align*}
\mathbb E(q_hq_\ell)
={}&\mathbb E\{(\b\eta_{[\ell]}'\b A'\b F_h\b A\b\eta_{[\ell]})
(\b\eta_{[h]}'\b A\b F_\ell\b A'\b\eta_{[h]})\}\\
&+4\mathbb E\{(\b c_h'\b F_h\b A\b\eta_{[\ell]})
(\b c_\ell'\b F_\ell\b A'\b\eta_{[h]})\}.
\end{align*}
By Assumption~\ref{var}, $\mathbb E(\|\b F_h\|_F\|\b\eta_{[h]}\|_2^2)\lesssim1$ and $\mathbb E(\|\b F_h\|_F\|\b\eta_{[h]}\|_2)\lesssim1$. The first expectation is therefore bounded in absolute value by $C\|\b A\|_F^4$. In the second, independence separates the two within-cluster mixed moments from $\mathbb E(\b c_h\b c_\ell')=(\b W\b\Omega\b W)_{[h,\ell]}$. Since cluster sizes are bounded, it follows that
\[
|\mathbb E(q_hq_\ell)|
\lesssim\|\b P_{[h,\ell]}\|_F^4
+\|\b P_{[h,\ell]}\|_F^2\|(\b W\b\Omega\b W)_{[h,\ell]}\|_F.
\]
Using Cauchy--Schwarz and $\|\b W\b\Omega\b W\|_F\lesssim\|\b W\|_{S_4}^2\lesssim\{\operatorname{tr}(\b P^4)\}^{1/2}$, we obtain
\[
\sum_{h\ne\ell}|\mathbb E(q_hq_\ell)|
\lesssim\sum_{h\ne\ell}\|\b P_{[h,\ell]}\|_F^4
+\Big\{\sum_{h\ne\ell}\|\b P_{[h,\ell]}\|_F^4\Big\}^{1/2}
\|\b W\b\Omega\b W\|_F
\lesssim\operatorname{tr}(\b P^4).
\]
Together with the diagonal bound, this proves $\mathbb E\{(\sum_hq_h)^2\}\lesssim\operatorname{tr}(\b P^4)$.
For the second part, we have
\begin{align*}
    &\mathbb E\Big\{\sum_{h=1}^G\sum_{g_1,g_2\ne h}^G\Big[\boldsymbol{\eta}_{[g_1]}^{\prime}\boldsymbol{P}_{[g_1,h]}\b\Sigma_h\boldsymbol{P}_{[h,g_2]}\boldsymbol{\eta}_{[g_2]}-\mathbb E(\b\eta_{[g_1]}^\prime\boldsymbol{P}_{[g_1,h]}\boldsymbol{\Sigma}_{h}\boldsymbol{P}_{[h,g_2]}\b\eta_{[g_2]})\Big]\Big\}^2\\
    =&\sum_{h=1}^G\sum_{l=1}^G\sum_{g_1,g_2\ne h,l}^G\mathbb E\Big\{\operatorname{tr}[(\b\eta_{[g_1]}\b\eta_{[g_2]}^\prime-\mathbb E\b\eta_{[g_1]}\b\eta_{[g_2]}^\prime)\boldsymbol{P}_{[g_1,h]}\b\Sigma_h\boldsymbol{P}_{[h,g_2]}]\\
    &\quad \operatorname{tr}[(\b\eta_{[g_1]}\b\eta_{[g_2]}^\prime-\mathbb E\b\eta_{[g_1]}\b\eta_{[g_2]}^\prime)\boldsymbol{P}_{[g_1,l]}\b\Sigma_l\boldsymbol{P}_{[l,g_2]}]\Big\}\\
    =&\sum_{h=1}^G\sum_{l=1}^G\sum_{g_1,g_2\ne h,l}^G\mathbb E\Big\{[\operatorname{vec}(\b\eta_{[g_1]}\b\eta_{[g_2]}^\prime-\mathbb E\b\eta_{[g_1]}\b\eta_{[g_2]}^\prime)]^\prime(\b P_{[g_2,h]}\otimes\b P_{[g_1,h]})\operatorname{vec}(\b\Sigma_h)\\
    &\quad \operatorname{vec}(\b\Sigma_l)^\prime(\b P_{[l,g_2]}\otimes\b P_{[l,g_1]})\operatorname{vec}(\b\eta_{[g_1]}\b\eta_{[g_2]}^\prime-\mathbb E\b\eta_{[g_1]}\b\eta_{[g_2]}^\prime)
    \Big\}\\
    \lesssim& \sum_{h=1}^G\sum_{l=1}^G\sum_{g_1,g_2\ne h,l}^G \operatorname{tr}\Big\{(\b P_{[g_2,h]}\otimes\b P_{[g_1,h]})\operatorname{vec}(\b\Sigma_h)\operatorname{vec}(\b\Sigma_l)^\prime(\b P_{[l,g_2]}\otimes\b P_{[l,g_1]})\Big\}\\
    =&\sum_{g_1=1}^G\sum_{g_2=1}^G\|\sum_{h\ne g_1,g_2}^G\boldsymbol{P}_{[g_1,h]}\b\Sigma_h\boldsymbol{P}_{[h,g_2]}\|_F^2,
\end{align*}
where the first inequality holds because by Assumption \ref{var},
\begin{align*}
      &\lambda_{\max}\big\{\mathbb E\operatorname{vec}(\b\eta_{[g_1]}\b\eta_{[g_2]}^\prime-\mathbb E\b\eta_{[g_1]}\b\eta_{[g_2]}^\prime)\operatorname{vec}(\b\eta_{[g_1]}\b\eta_{[g_2]}^\prime-\mathbb E\b\eta_{[g_1]}\b\eta_{[g_2]}^\prime)^\prime\big\}\\
      \le&\mathbb E\big\{\lambda_{\max}[\operatorname{vec}(\b\eta_{[g_1]}\b\eta_{[g_2]}^\prime-\mathbb E\b\eta_{[g_1]}\b\eta_{[g_2]}^\prime)\operatorname{vec}(\b\eta_{[g_1]}\b\eta_{[g_2]}^\prime-\mathbb E\b\eta_{[g_1]}\b\eta_{[g_2]}^\prime)^\prime]\big\}\\
      =&\mathbb E\big\{\operatorname{vec}(\b\eta_{[g_1]}\b\eta_{[g_2]}^\prime-\mathbb E\b\eta_{[g_1]}\b\eta_{[g_2]}^\prime)^\prime\operatorname{vec}(\b\eta_{[g_1]}\b\eta_{[g_2]}^\prime-\mathbb E\b\eta_{[g_1]}\b\eta_{[g_2]}^\prime)\big\}\\
    =&\mathbb E\big\{\|\b\eta_{[g_1]}\b\eta_{[g_2]}^\prime-\mathbb E\b\eta_{[g_1]}\b\eta_{[g_2]}^\prime\|_F^2\big\}\\
    \lesssim&\mathbb E(\|\b\eta_{[g_1]}\|_2^2\|\b\eta_{[g_2]}\|_2^2)
    \lesssim\mathbb E(\|\b\eta_{[g_1]}\|_2^4)+\mathbb E(\|\b\eta_{[g_2]}\|_2^4)=O(1).
\end{align*}
Then by Assumption \ref{var}, we have
\begin{align*}
    &\sum_{g_1=1}^G\sum_{g_2=1}^G\|\sum_{h\ne g_1,g_2}^G\boldsymbol{P}_{[g_1,h]}\b\Sigma_h\boldsymbol{P}_{[h,g_2]}\|_F^2\\
    =&\sum_{g_1=1}^G\sum_{g_2=1}^G\|\sum_{h=1}^G\boldsymbol{P}_{[g_1,h]}\b\Sigma_h\boldsymbol{P}_{[h,g_2]}-\boldsymbol{P}_{[g_1,g_1]}\b\Sigma_{g_1}\boldsymbol{P}_{[g_1,g_2]}-\boldsymbol{P}_{[g_1,g_2]}\b\Sigma_{g_2}\boldsymbol{P}_{[g_2,g_2]}\|_F^2\\
    \lesssim&\sum_{g_1=1}^G\sum_{g_2=1}^G\Big(\|\sum_{h=1}^G\boldsymbol{P}_{[g_1,h]}\b\Sigma_h\boldsymbol{P}_{[h,g_2]}\|_F^2+\|\boldsymbol{P}_{[g_1,g_1]}\b\Sigma_{g_1}\boldsymbol{P}_{[g_1,g_2]}\|_F^2+\|\boldsymbol{P}_{[g_1,g_2]}\b\Sigma_{g_2}\boldsymbol{P}_{[g_2,g_2]}\|_F^2\Big)\\
    \lesssim&\sum_{g_1=1}^G\sum_{g_2=1}^G\|\b P_{[g_1]}\b\Sigma\b P_{[g_2]}'\|_F^2+2\sum_{g_1=1}^G\sum_{g_2=1}^G\|\boldsymbol{P}_{[g_1,g_2]}\|_F^2\|\boldsymbol{P}_{[g_1,g_1]}\|_F^2.
\end{align*}
For the first part, by Assumption \ref{var} and Equation \eqref{eq:lamdaP}, we have
\begin{align*}
    \sum_{g_1=1}^G\sum_{g_2=1}^G\|\b P_{[g_1]}\b\Sigma\b P_{[g_2]}'\|_F^2&=\sum_{g_1=1}^G\operatorname{tr}\Big\{\b P_{[g_1]}\b\Sigma\Big(\sum_{g_2=1}^G\b P_{[g_2]}'\b P_{[g_2]}\Big)\b\Sigma\b P_{[g_1]}'\Big\}\\
    &\lesssim\lambda_{\max}(\b P^2)\operatorname{tr}(\b P^2)=o\{\operatorname{tr}^2(\b P^2)\}.
\end{align*}
For the second part, by Assumption \ref{nbounded}, we have
\begin{align*}
\sum_{g_1=1}^G\sum_{g_2=1}^G\|\boldsymbol{P}_{[g_1,g_2]}\|_F^2\|\boldsymbol{P}_{[g_1,g_1]}\|_F^2&\leq\sum_{g_1=1}^G\|\boldsymbol{P}_{[g_1,g_1]}\|_F^2\operatorname{tr}\{(\b P^2)_{[g_1,g_1]}\}\\
&\leq\sum_{g_1=1}^G\operatorname{tr}^2\{(\b P^2)_{[g_1,g_1]}\}\lesssim\sum_{g_1=1}^G n_g\|(\b P^2)_{[g_1,g_1]}\|_F^2\lesssim\operatorname{tr}(\b P^4).
\end{align*}
\iffalse
Let $\b Z=\b W\b\Sigma\b W$, by Lemma~\ref{lemma:triangle}, \[\|\b Z\|_F^2=\|\b W\b\Sigma\b W\|_F^2\le\|\b W^2\|^2_F\max_h\|\b\Sigma_h\|_2^2\lesssim\|\b W\|_{S_4}^4\le\|\b L\|_{S_4}^4+\|\b L\T\|_{S_4}^4=2\|\b L\b L\T\|_F^2\lesssim\tr(\b P^4).\] Then we have
\begin{align*}
    \sum_{g_1,g_2=1}^G\tr^2\Big(\sum_{h\ne g_1,g_2}\boldsymbol{P}_{[g_1,h]}\b\Sigma_h\boldsymbol{P}_{[h,g_2]}\Big)
    =&\sum_{g_1,g_2=1}^G\tr^2(\b Z_{[g_1,g_2]})\\\lesssim&\sum_{g_1,g_2=1}^G\tr(\b Z_{[g_1,g_2]}\b Z_{[g_2,g_1]})=\|\b Z\|_F^2\lesssim\tr(\b P^4).
\end{align*}
\fi
Furthermore, by $C_r$ inequality and Assumption \ref{trP}, we have $\mathbb E(D_3^2)=o\{\operatorname{tr}^2(\b P^2)\}$.

\textbff{For $D_4$}, by Assumption~\ref{var}, we have
\begin{align*}
    \mathbb E(D_4^2)=&\mathbb E\Big\{\Big(\sum_{g=1}^G\sum_{h\ne g}^G\boldsymbol{\pi}^{\prime}\boldsymbol{Z}_{[g]}^{\prime}\boldsymbol{P}_{[g,h]}\boldsymbol{\varepsilon}_{[h]}\boldsymbol{\varepsilon}_{[g]}^{\prime}\boldsymbol{P}_{[g,h]}\boldsymbol{Z}_{[h]}\boldsymbol{\pi}\Big)^2\Big\}\\
    =&2\mathbb E\Big\{\sum_{g=1}^G\sum_{h\ne g}^G\Big(\boldsymbol{\pi}^{\prime}\boldsymbol{Z}_{[g]}^{\prime}\boldsymbol{P}_{[g,h]}\boldsymbol{\varepsilon}_{[h]}\boldsymbol{\varepsilon}_{[g]}^{\prime}\boldsymbol{P}_{[g,h]}\boldsymbol{Z}_{[h]}\boldsymbol{\pi}\Big)^2\Big\}\\
    \lesssim&\mathbb E\Big\{\sum_{g=1}^G\sum_{h\ne g}^G\|\b \pi^\prime\b Z_{[g]}^\prime\|_2^2\|\b P_{[g,h]}\|_F^2\|\b\varepsilon_{[h]}\|_2^2\|\b \pi^\prime\b Z_{[h]}^\prime\|_2^2\|\b P_{[h,g]}\|_F^2\|\b\varepsilon_{[g]}\|_2^2\Big\}\\
    \lesssim &\sum_{g=1}^G\sum_{h\ne g}^G\|\b P_{[g,h]}\|^4_F\lesssim\operatorname{tr}(\b P^4).
\end{align*}
By Assumption \ref{trP}, we can conclude that $\mathbb E(D_4^2)=o\{\operatorname{tr}^2(\b P^2)\}$.

\textbff{For $D_5$}, by Assumption \ref{var}, we have
\begin{align*}
    \mathbb E(D_5^2)=&\mathbb E\Big\{\Big(\sum_{g=1}^G\sum_{h\ne g}^G\boldsymbol{\eta}_{[g]}^{\prime}\boldsymbol{P}_{[g,h]}\boldsymbol{\varepsilon}_{[h]}\boldsymbol{\varepsilon}_{[g]}^{\prime}\boldsymbol{P}_{[g,h]}\boldsymbol{Z}_{[h]}\boldsymbol{\pi}\Big)^2\Big\}
    \\
    =&\mathbb E\Big\{\sum_{h=1}^G\sum_{g_1\neq h}^G\sum_{g_2\neq h}^G\boldsymbol{\pi}^{\prime}\boldsymbol{Z}_{[h]}^{\prime}\boldsymbol{P}_{[h,g_1]}\boldsymbol{\varepsilon}_{[g_1]}\boldsymbol{\eta}_{[g_1]}^{\prime}\boldsymbol{P}_{[g_1,h]}\b\Sigma_h\boldsymbol{P}_{[h,g_2]}\boldsymbol{\eta}_{[g_2]}\boldsymbol{\varepsilon}_{[g_2]}'\boldsymbol{P}_{[g_2,h]}\boldsymbol{Z}_{[h]}\boldsymbol{\pi}\Big\}\\
    \lesssim&\mathbb E\Big\{\sum_{h=1}^G\sum_{g_1\neq h}^G\sum_{g_2\neq h}^G\boldsymbol{\pi}^{\prime}\boldsymbol{Z}_{[h]}^{\prime}\boldsymbol{P}_{[h,g_1]}\boldsymbol{\varepsilon}_{[g_1]}\boldsymbol{\eta}_{[g_1]}^{\prime}\boldsymbol{P}_{[g_1,h]}\boldsymbol{P}_{[h,g_2]}\boldsymbol{\eta}_{[g_2]}\boldsymbol{\varepsilon}_{[g_2]}'\boldsymbol{P}_{[g_2,h]}\boldsymbol{Z}_{[h]}\boldsymbol{\pi}\Big\}\\
    \leq&\mathbb E\Big\{\sum_{h=1}^G\sum_{g_1\neq h}^G\sum_{g_2\neq h}^G\|\boldsymbol{Z}_{[h]}\boldsymbol{\pi}\|_2^2\|\b P_{[g_1,h]}\|_F^2\|\b P_{[g_2,h]}\|_F^2\|\boldsymbol{\eta}_{[g_1]}\|_2\|\boldsymbol{\eta}_{[g_2]}\|_2\|\boldsymbol{\varepsilon}_{[g_1]}\|_2\|\boldsymbol{\varepsilon}_{[g_2]}\|_2\Big\}\\
    \lesssim&\sum_{h=1}^G\sum_{g_1\neq h}^G\sum_{g_2\neq h}^G\|\b P_{[g_1,h]}\|_F^2\|\b P_{[g_2,h]}\|_F^2\leq\sum_{h=1}^G\Big(\sum_{g=1}^G\|\b P_{[g,h]}\|_F^2\Big)^2\lesssim\operatorname{tr}(\b P^4),
\end{align*}
where the second inequality holds because by Assumption \ref{var},
$$\mathbb E\Big(\|\boldsymbol{\eta}_{[g_1]}\|_2\|\boldsymbol{\eta}_{[g_2]}\|_2\|\boldsymbol{\varepsilon}_{[g_1]}\|_2\|\boldsymbol{\varepsilon}_{[g_2]}\|_2\Big)\lesssim\mathbb E\Big\{\|\boldsymbol{\eta}_{[g_1]}\|_2^4+\|\boldsymbol{\eta}_{[g_2]}\|_2^4+\|\boldsymbol{\varepsilon}_{[g_1]}\|_2^4+\|\boldsymbol{\varepsilon}_{[g_2]}\|_2^4\Big\}=O(1).$$
As a result, by Assumption \ref{trP}, we can conclude that $\mathbb E(D_5^2)=o\{\operatorname{tr}^2(\b P^2)\}$.

\textbff{For $D_6$}, by Assumption \ref{var}, we have
\begin{align*}
\mathbb E(D_6^2)=&\mathbb E\Big\{\Big(\sum_{h=1}^G\sum_{g_1, g_2\neq h}^G\b\pi^\prime\b Z_{[g_1]}^\prime\b P_{[g_1,h]}\b\varepsilon_{[h]}\b\varepsilon_{[h]}^\prime\b P_{[h,g_2]}\b\eta_{[g_2]}\Big)^2\Big\}\\
=&\mathbb E\Big\{\Big(\sum_{h=1}^G\sum_{g\neq h}^G\b a_h'\b\varepsilon_{[h]}\b\varepsilon_{[h]}^\prime\b P_{[h,g]}\b\eta_{[g]}\Big)^2\Big\}\\
\lesssim&\mathbb E\Big\{\Big(\sum_{h=1}^G\sum_{g<h}\b a_h'\b\varepsilon_{[h]}\b\varepsilon_{[h]}^\prime\b P_{[h,g]}\b\eta_{[g]}\Big)^2\Big\}+\mathbb E\Big\{\Big(\sum_{h=1}^G\sum_{g> h}^G\b a_h'\b\varepsilon_{[h]}\b\varepsilon_{[h]}^\prime\b P_{[h,g]}\b\eta_{[g]}\Big)^2\Big\}.
\end{align*}
For the first part, we have
\begin{align*}
&\mathbb E\Big\{\Big(\sum_{h=1}^G\sum_{g<h}\b a_h'\b\varepsilon_{[h]}\b\varepsilon_{[h]}^\prime\b P_{[h,g]}\b\eta_{[g]}\Big)^2\Big\}\\
=&\mathbb E\Big\{\sum_{g=1}^G\sum_{h_1> g}^G\sum_{h_2> g}^G\b a_{h_1}'\b\varepsilon_{[h_1]}\b\varepsilon_{[h_1]}^\prime\b P_{[h_1,g]}\b\Omega_g\b P_{[g,h_2]}\b\varepsilon_{[h_2]}\b\varepsilon_{[h_2]}^\prime\b a_{h_2}\Big\}\\
\lesssim&\mathbb E\Big\{\sum_{g=1}^G\sum_{h_1>g}^G\sum_{h_2>g}^G\b a_{h_1}'\b\varepsilon_{[h_1]}\b\varepsilon_{[h_1]}^\prime\b P_{[h_1,g]}\b P_{[g,h_2]}\b\varepsilon_{[h_2]}\b\varepsilon_{[h_2]}^\prime\b a_{h_2}\Big\}\\
\leq&\sum_{g=1}^G\sum_{h_1>g}^G\sum_{h_2>g}^G\b a_{h_1}'\b\Sigma_{h_1}\b P_{[h_1,g]}\b P_{[g,h_2]}\b\Sigma_{h_2}\b a_{h_2}+\mathbb E\Big\{\sum_{g=1}^G\sum_{h>g}^G\b a_{h}'\b\varepsilon_{[h]}\b\varepsilon_{[h]}^\prime\b P_{[h,g]}\b P_{[g,h]}\b\varepsilon_{[h]}\b\varepsilon_{[h]}^\prime\b a_{h}\Big\}.
\end{align*}
For the first term, denote $\b a=(\b a_1',\cdots,\b a_G')'$, then by Assumptions \ref{var} and \ref{trP}, we have
\begin{align*}
    &\sum_{g=1}^G\sum_{h_1>g}^G\sum_{h_2>g}^G\b a_{h_1}'\b\Sigma_{h_1}\b P_{[h_1,g]}\b P_{[g,h_2]}\b\Sigma_{h_2}\b a_{h_2}\\
    =&\sum_{g=1}^G\b a'\b\Sigma\b T_g\b P_{[g]}'\b P_{[g]}\b T_g\b\Sigma\b a\leq \|\b a\|_2^2\|\b\Sigma\|_2^2\|\b L'\b L\|_F\\
    \lesssim&\Big\{\sum_{h=1}^G\|\sum_{g\neq h}^G\b\pi'\b Z_{[g]}'\b P_{[g,h]}\|_2^2\Big\}\sqrt{\operatorname{tr}(\b P^4)}\\
    =&o\Big\{\Big(\operatorname{tr}(\b P^2)+\sum_{h=1}^G\|\sum_{g\neq h}^G\b\pi'\b Z_{[g]}'\b P_{[g,h]}\|_2^2\Big)^2\Big\},
\end{align*}
where $\b L$ is the lower triangular matrix of $\b P$ and the second inequality holds because of Lemma \ref{lemma:triangle}.\\
For the second term, by Assumptions \ref{nbounded} and \ref{var}, we have
\begin{align*}
    &\mathbb E\Big\{\sum_{g=1}^G\sum_{h>g}^G\b a_{h}'\b\varepsilon_{[h]}\b\varepsilon_{[h]}^\prime\b P_{[h,g]}\b P_{[g,h]}\b\varepsilon_{[h]}\b\varepsilon_{[h]}^\prime\b a_{h}\Big\}\\
    \lesssim&\mathbb E\Big\{\sum_{g=1}^G\sum_{h>g}^G\|\b a_h\|_2^2\|\b\varepsilon_{[h]}\|_2^4\|\b P_{[g,h]}\|_F^2\Big\}\\
    \lesssim&\sum_{g=1}^G\sum_{h=1}^G\|\b a_h\|_2^2\|\b P_{[g,h]}\|_F^2\\
    =&\sum_{h=1}^G\|\b a_h\|_2^2\operatorname{tr}\{(\b P^2)_{[h,h]}\}\\
    \le&\Big(\sum_{h=1}^G\|\b a_h\|_2^4\Big)^\frac 1 2\Big(\sum_{h=1}^G\operatorname{tr}^2\{(\b P^2)_{[h,h]}\}\Big)^\frac{1}{2}\\
  \lesssim&\Big\{\sum_{h=1}^G\|\sum_{g\neq h}^G\b\pi'\b Z_{[g]}'\b P_{[g,h]}\|_2^2\Big\}\sqrt{\operatorname{tr}(\b P^4)}\\
  =&o\Big\{\Big(\operatorname{tr}(\b P^2)+\sum_{h=1}^G\|\sum_{g\neq h}^G\b\pi'\b Z_{[g]}'\b P_{[g,h]}\|_2^2\Big)^2\Big\}.
\end{align*}
Similarly, for the second part, we have
$$\mathbb E\Big\{\Big(\sum_{h=1}^G\sum_{g> h}^G\b a_h'\b\varepsilon_{[h]}\b\varepsilon_{[h]}^\prime\b P_{[h,g]}\b\eta_{[g]}\Big)^2\Big\}=o\Big\{\Big(\operatorname{tr}(\b P^2)+\sum_{h=1}^G\|\sum_{g\neq h}^G\b\pi'\b Z_{[g]}'\b P_{[g,h]}\|_2^2\Big)^2\Big\}.$$
As a result, we can conclude that $\mathbb E(D_6^2)=o\big\{\big(\operatorname{tr}(\b P^2)+\sum_{h=1}^G\|\sum_{g\neq h}^G\b\pi'\b Z_{[g]}'\b P_{[g,h]}\|_2^2\big)^2\big\}$.
Markov's inequality gives Equation \eqref{eq:SV}, completing the proof of the matrix convergence.

Furthermore, combined with Equations \eqref{eq:V_AR}, \eqref{eq:V_S}, \eqref{eq:VV}, \eqref{eq:ARV}, \eqref{eq:SV}, we can conclude that $\widehat{V}_{AR}/V_{AR}\xrightarrow{\mathbb P}1$ and $\widehat{V}_{S}/V_{S}\xrightarrow{\mathbb P}1$.
\end{proof}
\subsection{The proof of Proposition~\ref{prop:CC}}
\begin{proof}
For $|\rho|\leq\bar\rho$, let
\[
(Z_1,Z_2)'\sim N(\b 0_2,\b C_\rho),
\qquad
\b C_\rho=\begin{bmatrix}1&\rho\\ \rho&1\end{bmatrix},
\]
and define
\[
U_1=\tan\{\pi(\Phi(Z_1)-1/2)\},\qquad
U_2=\tan\{\pi(2\Phi(|Z_2|)-3/2)\}.
\]
Both $U_1$ and $U_2$ have the standard Cauchy distribution. For fixed
$c>0$, put
\[
\begin{aligned}
q_{1,t}&=\Phi^{-1}\left\{\frac12+\frac{\arctan(ct)}{\pi}\right\},&
q_{2,t}&=\Phi^{-1}\left\{\frac34+\frac{\arctan(ct)}{2\pi}\right\},\\
d_t&=\Phi^{-1}\left\{\frac34-\frac{\arctan(ct)}{2\pi}\right\}.&&
\end{aligned}
\]
Then
\[
q_{1,t}^2\sim q_{2,t}^2\sim2\log t,\qquad d_t=O(t^{-1}),
\]
and
\[
\begin{aligned}
\{U_1>ct\}&=\{Z_1>q_{1,t}\},&
\{U_1<-ct\}&=\{Z_1<-q_{1,t}\},\\
\{U_2>ct\}&=\{|Z_2|>q_{2,t}\},&
\{U_2<-ct\}&=\{|Z_2|<d_t\}.
\end{aligned}
\]
For $s\in\{-1,1\}$, the Gaussian Chernoff bound gives
\[
\begin{aligned}
\mathbb P_\rho(Z_1>q_{1,t},sZ_2>q_{2,t})
&\leq\exp\Biggl[-
\frac{q_{1,t}^2+q_{2,t}^2-2|\rho|q_{1,t}q_{2,t}}
{2(1-\rho^2)}\Biggr]\\
&\leq\exp\left[-
\frac{q_{1,t}^2+q_{2,t}^2}{2(1+\bar\rho)}\right]
=t^{-2/(1+\bar\rho)+o(1)}.
\end{aligned}
\]
Consequently, for some $\delta>0$,
\begin{equation}\label{eq:CC-joint-tail}
\sup_{|\rho|\leq\bar\rho}
\left\{
\mathbb P_\rho(U_1>ct,U_2>ct)
+\mathbb P_\rho(U_1<-ct,U_2>ct)
\right\}=O(t^{-1-\delta}).
\end{equation}
Moreover, conditionally on $Z_2=z$,
$Z_1\sim N(\rho z,1-\rho^2)$, and hence
\begin{equation}\label{eq:CC-cancellation-tail}
\sup_{|\rho|\leq\bar\rho}
\mathbb P_\rho(U_1>ct,U_2<-ct)
\leq
\int_{-d_t}^{d_t}
\overline\Phi\left(\frac{q_{1,t}-\rho z}{\sqrt{1-\rho^2}}\right)
\phi(z)\,dz
\leq2d_t\phi(0)\overline\Phi(q_{1,t}-\bar\rho d_t)
=O(t^{-2}).
\end{equation}

Fix $\epsilon\in(0,1/2)$. Equations~\eqref{eq:CC-joint-tail} and
\eqref{eq:CC-cancellation-tail}, together with
\[
\begin{aligned}
&\{U_1>2(1+\epsilon)t,U_2>-2\epsilon t\}
\cup\{U_2>2(1+\epsilon)t,U_1>-2\epsilon t\}
\subseteq\{U_1+U_2>2t\},\\
&\{U_1+U_2>2t\}
\subseteq\{U_1>2(1-\epsilon)t\}
\cup\{U_2>2(1-\epsilon)t\}
\cup\{U_1>2\epsilon t,U_2>2\epsilon t\},
\end{aligned}
\]
give
\[
\begin{aligned}
\mathbb P_\rho(U_1+U_2>2t)
\geq{}&\sum_{j=1}^2\mathbb P\{U_j>2(1+\epsilon)t\}+o(t^{-1}),\\
\mathbb P_\rho(U_1+U_2>2t)
\leq{}&\sum_{j=1}^2\mathbb P\{U_j>2(1-\epsilon)t\}+o(t^{-1}),
\end{aligned}
\]
uniformly over $|\rho|\leq\bar\rho$. Let $W_0$ be a standard Cauchy random variable. Since
\[
\mathbb P\{U_j>2(1\pm\epsilon)t\}
\sim\frac{1}{2\pi(1\pm\epsilon)t},
\qquad
\mathbb P(W_0>t)\sim\frac{1}{\pi t},
\]
first letting $t\to\infty$ and then $\epsilon\downarrow0$ yields
\begin{equation}\label{eq:uniform-CC-tail}
\sup_{|\rho|\leq\bar\rho}
\left|
\frac{\mathbb P_\rho\{(U_1+U_2)/2>t\}}
{\mathbb P(W_0>t)}-1
\right|\to0.
\end{equation}

By the proof of Theorem~\ref{theorem1}, $|\rho_n|\leq\bar\rho<1$.
For every subsequence of $(n,K)$, there exists a further subsequence on
which $\rho_n\to\rho$ for some $|\rho|\leq\bar\rho$. On this further
subsequence, Theorem~\ref{theorem1} and Proposition~\ref{prop:thm1} imply
\[
(T_{\operatorname{JAR}},T_{\operatorname{JS}})'
\xrightarrow{d} N(\b 0_2,\b C_\rho).
\]
Since $\mathbb P_\rho(Z_2=0)=0$, the continuous mapping theorem gives
\[
T_{\operatorname{CC}}
\xrightarrow{d}\frac{U_1+U_2}{2}.
\]
The limiting distribution has no atom at $t_\alpha$. Hence, along this
further subsequence,
\[
\mathbb P(T_{\operatorname{CC}}>t_\alpha)
\to\mathbb P_\rho\{(U_1+U_2)/2>t_\alpha\}.
\]
The subsequence principle therefore gives, for every fixed $\alpha$,
\[
\limsup_{n,K\to\infty}
\left|\frac{\mathbb P(T_{\operatorname{CC}}>t_\alpha)}{\alpha}-1\right|
\leq
\sup_{|\rho|\leq\bar\rho}
\left|\frac{\mathbb P_\rho\{(U_1+U_2)/2>t_\alpha\}}{\alpha}-1\right|.
\]
The result follows from Equation~\eqref{eq:uniform-CC-tail},
$t_\alpha\to\infty$, and $\mathbb P(W_0>t_\alpha)=\alpha$ as
$\alpha\downarrow0$.
\end{proof}

\subsection{The proof of Proposition~\ref{prop:CCPA}}
\begin{proof}
Under a fixed alternative, Theorems~\ref{alter:AR} and~\ref{alter:S} imply $p_{\operatorname{JAR}}\xrightarrow{\mathbb P}0$ and $p_{\operatorname{JS}}\xrightarrow{\mathbb P}0$. Hence both terms in Equation~\eqref{CC} diverge to positive infinity, and $\mathbb P(T_{\operatorname{CC}}>t_\alpha)\to1$.

If $\Delta_n\to0$ and $|\Delta_n|/a_{\operatorname{JS},n}\to\infty$, Theorem~\ref{alter:S} gives $p_{\operatorname{JS}}\xrightarrow{\mathbb P}0$, so its Cauchy transform diverges to positive infinity. To verify that the JAR transform cannot offset it, let
\[
r_n=\frac{\Delta_n}{a_{\operatorname{JAR},n}},\qquad
b_n=\frac{a_{\operatorname{JS},n}}{a_{\operatorname{JAR},n}}=o(1),
\qquad
Z_{Q,n}=\frac{Q_n}{\sqrt{KV_{AR}}},\quad
Z_{R,n}=\frac{R_n}{\sqrt{nV_S}}.
\]
The proof of Theorem~\ref{alter:AR} gives $Z_{Q,n}=O_{\mathbb P}(1)$, $Z_{R,n}=O_{\mathbb P}(1)$, $S_n/\mathcal C\xrightarrow{\mathbb P}1$, and
\[
T_{\operatorname{JAR}}
=\{1+o_{\mathbb P}(1)\}
\left\{Z_{Q,n}+2r_nb_nZ_{R,n}+r_n^2\frac{S_n}{\mathcal C}\right\}.
\]
With probability approaching one, $S_n/\mathcal C\geq1/2$, and hence
\[
r_n^2\frac{S_n}{\mathcal C}+2r_nb_nZ_{R,n}
\geq\frac12r_n^2-2|r_n|b_n|Z_{R,n}|
\geq-2b_n^2Z_{R,n}^2=o_{\mathbb P}(1).
\]
Thus $T_{\operatorname{JAR}}$ and its increasing Cauchy transform are bounded below in probability. They cannot offset the diverging positive JS transform, which proves part (ii).
\end{proof}

\subsection{Some technical lemmas}
\begin{lemma}\label{lemma:bounded-angle}
Let $\b H$ be a symmetric positive definite matrix whose eigenvalues lie
in $[m,M]$, where $0<m\leq M<\infty$. For any vectors $\b u$ and $\b v$
satisfying $\b u'\b v=0$,
\[
|\b u'\b H\b v|
\leq\frac{M-m}{M+m}
\{(\b u'\b H\b u)(\b v'\b H\b v)\}^{1/2}.
\]
\end{lemma}
\begin{proof}
If either $\b u=\b 0$ or $\b v=\b 0$, the result is immediate. Otherwise,
let $\b e_1=\b u/\|\b u\|_2$ and $\b e_2=\b v/\|\b v\|_2$, and write the
compression of $\b H$ onto $\operatorname{span}\{\b e_1,\b e_2\}$ as
\[
\b G=\begin{bmatrix}a&b\\b&d\end{bmatrix}.
\]
Let $\lambda_1\leq\lambda_2$ be the eigenvalues of $\b G$. Then
$m\leq\lambda_1\leq\lambda_2\leq M$, and, for some $\theta$,
\[
\begin{aligned}
a&=\lambda_1\cos^2\theta+\lambda_2\sin^2\theta,\qquad
d=\lambda_1\sin^2\theta+\lambda_2\cos^2\theta,\\
b&=(\lambda_2-\lambda_1)\sin\theta\cos\theta,\qquad
ad=\lambda_1\lambda_2+b^2.
\end{aligned}
\]
Therefore,
\[
\frac{b^2}{ad}
=\frac{b^2}{\lambda_1\lambda_2+b^2}
\leq\left(\frac{\lambda_2-\lambda_1}{\lambda_2+\lambda_1}\right)^2
\leq\left(\frac{M-m}{M+m}\right)^2.
\]
Since
$a=(\b u'\b H\b u)/\|\b u\|_2^2$,
$d=(\b v'\b H\b v)/\|\b v\|_2^2$, and
$b=(\b u'\b H\b v)/(\|\b u\|_2\|\b v\|_2)$, the result follows.
\end{proof}

\begin{lemma} \label{lemma:1}
Under Assumptions~\ref{trP} and~\ref{assump:poweranalysis2},
\[
\frac{\|\b W\b Z\b\pi\|_2^2}
{\mathcal C\|\b P\|_F}\to0.
\]
Equivalently,
\[
\frac{\b\pi'\b Z'\b W^2\b Z\b\pi}
{\mathcal C\{\operatorname{tr}(\b P^2)\}^{1/2}}\to0.
\]
Together with Assumption~\ref{assump:poweranalysis1}, this also implies
$\|\b W\b Z\b\pi\|_2^2/\mathcal C^2\to0$.
\end{lemma}
\begin{proof}
Let $\b B=\operatorname{diag}(\b P_{[1,1]},\ldots,\b P_{[G,G]})$, so that
$\b W=\b P-\b B$. Since $\b P\succeq0$, every principal block is positive semidefinite, and hence $\b B\succeq0$ and
$\|\b B\|_2\leq\|\b P\|_2$. Put $\b v=\b Z\b\pi$. Assumption~\ref{assump:poweranalysis2} and
$\mathcal C=\b v'\b P\b v-\b v'\b B\b v$ give
\[
\b v'\b P\b v\leq\frac{\mathcal C}{1-\bar c},
\qquad
\b v'\b B\b v\leq\frac{\bar c\,\mathcal C}{1-\bar c}.
\]
Therefore,
\[
\|\b W\b v\|_2^2
\leq2\|\b P\b v\|_2^2+2\|\b B\b v\|_2^2
\leq\frac{2(1+\bar c)}{1-\bar c}\|\b P\|_2\mathcal C.
\]
Finally,
\[
\frac{\|\b P\|_2}{\|\b P\|_F}
\leq\left\{\frac{\operatorname{tr}(\b P^4)}
{\operatorname{tr}^2(\b P^2)}\right\}^{1/4}\to0
\]
by Assumption~\ref{trP}. This proves the first two conclusions. The last follows because Assumption~\ref{assump:poweranalysis1} implies
$\|\b P\|_F/\mathcal C\to0$.
\end{proof}

\begin{lemma}\label{lemma:triangle}
Denote $\mathscr{L}$ as the lower-triangular block projection operator, defined by
\[
\mathscr{L}(\boldsymbol P)_{[h,g]}
:= \mathbbm{1}\{h>g\}\boldsymbol P_{[h,g]}
.
\]
Then there exists a positive constant $C$ such that
\[
\|\mathscr{L}(\boldsymbol P)\,\mathscr{L}(\boldsymbol P)\T\|_{F}
\le C \sqrt{\operatorname{tr}(\boldsymbol P^{4})}.
\]

\begin{proof}
   Let the singular value decomposition of $\mathscr{L}(\boldsymbol P)$ be
$\boldsymbol U \boldsymbol D \boldsymbol V'$, then
\[
\|\mathscr{L}(\boldsymbol P)\mathscr{L}(\boldsymbol P)\T\|_{F}^2
= \operatorname{tr}\!\big(\mathscr{L}(\boldsymbol P)\mathscr{L}(\boldsymbol P)\T
\mathscr{L}(\boldsymbol P)\mathscr{L}(\boldsymbol P)\T\big)
= \operatorname{tr}(\boldsymbol U \boldsymbol D^{4} \boldsymbol U\T)
= \sum_{i=1}^n \sigma_i\big(\mathscr{L}(\boldsymbol P)\big)^4
= \|\mathscr{L}(\boldsymbol P)\|_{S_4}^4.
\]
   Let $\boldsymbol{\Delta}$ denote the matrix whose $(h,g)$th block is $\mathbbm{1}\{h>g\}\b 1_{n_h}\b 1_{n_g}\T$, so that $\mathscr L(\b P)=\b\Delta\circ\b P$. Following Definition~3.6 of \citet{doust2005schur}, a zero-one array has property~$(\beta)$ if it does not contain either
\(
\begin{pmatrix}
1 & 0\\
0 & 1
\end{pmatrix}\)
 or
\(
\begin{pmatrix}
0 & 1\\
1 & 0
\end{pmatrix}.
\)
The matrix $\boldsymbol{\Delta}$ contains neither forbidden subarray and therefore has property~$(\beta)$. By Corollary~3.9 in \citet{doust2005schur}, $\|\mathscr{L}\|_{S_4\to S_4}\le K_4 < \infty.$ Since $\b P\succeq0$, symmetry implies $\sigma_i(\b P)=\lambda_i(\b P)$ for $i=1,\ldots,n$. Hence $\|\b P\|_{S_4}^4=\sum_{i=1}^n\lambda_i^4=\tr(\b P^4)$. Then $\|\mathscr{L}(\boldsymbol P)\|_{S_4}\le\|\mathscr{L}\|_{S_4\to S_4}\|\b P\|_{S_4}\le K_4\tr^\frac14(\b P^4)$, which is equivalent to \[
\|\mathscr{L}(\boldsymbol P)\,\mathscr{L}(\boldsymbol P)\T\|_{F}
\le \|\mathscr{L}(\boldsymbol P)\|_{S_4}^2\le K_4^2 \sqrt{\operatorname{tr}(\boldsymbol P^{4})}.
\]

\end{proof}
\end{lemma}
\end{document}